\documentclass[10pt]{article}
\usepackage{epsf}
\usepackage{bm}
\usepackage{cite}
\usepackage{color}
\usepackage{amsmath,amssymb}
\usepackage{graphicx}
\usepackage[colorlinks,citecolor=blue]{hyperref}
\usepackage{comment}
\usepackage{slashed}
\usepackage{lineno}

\renewcommand{\thefootnote}{\fnsymbol{footnote}}
\def\thefootnote{\fnsymbol{footnote}}

\makeatletter

\@addtoreset{equation}{section}
\makeatother

\begin{document}

\begin{titlepage}

\begin{center}

\vskip .45in

\bigskip\bigskip
{\Large \bf The Resonant Schwinger effect: evading the Schwinger suppression with an oscillating electric field}

\vskip .65in

{\large 
Kaloian~D.~Lozanov$^{1,2}$
}
\vskip 0.2in

{\em 
$^{1}$Department of Applied Physics, Faculty of Applied Mathematics and Informatics,
Technical University of Sofia,
8, Saint Kliment Ohridski Boulevard, Sofia 1000, Bulgaria.
\vspace{2mm}\\
$^{2}$Kavli Institute for the Physics and Mathematics of the Universe (WPI), UTIAS
The University of Tokyo, Kashiwa, Chiba 277-8583, Japan.
}

\end{center}
\vskip .5in

\begin{abstract}
In the Schwinger effect, the time it takes for a constant electric field to produce electron-positron pairs is exponentially large for a sub-critical electric field, $|E_3|<E_c=m^2/e=1.32\times10^{18}$Vm$^{-1}$. The occupation numbers of the excited electron-field modes are also exponentially suppressed, $\leq \exp\left({-\pi m^2/(e|E_3|)}\right)$. In this work we show that an oscillating electric field, $E_3(t)=E_{\rm max}\sin(\Omega t)$, can avoid these suppressions, if $E_{\rm max}$ or $\Omega$ is finely tuned. We refer to the phenomenon as the Resonant Schwinger effect. We show that if a combination of $E_{\rm max}$ and $\Omega$ satisfies a specific condition -- the resonant condition -- the time it takes for electron-positron pair production is not exponentially large, even if $E_{\rm max}$ is sub-critical. Furthermore, the occupation numbers of the excited electron-field modes are not exponentially suppressed, reaching the maximally allowed value by the Pauli exclusion principle of $1$. Our calculations are based on a novel formalism, involving dynamical Bogoliubov coefficients of the electron field. We use the formalism to show explicitly that on resonance the evolving excited-mode occupation number $\approx\sin^2(\pi t/(2t_{{\rm max},{\bf k}}))$, and we calculate $t_{{\rm max},{\bf k}}$ as a function of $E_{\rm max}$, $\Omega$, and the electron-field wavenumber, $\bf k$. $t_{{\rm max},{\bf k}}$ is not exponentially large on resonance, provided $\bf k$ is aligned with the electric field. For aligned non-relativistic modes in sub-critical electric field, $|{\bf k}|=|k_3|\ll eE_{\rm max}/\Omega\ll m$, $t_{{\rm max},{\bf k}}\approx \pi^2m^2/(\Omega eE_{\rm max})$ for $\Omega\ll m$. Finally, we show that a resonant set-up, which can be implemented in a laboratory, involving a laser beam with $\Omega\sim10^{11}$Hz and $E_{\rm max}\sim10^6$Vm$^{-1}$, and which can be finely-tuned at the level of $\Delta\Omega\sim10^{-3}$Hz and $\Delta E_{\rm max}\sim10^{-4}$Vm$^{-1}$, allows for electron-positron pair-production rate of $1$s$^{-1}$.
\end{abstract}

\end{titlepage}

{
  \small 
  \tableofcontents
}

\renewcommand{\thepage}{\arabic{page}}
\setcounter{page}{1}
\renewcommand{\thefootnote}{\#\arabic{footnote}}
\setcounter{footnote}{0}

\section{Introduction}

The original version of the Schwinger mechanism involves the spontaneous creation of electron-positron pairs in a static spatially uniform electric field \cite{Sauter:1931zz,Sauter:1932gsa,Heisenberg:1936nmg,Schwinger:1951nm}. The pair-production rate is exponentially suppressed, $\propto e^{-\pi m^2/(e|E_3|)}$, for electric fields below the electron mass scale -- a critical value commonly referred to as the Schwinger limit, $E_c=m^2/e\approx1.32\times10^{18}{\rm V}{\rm m}^{-1}$. Above this scale the electric field becomes nonlinear. For such strong electric fields, $|E_3|>E_c$, the pair-production rate is not exponentially suppressed. However, electric fields of such strength are still challenging to generate in a controlled manner.

Variants of the Schwinger mechanism involve temporal \cite{Brezin:1970xf,Narozhnyi:1970uv,Popov:1971ff,Popov:1971iga,Schutzhold:2008pz,Dunne:2009gi} and/or spatial \cite{Nikishov:1970br,Dunne:2005sx,Gies:2005bz,Dunne:2006st,Gies:2015hia,Gies:2016coz} variations of the electric field.\footnote{For studies of the Schwinger mechanism with a curved spacetime and/or non-Abelian gauge fields, see, e.g., \cite{Hayashinaka:2016qqn,VicenteGarcia-Consuegra:2026vaf,Adshead:2022ecl}.} Motivated by the construction of powerful optical and X-ray lasers \cite{Ringwald:2001ib,Popov:2001ak}, a number of works (for reviews, see, e.g., \cite{Fedotov:2022ely,Taya:2026llb}) explore the effect on the pair-production rate,\footnote{By employing the fact that at one-loop level the pair-production rate is related to the vacuum decay rate which is given by the exponent of twice the imaginary part of the effective action of the electromagnetic field.} of introducing a time-dependence and in particular temporal periodicity of the electric field. The works rely on approximate schemes \cite{Dunne:1998ni} such as the generalized WKB \cite{Taya:2020dco}, the imaginary-time \cite{Popov:2005rp}, the worldline instanton \cite{Dunne:2005sx,Dunne:2006st,Dunne:2006ur} methods. The approximate analysis\footnote{The approximate analysis is based on a qualitative quantum-tunneling description of pair production.} shows that for a periodic electric field of low frequency\footnote{Corresponding to a Keldysh parameter $\gamma_K\equiv m\Omega/(eE_{\rm max})\ll1$.}, $\Omega\ll eE_{\rm max}/m$, the Schwinger limit is robust -- the exponential suppression of the pair-production rate is present for alternating electric fields with amplitudes $E_{\rm max}<E_c$. It also shows that for a periodic electric field of high frequency, $m\gg \Omega\gg e E_{\rm max}/m$, the pair-production rate is not exponentially suppressed by the electric field amplitude, but instead it is suppressed by frequency-dependent power-law factors $\propto (eE_{\rm max}/(m\Omega))^{4m/\Omega}$.

In the current work we revisit the case of a temporally-alternating electric field using a novel exact first-principle method based on quantum field theory in a classical time-dependent background. We show that for an infinite set of electric field frequencies the exponential and power-law suppressions disappear, i.e., the Schwinger suppression for pair production vanishes. In particular, the pair-production rate depends linearly on the electric-field amplitude for an infinite set of frequencies, and also the unsuppressed fermionic occupation numbers can grow to unity. This new phenomenon is a consequence of resonant production of electron-positron pairs in the direction of the electric field at special resonant frequencies. The infinite set of resonant frequencies is discrete. We refer to the phenomenon as the Resonant Schwinger effect.

Resonant particle production occurs commonly in the physics of the primordial Universe \cite{Tsujikawa:2003jp,Bassett:2005xm,Allahverdi:2010xz,Amin:2014eta,Lozanov:2019jxc}. Models of cosmic inflation \cite{BROUT197878,Starobinsky:1979ty,Sato:1981qmu,PhysRevD.23.347,Linde:1981mu} feature post-inflationary (p)reheating \cite{Dolgov:1989us,Traschen:1990sw,Kofman:1994rk,Boyanovsky:1996sq} during which an oscillating in time spatially homogeneous scalar field called the inflaton can resonantly produce particle pairs of its daughter fields. The resonant pair-particle production is due to the development of parametric resonance \cite{Kofman:1997yn} which can be understood in terms of the Floquet theory \cite{magnus2004hill}. On resonance, for bosonic daughter fields, particle occupation numbers can grow exponentially fast to values much greater than unity \cite{Kofman:1997yn}. The bosonic resonant instability is due to positive real parts of the Floquet exponents, known as Lyapunov exponents. On the other hand, for fermionic daughter fields, particle occupation numbers can grow to unity (not greater due to the Pauli-blocking) at enhanced rates compared to the standard perturbative decays, albeit the enhancement is not exponential \cite{Greene:1998nh,Peloso:2000hy}. This fermionic resonant instability is not due to Lyapunov exponents, since the Floquet exponents remain pure imaginary throughout. For both bosons and fermions, depending on the strength of the interaction and the amplitude of the oscillating inflaton, the resonant particle production can be perturbative or non-perturbative. The former case corresponds to adiabatic particle production and the latter to non-adiabatic particle production.

In this work we show that the oscillating in time spatially homogeneous electric field can resonantly produce electron-positron pairs. To this end, we treat the photon field as a classical time-dependent background on top of which we quantize the electron field. We focus on a periodically time-dependent electric field for which resonant effects can develop. By solving exactly the Dirac equation in the oscillating electric field background, after presenting a new approach based on dynamical Bogoliubov coefficients, we show that if the frequency of oscillations is tuned, the resonantly unstable electron-field modes can have occupations growing to unity at enhanced rates in comparison to the exponentially or power-law suppressed Schwinger rate. For electron-positron pairs with momenta misaligned with respect to the electric field direction, the particle production occurs only for non-perturbatively large electric-field amplitudes. For electron-positron pairs with momenta aligned with the electric field direction, the particle production occurs for both non-perturbatively large, but also perturbatively small electric-field amplitudes. In the aligned case we discover that the pair-production rate is not Schwinger suppressed. In the aligned and misaligned cases the particle production is non-adiabatic. The dynamics of the non-adiabatic particle production is reminiscent of the Rabi oscillations in atomic physics. To understand the parametric dependence generically, we also carry out a Floquet analysis of the Dirac equation in the oscillating electric field. We show that the Floquet exponents are always pure imaginary, and on resonance they become parametrically small, but remain non-vanishing. We show that the Floquet exponents match the Rabi frequency. We also show the development at early times of secular terms in the solution for the electron field, when a resonant condition is fulfilled. The secular solutions match onto the Rabi solutions at later times. The rate of particle production is weakly-dependent on the angle between the axis of the electron-positron pair and the direction of the electric field, unless they are aligned. To control whether we are in the perturbative or non-perturbative regime, we may adjust the electric-field amplitude of oscillations. The electron-field wavenumber needs to be always less than the scale of the amplitude of electron-mass correction due to the photon field. Moreover, for a slightly de-tuned frequency or amplitude of the electric field, the occupation numbers of the electron field grow to values slightly below unity, and we have an analytic control over these. Finally, we propose a scenario in which we can produce electron-positron pairs in an oscillating electric field with an amplitude $10^{6}{\rm V}{\rm m}^{-1}$.

This work is organized as follows. In Section \ref{sec:Theory} we give the new mathematical formalism needed for solving the Dirac equation in an oscillating electric field, based on dynamical fermionic Bogoliubov coefficients. In Section \ref{sec:OscElecFld} we present the details of the oscillating electric field and establish the notation. In Section \ref{sec:ResSols} we show different examples of solutions to the Dirac equation, including tuned (resonant) and untuned solutions, solutions for misaligned and aligned electron-positron pair with the electric field, solutions for a non-perturbatively large and also perturbatively small electric field, and discuss the three characteristic time-scales present in all cases. In Section \ref{sec:Floquet} we carry out Floquet analysis of the Dirac equation which reveals the resonant pattern in parameter space. In Section \ref{sec:Secular} we show the appearance at early times of secular terms in the solutions of the Dirac equation when a resonant condition is fulfilled. In Section \ref{sec:RabiMisal} we show that in the case of misaligned electron-positron axis with the direction of electric field, the pair-production rate is exponentially suppressed, and interpret the suppression in terms of exponentially-suppressed Rabi-like oscillations. In Section \ref{sec:RabiAl}  we show that in the case of aligned electron-positron axis with the direction of electric field, the pair-production rate is only linearly suppressed, and interpret the suppression in terms of linearly-suppressed Rabi-like oscillations. In Section \ref{sec:parameters} we discuss the parameter dependence of the pair-production rate, including the dependence on the direction and magnitude of the electron momentum, on the amplitude and frequency of the oscillating electric field, and on the amount of detuning. The detuning is described analytically in terms of Rabi-like oscillations. In Section \ref{sec:Nonrespp} we show that in the detuned regime we recover the result for the occupation numbers for the standard Schwinger effect with a constant electric field, validating our Bogoliubov formalism. In Section \ref{sec:Respp} we propose a tuned scenario in which the Schwinger suppression vanishes, and we can resonantly produce a sizable amount of electron-positron pairs with a realistically small amplitude of oscillations of the electric field. In Section \ref{sec:Concl} we present our conclusions.

In this work we employ natural units in which $\hbar=c=1$. We assume Minkowski spacetime and use the `mostly-plus' metric, 
 $ds^2=\eta_{\mu\nu}dx^\mu dx^\nu=-dt^2+d{\bf x}\cdot d{\bf x}$.
\section{The Dirac spinor in a classical electromagnetic background}
\label{sec:Theory}

We consider a Dirac spinor field in the classical background of a Maxwell field
\begin{equation}
\label{eq:action}
\begin{aligned}
&S=\int d^4 x\mathcal{L}\,,\\
&\mathcal{L}=\left(i\bar{\psi}\slashed D \psi-m\bar{\psi}\psi\right)\,,\\
&\slashed D = \gamma^{\mu}D_{\mu}\,,\qquad\{\gamma^\mu,\gamma^\nu\}=-2\eta^{\mu\nu}\,,\qquad D_{\mu}=\partial_{\mu}-ieA_{\mu}(t,{\bf x})\,.
\end{aligned}
\end{equation}
In the Heisenberg picture, the quantized Dirac spinor obeys the equal-time anti-commutation relations
\begin{equation}
\label{eq:anticom}
\begin{aligned}
\{\hat{\psi}_\alpha(t,{\bf x}),\hat{\psi}_\beta(t,{\bf y})\}=0\,,\qquad\{\hat{\psi}_\alpha(t,{\bf x}),\hat{\pi}_\beta(t,{\bf y})\}=i\delta_{\alpha\beta}\delta^{(3)}({\bf x}-{\bf y})\,, 
\end{aligned}
\end{equation}
where the Dirac spinor conjugate momentum is
\begin{equation}
\label{eq:mom}
\begin{aligned}
\hat{\pi}_\alpha(t,{\bf x})=i\hat{\psi}_\alpha^\dagger(t,{\bf x})\,, 
\end{aligned}
\end{equation}
and $\alpha$ and $\beta$ are the spinor indeces.
The Hamiltonian of the theory is obtained from a Legendre transformation of the action and takes the form
\begin{equation}
\label{eq:Hamilton1}
\begin{aligned}
&\hat{H}=\int d^3{\bf x}\hat{\mathcal{H}}\,,\\
&\hat{\mathcal{H}}=i\hat{\bar{\psi}}\boldsymbol{\gamma}\cdot{\bf D}\hat{\psi}+m\hat{\bar{\psi}}\hat{\psi}-eA_0\hat{\psi}^\dagger\hat{\psi}\,.
\end{aligned}
\end{equation}
The Heisenberg equation (coinciding with the Euler-Lagrange equation) for the Dirac spinor is given by the Dirac equation
\begin{equation}
\label{eq:Dirac1}
\begin{aligned}
\left(i\slashed D -m\right)\hat{\psi}=0\,.
\end{aligned}
\end{equation}

\subsection{Time-dependent anisotropic homogeneous electric background}
\label{sec:TimeDep}

In this paper we are interested in the case of an anisotropic, spatially-homogeneous, time-dependent, non-rotating electric background. To this end we choose the following ansatz for the electromagnetic four-potential
\begin{equation}
\begin{aligned}
&A_{\mu}(t,{\bf x})=(0,{\bf{A}}(t))\,,\\
&{\bf{A}}(t)=(0,0,A_3(t))\,.
\end{aligned}
\end{equation}
implying
\begin{equation}
\begin{aligned}
&{\bf E}(t,{\bf x})=(E_1(t),E_2(t),E_3(t))=(0,0,\dot{A}_3(t))\,, 
\\
&{\bf B}(t,{\bf x})=(B_1(t),B_2(t),B_3(t))=(0,0,0)\,,
\end{aligned}
\end{equation}
where $E_i\equiv F_{0i}$, $B_i\equiv\epsilon^{ijk}F_{jk}/2$, $\epsilon^{ijk}$ is the Levi-Civita symbol and $F_{\mu\nu}=\partial_\mu A_\nu-\partial_\nu A_\mu$. 

The spatial homogeneity of the electric background makes a spatial Fourier expansion of the spinor field appropriate. We expand the Dirac field into its spatial Fourier modes
\begin{equation}
\label{eq:psiFT}
\begin{aligned}
\hat{\psi}(t,{\bf x})=\int \frac{d^3{\bf k}}{(2\pi)^{3/2}}e^{i{\bf k}\cdot{\bf x}}\sum_{l=\pm}\left[\hat{a}_{\bf k}^l\sum_{r=\pm}\begin{pmatrix}
u_{{\bf k}}^{l,r}(t)\chi^r_{\bf k}(t)\\
v_{{\bf k}}^{l,r}(t)\chi^r_{\bf k}(t)
\end{pmatrix}+\hat{b}_{-\bf k}^{l\dagger}\sum_{r=\pm}\begin{pmatrix}
w_{-{\bf k}}^{l,r}(t)\chi^r_{\bf k}(t)\\
y_{-{\bf k}}^{l,r}(t)\chi^r_{\bf k}(t)
\end{pmatrix}\right]\,,
\end{aligned}
\end{equation}
where the time-independent creation and annihilation operators obey the standard anti-commutation relations
\begin{equation}
\label{eq:antic}
\begin{aligned}
&\{\hat{a}_{\bf k}^n,\hat{a}_{\bf q}^l\}=0\,,\quad\{\hat{a}_{\bf k}^n,\hat{a}_{\bf q}^{l\dagger}\}=\delta^{n,l}\delta^{(3)}({\bf k}-{\bf q})\,,\quad\{\hat{b}_{\bf k}^n,\hat{b}_{\bf q}^l\}=0\,,\\
&\{\hat{b}_{\bf k}^n,\hat{b}_{\bf q}^{l\dagger}\}=\delta^{n,l}\delta^{(3)}({\bf k}-{\bf q})\,,\quad\{\hat{a}_{\bf k}^n,\hat{b}_{\bf q}^l\}=0\,,\quad\{\hat{a}_{\bf k}^n,\hat{b}_{\bf q}^{l\dagger}\}=0\,,
\end{aligned}
\end{equation}
implying the normalization conditions for the mode functions $\sum_{l=\pm}(|u^{l,r}_{{\bf k}}(t)|^2+|w^{l,r}_{-{\bf k}}(t)|^2)=1$, $\sum_{l=\pm}(|v^{l,r}_{{\bf k}}(t)|^2+|y^{l,r}_{-{\bf k}}(t)|^2)=1$ for each $r$ after substituting eqs. \eqref{eq:psiFT} and \eqref{eq:antic} into the second expression in eq. \eqref{eq:anticom}. The two-spinors are orthonormal
\begin{equation}
\begin{aligned}
\chi_{\bf k}^{r\dagger}(t)\chi_{\bf k}^{s}(t)=\delta^{rs}\,,
\end{aligned}
\end{equation}
for a given wavenumber
\begin{equation}
\label{eq:wavenumber}
\begin{aligned}
{\bf k}=(k_1,k_2,k_3)\,.
\end{aligned}
\end{equation}
We choose $\chi^r_{\bf k}(t)$ to be the eigenvectors of the generalized-helicity-operator\footnote{Which constitutes one of the novel aspects of our formalism.}\footnote{For the case of alignment of the Dirac-field mode with the electric-field background, $k_1=k_2=0$, $|k_3|=|{\bf k}|$ the symmetric with respect to ${\rm sign}(\kappa_{{\bf k},3}(t))$ eigenvectors of the generalized helicity operator are $\chi^{\pm}_{|{\bf k}|=|k_3|}(t)=(1/2)((1\pm{\rm sign}(\kappa_{{\bf k},3}(t)))(1,0)^T+(1\mp{\rm sign}(\kappa_{{\bf k},3}(t)))(0,1)^T)$. Since $\partial_t\chi^{\pm}_{|{\bf k}|=|k_3|}(t)=\mp\dot{\kappa}_{{\bf k},3}(t)(\delta(\kappa_{{\bf k},3}(t))/2)((1,0)^T-(0,1)^T)$ and $(1\pm{\rm sign}(\kappa_{{\bf k},3}(t)))\delta(\kappa_{{\bf k},3}(t))=\delta(\kappa_{{\bf k},3}(t))/2$, the eigenvectors are time-independent in the sense $\chi^{r\dagger}_{\bf k}(t)\partial_t\chi_{\bf k}^s(t)=0$. This choice of eigenvectors in the alignment case allows for continuous over time $h^r_{\bf k}(t)$ functions in eq. \eqref{eq:omega} for all $m$, including the massless case.}, $\boldsymbol{\sigma}\cdot\boldsymbol{\kappa}_{\bf k}(t)$, 
\begin{equation}
\begin{aligned}
&\boldsymbol{\sigma}\cdot\boldsymbol{\kappa}_{\bf k}(t)\chi^r_{\bf k}(t)=r\kappa_{\bf k}(t)\chi^r_{\bf k}(t),\quad\kappa_{\bf k}(t)=\sqrt{{\boldsymbol{\kappa}_{\bf k}}(t)\cdot{\boldsymbol{\kappa}_{\bf k}}(t)}\,,\quad\boldsymbol{\kappa}_{\bf k}(t)\equiv{\bf k}-e{\bf A}(t)\,,\\
&\chi^+_{\bf k}(t)=\frac{1}{\sqrt{2}}\begin{pmatrix}
\sqrt{1+\dfrac{k_3-eA_3(t)}{\kappa_{\bf k}(t)}}\\
\dfrac{k_1+ik_2}{\sqrt{\kappa_{\bf k}(t)(\kappa_{\bf k}(t)+(k_3-eA_3(t)))}}
\end{pmatrix}\,,\\
&\chi^-_{\bf k}(t)=\frac{1}{\sqrt{2}}\begin{pmatrix}
\dfrac{-k_1+ik_2}{\sqrt{\kappa_{\bf k}(t)(\kappa_{\bf k}(t)+(k_3-eA_3(t)))}}\\
\sqrt{1+\dfrac{k_3-eA_3(t)}{\kappa_{\bf k}(t)}}
\end{pmatrix}\,, \\
&\chi^{r\dagger}_{\bf k}(t)\partial_t\chi_{\bf k}^s(t)=\delta^{r,-s}(rk_1+ik_2)\frac{eE_3(t)}{2\kappa_{\bf k}^2(t)}\,.
\end{aligned}
\end{equation}
Then in the Chiral basis
\begin{equation}
\label{eq:gamma}
\begin{aligned}
&\gamma^{\mu}=
\begin{pmatrix}
0 & \sigma^\mu\\
\bar{\sigma}^\mu &0 
\end{pmatrix}\,,
\qquad \sigma^{\mu}=\left(1_{2\times2},{\boldsymbol \sigma}\right)\,,
\qquad \bar{\sigma}^{\mu}=\left(1_{2\times2},-{\boldsymbol \sigma}\right)\,,\\
&({\boldsymbol \sigma})^1=\begin{pmatrix}
0 & 1\\
1 &0 
\end{pmatrix}\,,\qquad({\boldsymbol \sigma})^2=\begin{pmatrix}
0 & -i\\
i &0 
\end{pmatrix}\,,\qquad({\boldsymbol \sigma})^3=\begin{pmatrix}
1 & 0\\
0 &-1 
\end{pmatrix}\,,
\end{aligned}
\end{equation}
the Dirac equation, eq. \eqref{eq:Dirac1}, takes the form
\begin{equation}
\label{eq:Dirac3}
\begin{aligned}
&i\dot{u}^{l,r}_{\bf k}(t)+r\kappa_{\bf k}(t)u^{l,r}_{\bf k}(t)+\frac{ieE_3(t)}{2\kappa_{\bf k}^2(t)}(-rk_1+ik_2)u^{l,-r}_{\bf k}(t)=mv^{l,r}_{\bf k}(t)\,,\\
&i\dot{v}^{l,r}_{\bf k}(t)-r\kappa_{\bf k}(t)v^{l,r}_{\bf k}(t)+\frac{ieE_3(t)}{2\kappa_{\bf k}^2(t)}(-rk_1+ik_2)v^{l,-r}_{\bf k}(t)=mu^{l,r}_{\bf k}(t)\,,
\end{aligned}
\end{equation}
where the remaining equations of motion can be obtained under the replacement of the pair of mode functions $\{u^{l,r}_{\bf k}(t),v^{l,r}_{\bf k}(t)\}\rightarrow\{w^{l,r}_{\bf k}(t),y^{l,r}_{\bf k}(t)\}$. We note that eq. \eqref{eq:Dirac3} is invariant under the symmetry transformation $\{u^{l,r}_{\bf k}(t),v^{l,r}_{\bf k}(t)\}\rightarrow\{r(u^{l,r}_{\bf k}(t))^*,-r(v^{l,-r}_{\bf k}(t))^*\}$.

The Hamiltonian, eq. \eqref{eq:Hamilton1}, takes the form
\begin{equation}
\begin{aligned}
&\hat{H}(t)=\int d^3{\bf k}\hat{\mathcal{H}}_{\bf k}(t),\\
&\hat{\mathcal{H}}_{\bf k}(t)=\sum_{\begin{aligned}l,l',r=\pm\end{aligned}}
\begin{pmatrix}
\hat{a}_{\bf k}^{l\dagger}&\hat{b}_{-\bf k}^{l}\end{pmatrix}\begin{pmatrix}\mathcal{E}_{\bf k}^{l,l',r}(t)&(\mathcal{F}_{\bf k}^{l,l',r}(t))^*\\\mathcal{F}_{\bf k}^{l,l',r}(t)&\mathcal{G}_{\bf k}^{l,l',r}(t)
\end{pmatrix}
\begin{pmatrix}
\hat{a}_{\bf k}^{l'}\\\hat{b}_{-\bf k}^{l'\dagger}
\end{pmatrix}\,,
\end{aligned}
\end{equation}
with the mode functions of different $r$ appearing separately. Here
\begin{equation}
\begin{aligned}
\mathcal{E}_{\bf k}^{l,l',r}(t)=&\,\,m\left(\left(u_{{\bf k}}^{l,r}(t)\right)^*v_{{\bf k}}^{l',r}(t)+\left(v_{{\bf k}}^{l,r}(t)\right)^*u_{{\bf k}}^{l',r}(t)\right)\\
&+r\kappa_{\bf k}(t)\left(-\left(u_{{\bf k}}^{l,r}(t)\right)^*u_{{\bf k}}^{l',r}(t)+\left(v_{{\bf k}}^{l,r}(t)\right)^*v_{{\bf k}}^{l',r}(t)\right),\\
\mathcal{F}_{\bf k}^{l,l',r}(t)=&\,\,m\left(\left(w_{-{\bf k}}^{l,r}(t)\right)^*v_{{\bf k}}^{l',r}(t)+\left(y_{-{\bf k}}^{l,r}(t)\right)^*u_{{\bf k}}^{l',r}(t)\right)\\
&+r\kappa_{\bf k}(t)\left(-\left(w_{-{\bf k}}^{l,r}(t)\right)^*u_{{\bf k}}^{l',r}(t)+\left(y_{-{\bf k}}^{l,r}(t)\right)^*v_{{\bf k}}^{l',r}(t)\right),\\
\mathcal{G}_{\bf k}^{l,l',r}(t)=&\,\,m\left(\left(w_{-{\bf k}}^{l,r}(t)\right)^*y_{-{\bf k}}^{l',r}(t)+\left(y_{-{\bf k}}^{l,r}(t)\right)^*w_{-{\bf k}}^{l',r}(t)\right)\\
&+r\kappa_{\bf k}(t)\left(-\left(w_{-{\bf k}}^{l,r}(t)\right)^*w_{-{\bf k}}^{l',r}(t)+\left(y_{-{\bf k}}^{l,r}(t)\right)^*y_{-{\bf k}}^{l',r}(t)\right).
\end{aligned}
\end{equation}
For $l=l'$ note that $\mathcal{E}_{\bf k}^{l,l,r}$ and $\mathcal{G}_{\bf k}^{l,l,r}$ are real.

To diagonalize the Hamiltonian at some initial time, $t_i$, we choose the following ansatz for the mode functions
\begin{equation}
\label{eq:InitConds}
\begin{aligned}
&u_{\bf k}^{l,r}(t_i)=\delta^{l,r}h^r_{\bf k}(t_i)\,,\quad v_{\bf k}^{l,r}(t_i)=\delta^{l,r}h^{-r}_{\bf k}(t_i)\,,\\
&w_{-\bf k}^{l,-r}(t_i)=-r\left(u_{\bf k}^{l,r}(t_i)\right)^*=-r\delta^{l,r}h^{r}_{\bf k}(t_i)\,,\quad y_{-\bf k}^{l,-r}(t_i)=r\left(v_{\bf k}^{l,r}(t_i)\right)^*=r\delta^{l,r}h^{-r}_{\bf k}(t_i)\,,
\end{aligned}
\end{equation}
where there is no summation over repeated indeces and
\begin{equation}
\label{eq:omega}
\begin{aligned}
h^r_{\bf k}(t)\equiv\sqrt{\frac{1}{2}\left(1-\frac{r\kappa_{\bf k}(t)}{\omega_{\bf k}(t)}\right)}\,,\quad \omega_{\bf k}(t)\equiv\sqrt{\kappa_{\bf k}^2(t)+m^2}\,.
\end{aligned}
\end{equation}
This ansatz defines the instantaneous vacuum at $t=t_i$, since it diagonalizes the Hamiltonian 
\begin{equation}
\begin{aligned}
&\mathcal{E}^{l,l',r}_{\bf k}(t_i)=\delta^{l,l'}\delta^{l,r}\omega_{\bf k}(t_i)\,,\quad \mathcal{F}^{l,l',r}_{\bf k}(t_i)=0\,,\quad\mathcal{G}^{l,l',r}_{\bf k}(t_i)=-\delta^{l,l'}\delta^{l,r}\omega_{\bf k}(t_i)\,,\\
&\hat{\mathcal{H}}_{\bf k}(t_i)=\begin{pmatrix}
    \hat{a}^{+\dagger}_{\bf k}&\hat{b}^{+}_{-\bf k}&\hat{a}^{-\dagger}_{\bf k}&\hat{b}^{-}_{-\bf k}
\end{pmatrix}
\begin{pmatrix}
\omega_{\bf k}(t_i)&0&0&0\\0&-\omega_{\bf k}(t_i)&0&0\\0&0&\omega_{\bf k}(t_i)&0\\0&0&0&-\omega_{\bf k}(t_i)\,.
\end{pmatrix}
\begin{pmatrix}
    \hat{a}^{+}_{\bf k}\\\hat{b}^{+\dagger}_{-\bf k}\\\hat{a}^{-}_{\bf k}\\\hat{b}^{-\dagger}_{-\bf k}
\end{pmatrix}\,.
\end{aligned}
\end{equation}
We choose to be in the ground state, $|0\rangle$, determined by the annihilation operators
\begin{equation}
\begin{aligned}
\hat{a}^{l}_{\bf k}|0\rangle=0\,,\quad\hat{b}^{l}_{-\bf k}|0\rangle=0\,.
\end{aligned}
\end{equation}
\subsubsection{Four-mode Bogoliubov transformations}
At later times, $t>t_i$, the Dirac spinor takes the generic form
\begin{equation}
\label{eq:psiFTBogo}
\begin{aligned}
\hat{\psi}(t,{\bf x})=\int \frac{d^3{\bf k}}{(2\pi)^{3/2}}e^{i{\bf k}\cdot{\bf x}}&\sum_{l,l'=\pm}\Bigg[\left(\hat{a}_{\bf k}^l\alpha_{\bf k}^{l,l'}(t)-\hat{b}_{-\bf k}^{l\dagger}\beta_{\bf k}^{l,l'}(t)\right)\begin{pmatrix}
h_{{\bf k}}^{l'}(t)\chi^{l'}_{\bf k}(t)\\
h_{{\bf k}}^{-l'}(t)\chi^{l'}_{\bf k}(t)
\end{pmatrix}e^{-i\int_{t_i}^tdt'\omega_{\bf k}(t')}\\
&+\left(\hat{b}_{-\bf k}^{l\dagger}(\alpha_{\bf k}^{l,l'}(t))^*+\hat{a}_{\bf k}^l(\beta_{\bf k}^{l,l'}(t))^*\right)\begin{pmatrix}
-l'h_{{\bf k}}^{l'}(t)\chi^{-l'}_{\bf k}(t)\\
l'h_{{\bf k}}^{-l'}(t)\chi^{-l'}_{\bf k}(t)
\end{pmatrix}e^{i\int_{t_i}^tdt'\omega_{\bf k}(t')}\Bigg]\,,
\end{aligned}
\end{equation}
where the mode functions from eq. \eqref{eq:Dirac1} take the form (there is no summation over repeated indeces)
\begin{equation}
\begin{aligned}
&u_{\bf k}^{l,r}(t)=\alpha_{\bf k}^{l,r}(t)h^r_{\bf k}(t)e^{-i\int_{t_i}^tdt'\omega_{\bf k}(t')}+r(\beta_{\bf k}^{l,-r}(t))^*h^{-r}_{\bf k}(t)e^{i\int_{t_i}^tdt'\omega_{\bf k}(t')}\,,\\
&v_{\bf k}^{l,r}(t)=\alpha_{\bf k}^{l,r}(t)h^{-r}_{\bf k}(t)e^{-i\int_{t_i}^tdt'\omega_{\bf k}(t')}-r(\beta_{\bf k}^{l,-r}(t))^*h^{r}_{\bf k}(t)e^{i\int_{t_i}^tdt'\omega_{\bf k}(t')}\,,\\
&w_{-\bf k}^{l,-r}(t)=-r(\alpha_{\bf k}^{l,r}(t))^*h_{\bf k}^{r}(t)e^{i\int_{t_i}^tdt'\omega_{\bf k}(t')}-\beta_{\bf k}^{l,-r}(t)h_{\bf k}^{-r}(t)e^{-i\int_{t_i}^tdt'\omega_{\bf k}(t')}=-r\left(u_{\bf k}^{l,r}(t)\right)^*\,,\\
&y_{-\bf k}^{l,-r}(t)=r(\alpha_{\bf k}^{l,r}(t))^*h_{\bf k}^{-r}(t)e^{i\int_{t_i}^tdt'\omega_{\bf k}(t')}-\beta_{\bf k}^{l,-r}(t)h_{\bf k}^{r}(t)e^{-i\int_{t_i}^tdt'\omega_{\bf k}(t')}=r\left(v_{\bf k}^{l,r}(t)\right)^*\,,
\end{aligned}
\end{equation}
and the Hamiltonian can be non-diagonal 
\begin{equation}
\begin{aligned}
&\mathcal{E}^{l,l',r}_{\bf k}(t)=\omega_{\bf k}(t)\left((\alpha_{\bf k}^{l,r}(t))^*\alpha_{\bf k}^{l',r}(t)-\beta_{\bf k}^{l,-r}(t)(\beta_{\bf k}^{l',-r}(t))^*\right)\,,\\
&\mathcal{F}^{l,l',r}_{\bf k}(t)=\omega_{\bf k}(t)((\beta_{\bf k}^{l,r}(t))^*\alpha_{\bf k}^{l',r}(t)+\alpha_{\bf k}^{l,-r}(t)(\beta_{\bf k}^{l',-r}(t))^*)\,,\\
&\mathcal{G}^{l,l',r}_{\bf k}(t)=-\omega_{\bf k}(t)\left(\alpha_{\bf k}^{l,r}(t)(\alpha_{\bf k}^{l',r}(t))^*-(\beta_{\bf k}^{l,-r}(t))^*\beta_{\bf k}^{l',-r}(t)\right)\,,\\
&\hat{\mathcal{H}}_{\bf k}(t)=\begin{pmatrix}
    \hat{a}^{+\dagger}_{\bf k}&\hat{b}^{+}_{-\bf k}&\hat{a}^{-\dagger}_{\bf k}&\hat{b}^{-}_{-\bf k}
\end{pmatrix}
U^\dagger_{\bf k}(t)
\begin{pmatrix}
\omega_{\bf k}(t)&0&0&0\\0&-\omega_{\bf k}(t)&0&0\\0&0&\omega_{\bf k}(t)&0\\0&0&0&-\omega_{\bf k}(t)\,.
\end{pmatrix}
U_{\bf k}(t)
\begin{pmatrix}
    \hat{a}^{+}_{\bf k}\\\hat{b}^{+\dagger}_{-\bf k}\\\hat{a}^{-}_{\bf k}\\\hat{b}^{-\dagger}_{-\bf k}
\end{pmatrix}\,,\\
&U_{\bf k}(t)\equiv\begin{pmatrix}
    \alpha_{\bf k}^{+,+}(t)&-\beta_{\bf k}^{+,+}(t)&\alpha_{\bf k}^{-,+}(t)&-\beta_{\bf k}^{-,+}(t)\\
    (\beta_{\bf k}^{+,+}(t))^*&(\alpha_{\bf k}^{+,+}(t))^*&(\beta_{\bf k}^{-,+}(t))^*&(\alpha_{\bf k}^{-,+}(t))^*\\
        \alpha_{\bf k}^{+,-}(t)&-\beta_{\bf k}^{+,-}(t)&\alpha_{\bf k}^{-,-}(t)&-\beta_{\bf k}^{-,-}(t)\\
    (\beta_{\bf k}^{+,-}(t))^*&(\alpha_{\bf k}^{+,-}(t))^*&(\beta_{\bf k}^{-,-}(t))^*&(\alpha_{\bf k}^{-,-}(t))^*
\end{pmatrix}\,.
\end{aligned}
\end{equation}
The matrix $U_{\bf k}(t)$ plays the role of a four-mode Bogoliubov transformation matrix, 
\begin{equation}
\begin{aligned}
&\begin{pmatrix}
    \hat{\tilde{a}}^{+}_{\bf k}(t)\\\hat{\tilde{b}}^{+\dagger}_{-\bf k}(t)\\\hat{\tilde{a}}^{-}_{\bf k}(t)\\\hat{\tilde{b}}^{-\dagger}_{-\bf k}(t)
\end{pmatrix}\equiv U_{\bf k}(t)
\begin{pmatrix}
    \hat{a}^{+}_{\bf k}\\\hat{b}^{+\dagger}_{-\bf k}\\\hat{a}^{-}_{\bf k}\\\hat{b}^{-\dagger}_{-\bf k}
\end{pmatrix}\,,\\
&\{\hat{\tilde{a}}_{\bf k}^n(t),\hat{\tilde{a}}_{\bf q}^l(t)\}=0\,,\quad\{\hat{\tilde{a}}_{\bf k}^n(t),\hat{\tilde{a}}_{\bf q}^{l\dagger}(t)\}=\delta^{n,l}\delta^{(3)}({\bf k}-{\bf q})\,,\quad\{\hat{\tilde{b}}_{\bf k}^n(t),\hat{\tilde{b}}_{\bf q}^l(t)\}=0\,,\\
&\{\hat{\tilde{b}}_{\bf k}^n(t),\hat{\tilde{b}}_{\bf q}^{l\dagger}(t)\}=\delta^{n,l}\delta^{(3)}({\bf k}-{\bf q})\,,\quad\{\hat{\tilde{a}}_{\bf k}^n(t),\hat{\tilde{b}}_{\bf q}^l(t)\}=0\,,\quad\{\hat{\tilde{a}}_{\bf k}^n(t),\hat{\tilde{b}}_{\bf q}^{l\dagger}(t)\}=0\,,
\end{aligned}
\end{equation}
provided it satisfies 
\begin{equation}
\begin{aligned}
U_{\bf k}^*(t)U^T_{\bf k}(t)=\begin{pmatrix}
    1&0&0&0\\0&1&0&0\\0&0&1&0\\0&0&0&1
\end{pmatrix}\,,
\end{aligned}
\end{equation}
yielding the following two real 
\begin{equation}
\label{eq:BogoConst1}
\begin{aligned}
&|\alpha_{\bf k}^{l,l}(t)|^2+|\alpha_{\bf k}^{-l,l}(t)|^2+|\beta_{\bf k}^{l,l}(t)|^2+|\beta_{\bf k}^{-l,l}(t)|^2=1\,,
\end{aligned}
\end{equation}
and two complex 
\begin{equation}
\label{eq:BogoConst2}
\begin{aligned}
&(\alpha_{\bf k}^{l,l}(t))^*\alpha_{\bf k}^{l,-l}(t)+(\alpha_{\bf k}^{-l,l}(t))^*\alpha_{\bf k}^{-l,-l}(t)+(\beta_{\bf k}^{l,l}(t))^*\beta_{\bf k}^{l,-l}(t)+(\beta_{\bf k}^{-l,l}(t))^*\beta_{\bf k}^{-l,-l}(t)=0\,,\\
&\alpha_{\bf k}^{l,l}(t)\beta_{\bf k}^{l,-l}(t)+\alpha_{\bf k}^{-l,l}(t)\beta_{\bf k}^{-l,-l}(t)-\beta_{\bf k}^{l,l}(t)\alpha_{\bf k}^{l,-l}(t)-\beta_{\bf k}^{-l,l}(t)\alpha_{\bf k}^{-l,-l}(t)=0\,,
\end{aligned}
\end{equation}
constraints on the eight complex Bogoliubov coefficients (there is no summation over repeated indeces in eqs. \eqref{eq:BogoConst1} and \eqref{eq:BogoConst2}). Note that the same constraints are obtained from eq. \eqref{eq:BogoConst2} for $l=+$ and $l=-$. According to eq. \eqref{eq:InitConds}, the initial conditions for the Bogoliubov coefficients (respecting the constraint equations, eqs. \eqref{eq:BogoConst1} and \eqref{eq:BogoConst2}) are
\begin{equation}
\label{eq:BogInit}
\begin{aligned}
\alpha_{\bf k}^{l,l'}(t_i)=\delta^{l,l'}\,,\qquad\beta_{\bf k}^{l,l'}(t_i)=0\,.
\end{aligned}
\end{equation}

The evolution equations for the Bogoliubov coefficients also respect the constraints given in eqs. \eqref{eq:BogoConst1} and \eqref{eq:BogoConst2}. To find the evolution equations for the Bogoliubov coefficients, we substitute eq. \eqref{eq:psiFTBogo} into eq. \eqref{eq:Dirac1}, obtaining
\begin{equation}
\label{eq:alphabetaEoM}
\begin{aligned}
\dot{\alpha}^{l,l'}_{\bf k}(t)=\frac{eE_3(t)m}{2\omega_{\bf k}^2(t)}\Bigg[&\frac{k_3-eA_3(t)}{\kappa_{\bf k}(t)}(\beta^{l,-l'}_{\bf k}(t))^*e^{2i\int_{t_i}^tdt'\omega_{\bf k}(t')}\\
&\!\!\!\!\!\!-\frac{(l'k_1+ik_2)\omega_{\bf k}(t)}{\kappa_{\bf k}^2(t)}\left(\frac{\kappa_{\bf k}(t)}{m}(\beta^{l,l'}_{\bf k}(t))^*e^{2i\int_{t_i}^tdt'\omega_{\bf k}(t')}+\alpha^{l,-l'}_{\bf k}(t)\right)\Bigg]\,,\\
(\dot{\beta}^{l,-l'}_{\bf k}(t))^*=-\frac{eE_3(t)m}{2\omega_{\bf k}^2(t)}\Bigg[&\frac{k_3-eA_3(t)}{\kappa_{\bf k}(t)}\alpha^{l,l'}_{\bf k}(t)e^{-2i\int_{t_i}^tdt'\omega_{\bf k}(t')}\\
&\!\!\!\!\!\!+\frac{(l'k_1+ik_2)\omega_{\bf k}(t)}{\kappa_{\bf k}^2(t)}\left(\frac{\kappa_{\bf k}(t)}{m}\alpha^{l,-l'}_{\bf k}(t)e^{-2i\int_{t_i}^tdt'\omega_{\bf k}(t')}-(\beta^{l,l'}_{\bf k}(t))^*\right)\Bigg]\,.
\end{aligned}
\end{equation}
For each $l$ we have a system of four coupled complex first-order ordinary differential equations. We solve them in the following sections. Here we only note that in the limit of a vanishing electric field, $E_3(t)=0$, i.e., when $A_3(t)={\rm const}.$ there is no evolution -- $\alpha_{\bf k}^{l,l'}(t)={\rm const}.$ and $\beta^{l,l'}_{\bf k}(t)={\rm const}.$

Finally, we note that the number of particles
\begin{equation}
\label{eq:particlenumber}
\begin{aligned}
\tilde{n}_{a,\bf k}^l(t)\equiv\langle0|\hat{\tilde{a}}_{\bf k}^{l\dagger}(t)\hat{\tilde{a}}_{\bf k}^{l}(t)|0\rangle=|\beta^{l,l}_{\bf k}(t)|^2+|\beta^{-l,l}_{\bf k}(t)|^2\,,
\end{aligned}
\end{equation}
of momentum $\bf k$ and the number of anti-particles
\begin{equation}
\label{eq:antiparticlenumber}
\begin{aligned}
\tilde{n}_{b,-\bf k}^l(t)\equiv\langle0|\hat{\tilde{b}}_{-\bf k}^{l\dagger}(t)\hat{\tilde{b}}_{-\bf k}^{l}(t)|0\rangle=|\beta^{l,l}_{\bf k}(t)|^2+|\beta^{-l,l}_{\bf k}(t)|^2\,,
\end{aligned}
\end{equation}
of momentum $-\bf k$ are identically equal to each other
\begin{equation}
\begin{aligned}
\tilde{n}_{a,\bf k}^l(t)=\tilde{n}_{b,-\bf k}^l(t)\,,
\end{aligned}
\end{equation}
for the same $l$. There is no summation over repeated indeces. According to the constraint in eq. \eqref{eq:BogoConst1}, the Pauli exclusion principle holds, i.e., the particle (and anti-particle) occupation number cannot exceed unity
\begin{equation}
\begin{aligned}
0\leq\tilde{n}_{a,\bf k}^l(t)\leq1\,,\quad 0\leq\tilde{n}_{b,-\bf k}^l(t)\leq1\,.
\end{aligned}
\end{equation}

\section{The oscillating electric background}
\label{sec:OscElecFld}

\begin{figure}
\centering
\includegraphics[width=.8\textwidth]{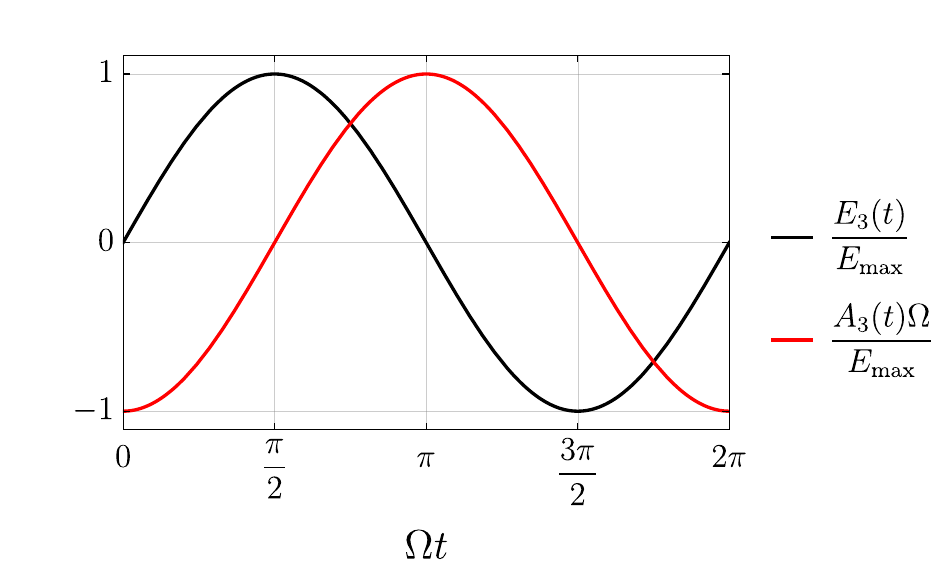}
\caption{The harmonic electric field background, $E_3(t)=E_{\rm max}\sin\left(\Omega t\right)$, and its corresponding vector potential, $A_3(t)=-(E_{\rm max}/\Omega)\cos\left(\Omega t\right)$.}
\label{fig:Eback}
\end{figure}

We now focus on the production of Dirac fermions by a harmonic in time and spatially homogeneous, non-rotating electric field -- a process we refer to as the Resonant Schwinger effect.

To this end we assume that the vector potential from Section \ref{sec:TimeDep} oscillates in time
\begin{equation}
\label{eq:Aper}
\begin{aligned}
A_3(t)=-\frac{E_{\rm max}}{\Omega}\cos\left(\Omega t\right)\,,
\end{aligned}
\end{equation}
where $\Omega$ is the angular frequency of oscillation, and the corresponding period is
\begin{equation}
\begin{aligned}
T\equiv\frac{2\pi}{\Omega}\,.
\end{aligned}    
\end{equation}
Eq. \eqref{eq:Aper} implies that the electric field from Section \ref{sec:TimeDep} is also harmonic
\begin{equation}
\label{eq:Eper}
\begin{aligned}
E_3(t)=\dot{A}_3(t)=E_{\rm max}\sin\left(\Omega t\right)\,,
\end{aligned}
\end{equation}
with an amplitude of oscillations $E_{\rm max}$, see fig. \ref{fig:Eback}.

We next define two dimensionless quantities in terms of the electron mass which we use extensively in the rest of this work. The dimensionless electron mass is defined as
\begin{equation}
\label{eq:mudef}
\begin{aligned}
\tilde{\mu}\equiv\frac{m}{\Omega}\,.
\end{aligned}    
\end{equation}
The dimensionless electric field amplitude is defined as
\begin{equation}
\label{eq:elecampl}
\begin{aligned}
\tilde{\epsilon}\equiv\frac{e E_{\rm max}}{m^2}\,.
\end{aligned}    
\end{equation}
For completeness we give the electron-field angular frequency, see eq. \eqref{eq:omega},
\begin{equation}
\label{eq:omegacos}
\begin{aligned}
\omega_{\bf k}(t)=\Omega\sqrt{\tilde{k}_1^2+\tilde{k}_2^2+\tilde{\mu}^2+\left(\tilde{k}_3+\tilde{\mu}^2\tilde{\epsilon}\cos(\Omega t)\right)^2}\,,
\end{aligned}
\end{equation}
where
\begin{equation}
\label{eq:normalizedmomentumcomponents}
\begin{aligned}
\tilde{k}_1=\frac{k_1}{\Omega}\,,\qquad \tilde{k}_2=\frac{k_2}{\Omega}\,,\qquad \tilde{k}_3=\frac{k_3}{\Omega}\,,
\end{aligned}
\end{equation}
are the dimensionless wavenumber components, see eq. \eqref{eq:wavenumber}.

\subsection{Classicality of the oscillating electric field}

To be allowed to treat the electric field background as classical, the occupation number, $n_{\gamma,\Omega}$, of the photon $\Omega$ mode has to be much greater than unity
\begin{equation}
\begin{aligned}
\label{eq:ngammacond}
n_{\gamma,\Omega}\gg1\,.
\end{aligned}
\end{equation}
Since the energy density of the photon $\Omega$ mode is
\begin{equation}
\begin{aligned}
\rho_{\gamma,\Omega}\sim \left(n_{\gamma,\Omega}+\frac{1}{2}\right)\Omega^4\,,
\end{aligned}
\end{equation}
and also
\begin{equation}
\begin{aligned}
\rho_{\gamma,\Omega}\sim E_{\rm max}^2\,,
\end{aligned}
\end{equation}
eq. \eqref{eq:ngammacond} implies
\begin{equation}
\begin{aligned}
\label{eq:classicalitycondition}
\left(\tilde{\mu}^2\tilde{\epsilon}\right)^2\gg1\,,
\end{aligned}
\end{equation}
has to hold for the oscillating electric field to be classical. In the remainder of this work we use only classical electric fields for which the condition in eq. \eqref{eq:classicalitycondition} holds.

\begin{figure}
\centering
\includegraphics[width=.45\textwidth]{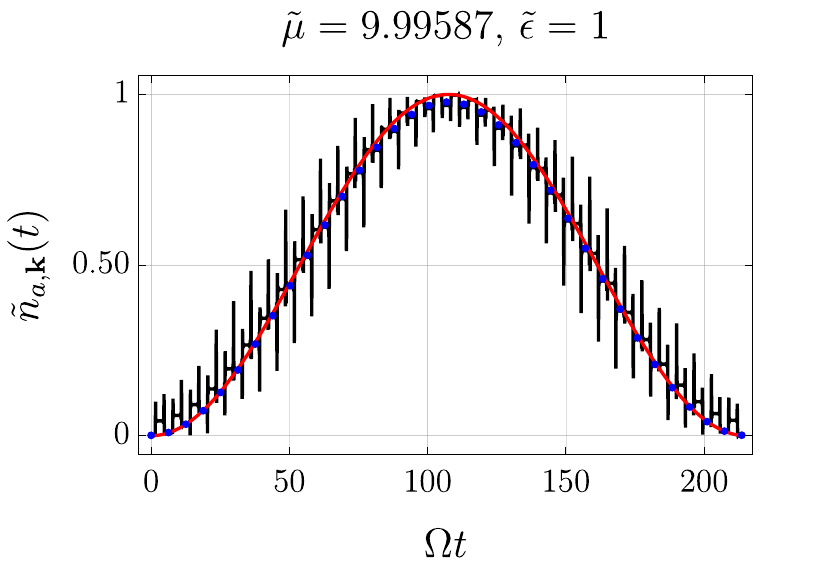}
\quad
\includegraphics[width=.45\textwidth]{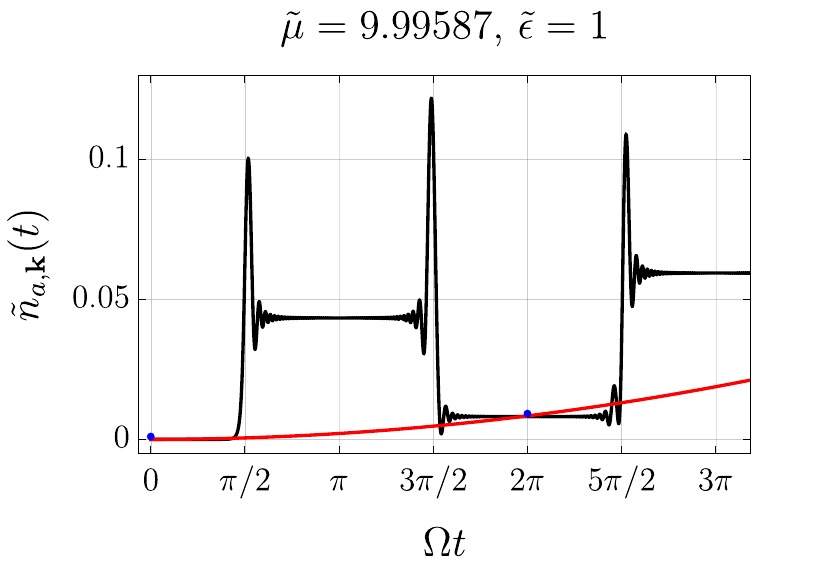}
\caption{In black it is shown the evolution on resonance of the occupation number of the electron-field mode with wavenumber ${\bf k}=0.1\Omega(\sqrt{3/2}/2,1/(2\sqrt{2}),1/\sqrt{2})$, for electric field amplitude $\tilde{\epsilon}=1$ and tuned frequency $\tilde{\mu}=9.99587$ (the detuning parameter is $\delta=0$). In red it is shown $\sin^2(\pi t/(2t_{{\rm max},{\bf k}}))$, see eq. \eqref{eq:tunedmu}. The blue points represent the exact Floquet solution, eq. \eqref{eq:FloqSolution}, at times $t_q=qT=2\pi q/\Omega$, $q\in\mathbb{N}_0$. The evolution involves three time scales. {\bf Left panel:} the long-term periodic evolution with the occupation number increasing to unity and then decreasing to zero. The period of the long-term evolution in the figure is $2t_{{\rm max},{\bf k}}\approx210/\Omega\approx\dfrac{1}{\Omega}\dfrac{\pi^2}{|\sin(\pi((n'/2)-( k_3/\Omega)))|}\exp\left(\dfrac{\pi}{2\tilde{\epsilon}}\right)$, where $n'=130$. In general $n'$ is an integer, and we refer to it as the resonant number. $n'$ is defined in eq. \eqref{eq:resonancesecular}. {\bf Right panel:} the short-term evolution in which two short time scales are visible -- the longer of the two is the background time scale equal to $\pi/\Omega$ and the shorter one is determined by the electron-field angular frequency, $\omega_{\bf k}^{-1}\sim 0.01/\Omega\sim1/(n'\Omega)$. Away from $\Omega t_p\equiv (p+1/2)\pi,\,p\in\mathbb{N}_0$, the evolution is adiabatic, whereas near $t=t_p$ the evolution is non-adiabatic, featuring abrupt changes in the occupation number.}
\label{fig:Tuned}
\end{figure}

\section{Resonant solutions}
\label{sec:ResSols}

We now present a set of solutions to the Bogoliubov equations of motion, eq. \eqref{eq:alphabetaEoM}, covering the various types of evolution. We explicitly show that for specific, i.e., tuned values, of the frequency of the electric-field for a given electric-field amplitude or vice versa, the occupation number of a given electron-field mode can grow resonantly to unity. The rate of growth decreases linearly with lowering the amplitude of the electric field when the axis of the wavevectors of the electron and positron is aligned with the axis of the electric field, as we show in Section \ref{sec:RabiFreqAl}. When the wavevectors and the axis of the electric field are misaligned the rate of growth decreases exponentially with lowering the amplitude, as we show in Section \ref{sec:RabiFreqMisal}. We also explicitly show that pair-particle production can be realized in both the perturbative and non-perturbative regimes, and that in both cases the particle production is non-adiabatic. We finally show that all regimes of resonant particle production are characterized by solutions featuring three time scales -- a long-term resonant time-scale, a shorter electric-field background time-scale, and the shortest electron-field angular frequency time-scale.

\subsection{Tuned solutions}

We find numerically that when the frequency and amplitude of the oscillating electric field are tuned, for a given electric-field amplitude, an electron-field mode with a certain wavenumber, ${\bf k}$, can have an occupation number resonantly evolving with time, i.e.,
\begin{equation}
\label{eq:tunedmu}
    {\rm for}\,\,{\rm tuned}\,\,\tilde{\mu}\,\,{\rm and}\,\,\tilde{\epsilon}\!:\qquad\tilde{n}_{a,{\bf k}}(t)= M_{\bf k}(t)\sin^2\left(\frac{\pi}{2}\frac{t}{t_{{\rm max},{\bf k}}}\right)\leq1\,,
\end{equation}
where $M_{\bf k}(t)\geq0$ involves short term modulations due to non-adiabatic particle production on scales much shorter than the periodic time-scale $t_{{\rm max},{\bf k}}$, see figs. \ref{fig:Tuned}, \ref{fig:Aligned} and \ref{fig:AlignedPerturbative}. In Section \ref{sec:Secular} we show how to determine the tuned electric-field frequency, $\tilde{\mu}$, and electric-field amplitude, $\tilde{\epsilon}$, and in Section \ref{sec:Floquet} we show how to relate $t_{{\rm max},{\bf k}}$ to Floquet exponents. In Sections \ref{sec:RabiMisal} and \ref{sec:RabiAl} we show that the $\sin^2$ dependence can be interpreted as a Rabi-like oscillation and provide an analytic expression for $t_{{\rm max},{\bf k}}$ in terms of the Rabi frequency.

\begin{figure}
\centering
\includegraphics[width=.45\textwidth]{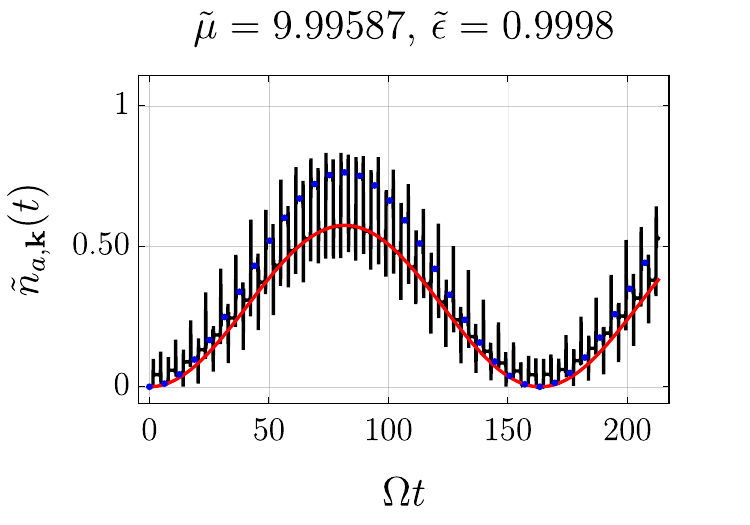}
\quad
\includegraphics[width=.45\textwidth]{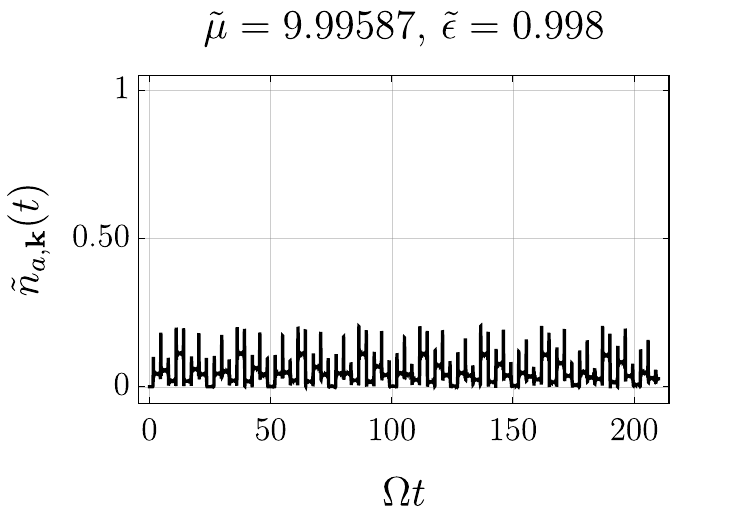}
\caption{In black it is shown the evolution away from resonance of the occupation number of the electron-field mode with wavenumber ${\bf k}=0.1\Omega(\sqrt{3/2}/2,1/(2\sqrt{2}),1/\sqrt{2})$ from fig. \ref{fig:Tuned}, for electric-field frequency $\tilde{\mu}=9.99587$ and de-tuned amplitudes. {\bf Left panel:} the amplitude of the electric field,  $\tilde{\epsilon}=0.9998$, is slightly de-tuned in comparison with the amplitude from fig. \ref{fig:Tuned} (by $\approx0.02\%$; the detuning parameter is $|\delta|\approx0.0125$). The occupation number still resonantly rises to a value of the order unity. In red it is shown $(t^{(\delta)}_{{\rm max},{\bf k}}/t_{{\rm max},{\bf k}})^2\sin^2(\pi t/(2t^{(\delta)}_{{\rm max},{\bf k}}))$, see eq. \eqref{eq:detunedmu}. The blue points represent the exact Floquet solution, eq. \eqref{eq:FloqSolution}, at times $t_q=qT=2\pi q/\Omega$, $q\in\mathbb{N}_0$. {\bf Right panel:} the amplitude of the electric field,  $\tilde{\epsilon}=0.998$, is untuned in comparison with the amplitude from fig. \ref{fig:Tuned} (by $\approx0.2\%$; the detuning parameter is $|\delta|\approx0.125$). The occupation number does not resonantly rise to a value of the order unity.}
\label{fig:DeTuned}
\end{figure}

\subsection{Aligned versus misaligned solutions}

For the tuned solutions, there is a significant difference in the parametric dependences between the case when the electron-field wavevector is aligned with the electric field, ${\bf k}=(0,0,k_3)$, and the case when the electron-field wavevector is misaligned with the electric field, ${\bf k}=(k_1,k_2,k_3)$, $k_1\neq0$ and/or $k_2\neq0$. 

\begin{figure}
\centering
\includegraphics[width=.45\textwidth]{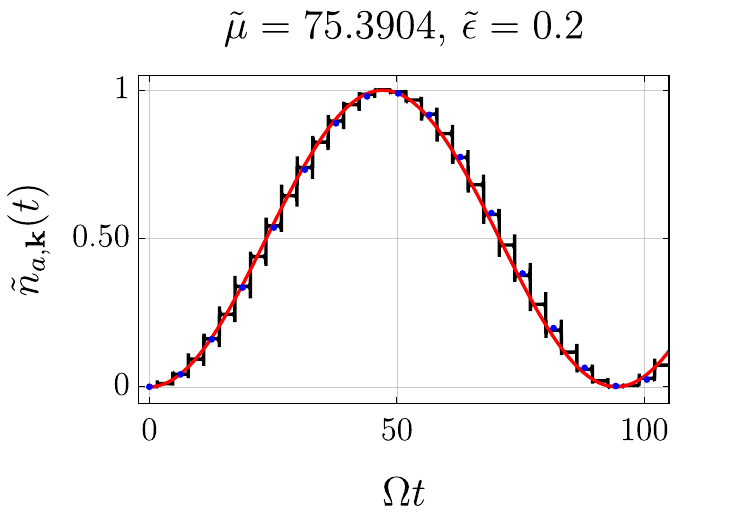}
\quad
\includegraphics[width=.45\textwidth]{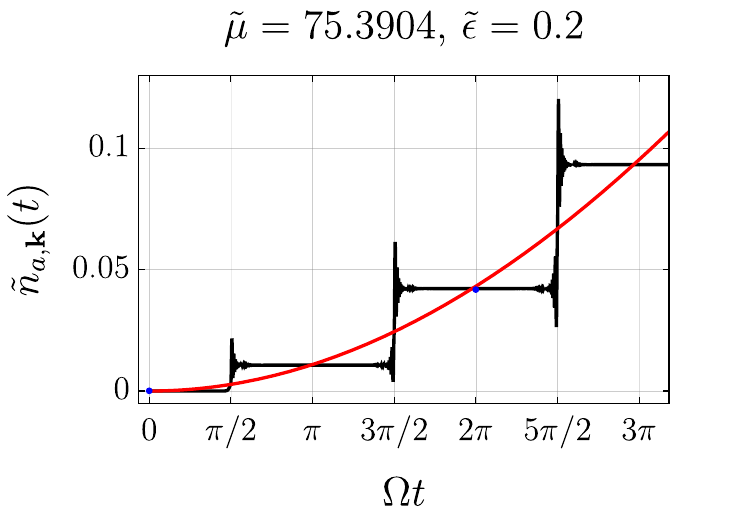}
\caption{In black it is shown the evolution on resonance of the occupation number of the electron-field mode with wavenumber ${\bf k}=10^{-4}\Omega(0,0,1)$, for electric field amplitude $\tilde{\epsilon}=0.2$ and tuned frequency $\tilde{\mu}=75.3904$ (the detuning parameter is $\delta=0$), corresponding to the case when the axis of the electron-positron pair is aligned with the electric field direction, and $\tilde{\epsilon}$ is perturbatively large, $\tilde{\epsilon}\gg\tilde{\mu}^{-1}$. In red it is shown $\sin^2(\pi t/(2t_{{\rm max},{\bf k}}))$ from eq. \eqref{eq:tunedmu}. The blue points depict the exact Floquet solution, eq. \eqref{eq:FloqSolution}, at times $t_q=qT=2\pi q/\Omega$, $q\in\mathbb{N}_0$. {\bf Left panel:} we observe long-term periodic evolution with the occupation number increasing to unity and then decreasing to zero. The period of the long-term evolution in the panel is $2t_{{\rm max},{\bf k}}\approx98/\Omega\approx(2\pi^2/(\tilde{\epsilon}\Omega))(1-(1/n')^2)\approx2\pi^2/(\tilde{\epsilon}\Omega)$, where $n'=1462$. In general $n'$ is an even integer, and we refer to it as the resonant number. $n'$ is defined in eq. \eqref{eq:resonancesecularaligned}. {\bf Right panel:} the short-term evolution in which two short time scales are noticeable -- the longer is the background time scale, $\pi/\Omega$, and the shorter is related to the electron-field angular frequency, $\omega_{\bf k}^{-1}\sim 10^{-3}/\Omega\sim1/(n'\Omega)$. Away from $\Omega t_p\equiv (p+1/2)\pi,\,p\in\mathbb{N}_0$, the evolution is adiabatic, and near $t=t_p$ the evolution is non-adiabatic, exhibiting abrupt changes in the occupation number.}
\label{fig:Aligned}
\end{figure}

In the aligned case we observe that the period of the long-term evolution changes inversely with the amplitude of the electric field, and in particular,
\begin{equation}
\begin{aligned}
\label{eq:tmaxaligned}
\text{for}\,\,{\rm tuned}\,\,\tilde{\mu}\,\,{\rm and}\,\,\tilde{\epsilon},\,\,{\rm aligned},\,\,\text{non-relativistic}\,\,{\bf k}\!:\quad t_{{\rm max},{\bf k}}\approx \frac{\pi^2}{\tilde{\epsilon}\Omega}\,,
\end{aligned}
\end{equation}
see figs. \ref{fig:Aligned} and \ref{fig:AlignedPerturbative}. The ranges of $\tilde{\mu}$, $\tilde{\epsilon}$ and ${\bf k}$ for which tuning is possible in the aligned case are given in Section \ref{sec:parameters}. The expression for $t_{{\rm max},{\bf k}}$ in eq. \eqref{eq:tmaxaligned} is derived analytically in Section \ref{sec:RabiAl}.

For a misaligned electron-field wavevector we find numerically that the period of the long-term evolution depends exponentially on the amplitude of the electric field, and more specifically,
\begin{equation}
\begin{aligned}
\label{eq:tmaxmisaligned}
\text{for}\,\,{\rm tuned}\,\,\tilde{\mu}\,\,{\rm and}\,\,\tilde{\epsilon},\,\,{\rm misaligned},\,\,&\text{non-relativistic}\,\,{\bf k}\!:\\
&\quad t_{{\rm max},{\bf k}}\approx \frac{1}{2\Omega}\frac{\pi^2}{\left|\sin\left(\dfrac{\pi}{2}n'-\pi\dfrac{k_3}{\Omega}\right)\right|}\exp\left(\frac{\pi}{2\tilde{\epsilon}}\right)\,,
\end{aligned}
\end{equation}
see fig. \ref{fig:Tuned}. The ranges of $\tilde{\mu}$, $\tilde{\epsilon}$ and ${\bf k}$ for which tuning is possible in the misaligned case are given in Section \ref{sec:parameters}. The expression for $t_{{\rm max},{\bf k}}$ in eq. \eqref{eq:tmaxmisaligned} is derived analytically in Section \ref{sec:RabiMisal}, including the definition of $n'$. We refer to $n'$ as the resonant number. It is an integer.

\begin{figure}
\centering
\includegraphics[width=.45\textwidth]{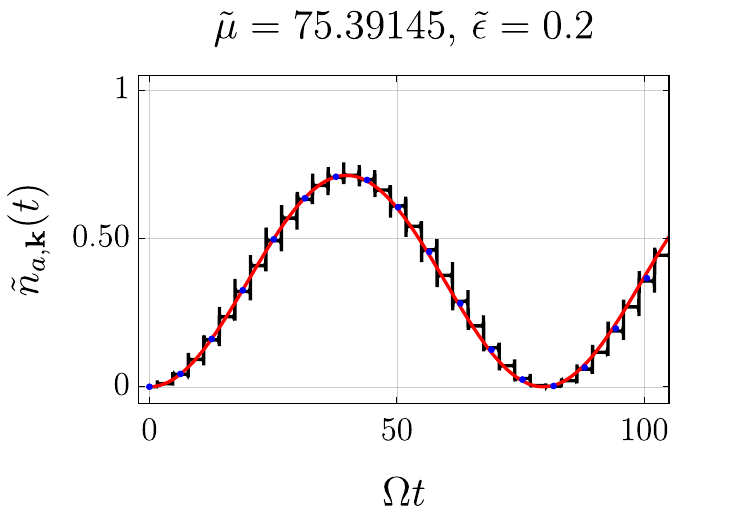}
\quad
\includegraphics[width=.45\textwidth]{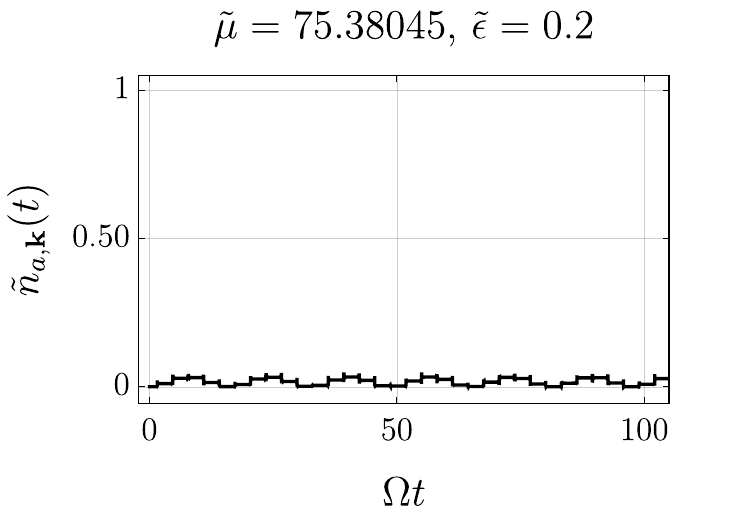}
\caption{In black it is shown the evolution away from resonance of the occupation number of the electron-field mode with wavenumber ${\bf k}=10^{-4}\Omega(0,0,1)$ from fig. \ref{fig:Aligned}, for electric-field amplitude $\tilde{\epsilon}=0.2$ and de-tuned frequency. {\bf Left panel:} the frequency of the electric field,  $\tilde{\mu}=75.39145$, is slightly de-tuned in comparison with the frequency from fig. \ref{fig:Aligned} (by $\approx0.0014\%$; the detuning parameter is $|\delta|\approx0.021$). The occupation number still resonantly rises to a value of the order unity. In red it is shown $(t^{(\delta)}_{{\rm max},{\bf k}}/t_{{\rm max},{\bf k}})^2\sin^2(\pi t/(2t^{(\delta)}_{{\rm max},{\bf k}}))$, see eq. \eqref{eq:detunedmual}. The blue points depict the exact Floquet solution, eq. \eqref{eq:FloqSolution}, at times $t_q=qT=2\pi q/\Omega$, $q\in\mathbb{N}_0$. {\bf Right panel:} the frequency of the electric field,  $\tilde{\mu}=75.38045$, is untuned in comparison with the frequency from fig. \ref{fig:Aligned} (by $\approx0.013\%$; the detuning parameter is $|\delta|\approx0.19$). The occupation number does not resonantly rise to a value of the order unity.}
\label{fig:AlignedDetuned}
\end{figure}

\subsection{Tuned versus untuned solutions}

Furthermore, we find empirically, that when the frequency of the oscillating electric field is slightly de-tuned, for a given electric-field amplitude, the electron-field mode with wavenumber $\bf k$, has an occupation number quasi-resonantly evolving with time. In particular,
\begin{equation}
\label{eq:detunedmu}
\begin{aligned}
    &{\rm for}\,\,{\rm detuned}\,\,\tilde{\mu}\,\,{\rm and}\,\,\tilde{\epsilon},\,{\rm misaligned}\,\,{\bf k}\!:\qquad\\
    & \left(\frac{t^{(\delta)}_{{\rm max},{\bf k}}}{t_{{\rm max},{\bf k}}}\right)^2\sin^2\left(\frac{\pi}{2}\frac{t}{t^{(\delta)}_{{\rm max},{\bf k}}}\right)\lesssim \tilde{n}_{a,{\bf k}}(t)\lesssim\left(\frac{t^{(\delta)}_{{\rm max},{\bf k}}}{t_{{\rm max},{\bf k}}}\right)\sin^2\left(\frac{\pi}{2}\frac{t}{t^{(\delta)}_{{\rm max},{\bf k}}}\right)<1\,,
\end{aligned}
\end{equation}
with a new periodic time-scale
\begin{equation}
\label{eq:tdelta}
\begin{aligned}
t^{(\delta)}_{{\rm max},{\bf k}}=\dfrac{t_{{\rm max},{\bf k}}}{\sqrt{1+\left(\dfrac{2}{\pi}\Omega t_{{\rm max},{\bf k}}\delta\right)^2}}<t_{{\rm max},{\bf k}}\,,
\end{aligned}
\end{equation}
see fig \ref{fig:DeTuned}. The parameter $\delta$ quantifies the amount of detuning and obeys $|\delta|<1/2$. In Section \ref{sec:RabiMisal} we show how to relate the detuned $\tilde{\mu}$ and $\tilde{\epsilon}$ to $\delta$, and in Section \ref{sec:Floquet} we show how to link $t_{{\rm max},{\bf k}}^{(\delta)}$ to Floquet exponents. In Section \ref{sec:RabiMisal} we show that the $(t_{{\rm max},{\bf k}}^{(\delta)}/t_{{\rm max},{\bf k}})^2\sin^2(\pi t/(2t^{(\delta)}_{{\rm max},{\bf k}}))$ dependence can be interpreted as a Rabi-like oscillation and provide an analytic expression for $t_{{\rm max},{\bf k}}^{(\delta)}$ in terms of the generalized Rabi frequency. In general, the greater the detuning $|\delta|$ is, the faster the oscillations are, and the lower the amplitude is. In Section \ref{sec:Floquet} we show that the $(t_{{\rm max},{\bf k}}^{(\delta)}/t_{{\rm max},{\bf k}})\sin^2(\pi t/(2t^{(\delta)}_{{\rm max},{\bf k}}))$ dependence coincides with the Floquet solution.

We also have
\begin{equation}
\label{eq:detunedmual}
\begin{aligned}
{\rm for}\,\,{\rm detuned}\,\,\tilde{\mu}\,\,{\rm and}\,\,\tilde{\epsilon},\,&{\rm aligned}\,\,{\bf k}\!:\\
&\quad\tilde{n}_{a,{\bf k}}(t)\approx M_{\bf k}(t)\left(\frac{t^{(\delta)}_{{\rm max},{\bf k}}}{t_{{\rm max},{\bf k}}}\right)^2\sin^2\left(\frac{\pi}{2}\frac{t}{t^{(\delta)}_{{\rm max},{\bf k}}}\right)<1\,,
\end{aligned}
\end{equation}
where recall from eq. \eqref{eq:tdelta} that $t^{(\delta)}_{{\rm max},{\bf k}}<t_{{\rm max},{\bf k}}$, see fig. \ref{fig:AlignedDetuned}. In Section \ref{sec:RabiAl} we show how to relate the detuned $\tilde{\mu}$ and $\tilde{\epsilon}$ to $\delta$, and also show that the $(t_{{\rm max},{\bf k}}^{(\delta)}/t_{{\rm max},{\bf k}})^2\sin^2(\pi t/(2t^{(\delta)}_{{\rm max},{\bf k}}))$ dependence can be interpreted as a Rabi-like oscillation, providing an analytic expression for $t_{{\rm max},{\bf k}}^{(\delta)}$ in terms of the generalized Rabi frequency. The greater the detuning $|\delta|$ is, the more rapid the oscillations are, and the smaller the amplitude is. In Section \ref{sec:Floquet} we show that the $(t_{{\rm max},{\bf k}}^{(\delta)}/t_{{\rm max},{\bf k}})^2\sin^2(\pi t/(2t^{(\delta)}_{{\rm max},{\bf k}}))$ dependence coincides with the Floquet solution.

\subsection{Solutions in the perturbative versus solutions in the non-perturbative regimes}
\label{sec:PertNonPert}

\begin{figure}
\centering
\includegraphics[width=0.45\textwidth]{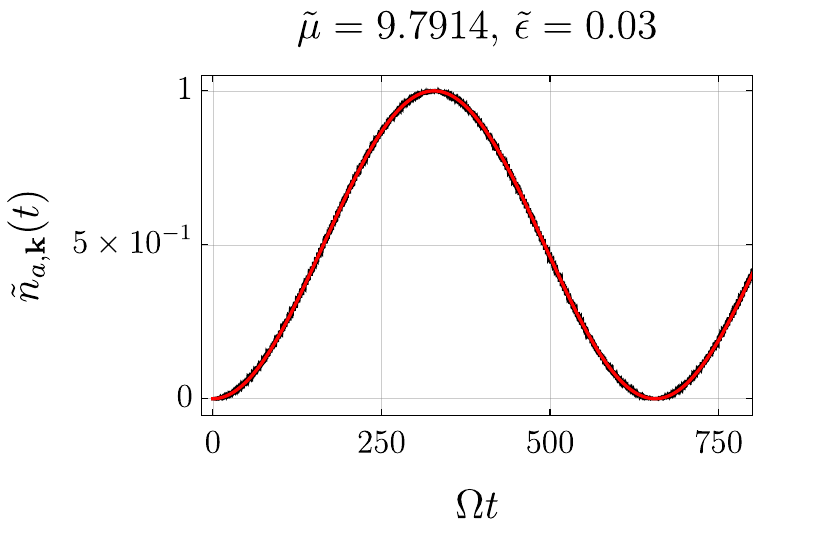}
\quad
\includegraphics[width=0.45\textwidth]{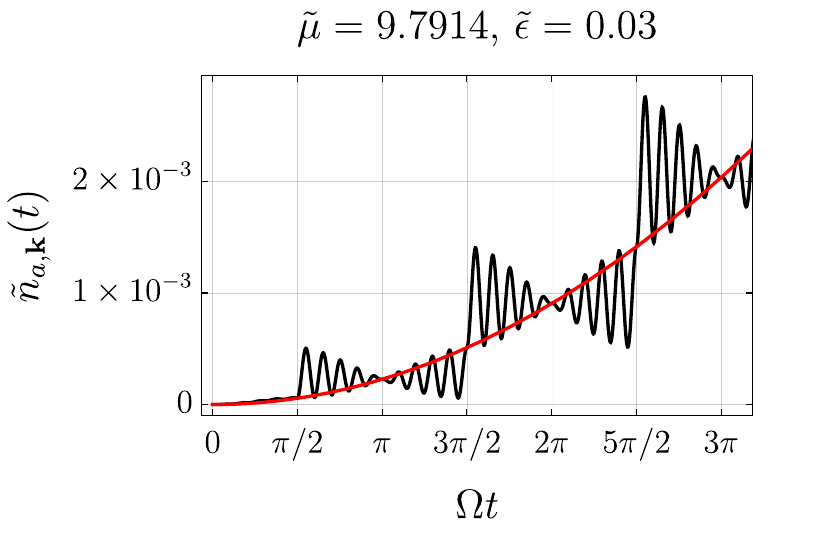}
\caption{In black it is shown the evolution on resonance of the occupation number of the electron-field mode with wavenumber ${\bf k}=10^{-4}\Omega(0,0,1)$, for electric field amplitude $\tilde{\epsilon}=0.03$ and tuned frequency $\tilde{\mu}=9.7914$ (the detuning parameter is $\delta=0$), corresponding to the case when the axis of the electron-positron pair is aligned with the direction of the electric field, and $\tilde{\epsilon}$ is perturbatively small, $\tilde{\epsilon}\ll\tilde{\mu}^{-1}$. In red it is shown $\sin^2(\pi t/(2t_{{\rm max},{\bf k}}))$, see eq. \eqref{eq:tunedmu}. The evolution exhibits three time scales. {\bf Left panel:} the long-term periodic evolution where the occupation number increases to unity and then decreases to zero. The period of the long-term evolution is $2t_{{\rm max},{\bf k}}\approx660/\Omega\approx2\pi^2(1-(1/n')^2)/(\tilde{\epsilon}\Omega)\approx2\pi^2/(\tilde{\epsilon}\Omega)$, with a resonance number $n'=10$. {\bf Right panel:} the short-term evolution where two short time scales can be seen -- the longer of the two is the electric-field time scale equal to $\pi/\Omega$ and the shorter one is due to the electron-field angular frequency, $\omega_{\bf k}^{-1}\sim 0.1/\Omega\sim1/(n'\Omega)$. Similarly to the right panels in figs. \ref{fig:Tuned} and \ref{fig:Aligned}, away from $\Omega t_p\equiv (p+1/2)\pi,\,p\in\mathbb{N}_0$, the evolution is adiabatic, whilst near $t=t_p$ the evolution is non-adiabatic with abrupt changes in the occupation number.}
\label{fig:AlignedPerturbative}
\end{figure}

In the case of a perturbatively-small electric-field background, we observe that the short-term modulations from eq. \eqref{eq:tunedmu} become insignificant, and in particular,
\begin{equation}
    \text{for}\,\,{\rm tuned}\,\,\tilde{\mu},\,\,{\rm and}\,\,{\rm tuned}\,\,\text{perturbative}\,\,\tilde{\epsilon}\ll\frac{1}{\tilde{\mu}} :\qquad M_{\bf k}(t)\rightarrow1\,,
\end{equation}
see fig. \ref{fig:AlignedPerturbative}.

When the electric-field background is perturbatively large, we find numerically that the short-term modulations from eq. \eqref{eq:tunedmu} are sizable and resemble a square wave, and more specifically,
\begin{equation}
    \label{eq:nonpert}
    \text{for}\,\,\text{tuned}\,\,\tilde{\mu},\,\,{\rm and}\,\,{\rm tuned}\,\,\text{non-perturbative}\,\,\tilde{\epsilon}\gtrsim\frac{1}{\tilde{\mu}} :\qquad M_{\bf k}(t)\sim\text{square wave}\,,
\end{equation}
see figs. \ref{fig:Tuned} and \ref{fig:Aligned}. The square-wave pattern can be non-ideal with abrupt overshoots near the transitions, and irregular with a variable amplitude.

In both the perturbative and non-perturbative cases the occupation number is approximately constant away from the points, $t_p$, where $A_3(t_p)=0$, i.e.,
\begin{equation}
\begin{aligned}
\tilde{n}_{a,{\bf k}}(t)\approx \text{const.},\,\,\text{for}\,\,t\neq t_p=\frac{\pi}{\Omega}\left(p+\frac{1}{2}\right),\,\,p\in\mathbb{N}_0\,.
\end{aligned}
\end{equation}
Away from $t_p$ the occupation number is adiabatic. On the other hand, at $t=t_p$, the occupation number undergoes abrupt changes -- it evolves non-adiabatically. This is a manifestation of non-adiabatic particle production at $t=t_p$. It is a consequence of $|\dot{\omega}_{\bf k}|/\omega_{\bf k}^2\gtrsim1$ at $t=t_p$, i.e., the electron field angular frequency evolves non-adiabatically, giving rise to non-adiabatic particle production. Otherwise, for $t\neq t_p$, $|\dot{\omega}_{\bf k}|/\omega_{\bf k}^2\ll1$, i.e., the electron field angular frequency evolves adiabatically, and there is no particle production and the occupation number is constant.

\subsection{Three time scales}
\label{sec:ThreeTimeScales}

The numerical solutions exhibit three time scales which reflect different aspects of the evolution.

The shortest time scale
\begin{equation}
\label{eq:ShortTerm}
    \omega^{-1}_{\bf k}\,,
\end{equation}
is related to the angular frequency, $\omega_{\bf k}$, see eq. \eqref{eq:omegacos} of the electron-field mode functions. Since we consider $\tilde{\mu}>1$, we have $\omega_{\bf k}^{-1}<\Omega^{-1}$. On this time scale there could be small oscillations in the occupation number, see figs. \ref{fig:Tuned}, \ref{fig:Aligned} and \ref{fig:AlignedPerturbative}. We note that on resonance $\omega_{\bf k}^{-1}\sim 1/(n'\Omega)$, due to the resonant conditions, eqs. \eqref{eq:conditionres} and \eqref{eq:conditionresaligned}.

The intermediate time scale
\begin{equation}
\label{eq:Intermediate}
    \frac{\pi}{\Omega}\,,
\end{equation}
is related to the periodicity of the electric field background, see fig. \ref{fig:Eback}. In particular, every time $A_3$ vanishes, when $t=t_p=(\pi/\Omega)(p+(1/2))$, $p\in\mathbb{N}_0$, non-adiabatic particle production takes place, see Section \ref{sec:PertNonPert}. At these instants $\tilde{n}_{a,{\bf k}}$ evolves non-adiabatically, see figs. \ref{fig:Tuned}, \ref{fig:Aligned} and \ref{fig:AlignedPerturbative}.

The longest time scale
\begin{equation}
\label{eq:LongTerm}
    t_{{\rm max},{\bf k}}^{(\delta)}\,,
\end{equation}
is related to the $\sin^2$ dependence of the occupation number, see eqs. \eqref{eq:tunedmu}, \eqref{eq:detunedmu}, \eqref{eq:detunedmual}. On this time scale significant particle production takes place and the occupation number grows from zero to (on resonance) unity, see figs. \ref{fig:Tuned}, \ref{fig:Aligned} and \ref{fig:AlignedPerturbative}. The appearance of the $\sin^2$ dependence can be understood as a Rabi-like oscillation and the size of $t_{{\rm max},{\bf k}}^{(\delta)}$ can be related to the corresponding Rabi frequency as we show in Sections \ref{sec:RabiMisal} and \ref{sec:RabiAl}.

\section{Floquet analysis}
\label{sec:Floquet}

After having discussed the salient features of the resonant solutions for the Bogoliubov coefficients in Section \ref{sec:ResSols} we consider the formal exact solutions to the Dirac equation. More concretely, we now show that the Bogoliubov equations of motion, eq. \eqref{eq:alphabetaEoM}, can be re-cast exactly into a system of ordinary differential equations with periodic coefficients. We consider its formal solutions. Since it is a system of ordinary differential equations with periodic coefficients, the Floquet theorem can be applied. We use the theorem to show explicitly the appearance in parameter space of special regions for which resonance can occur.

We begin by defining the mean angular frequency of a given $\bf k$-mode, by averaging the angular frequency from eq. \eqref{eq:omegacos} over one background oscillation
\begin{equation}
\begin{aligned}
\bar{\omega}_{\bf k}\equiv\frac{1}{T}\int_{t}^{t+T} dt'\omega_{\bf k}(t')\,.
\end{aligned}
\end{equation}
Note that the integrand is periodic due to eq. \eqref{eq:Aper}, $\omega_{\bf k}(t)=\omega_{\bf k}(t+T)=\omega_{\bf k}(t+2T)=...\,$. We then re-scale the Bogoliubov coefficients 
\begin{equation}
\label{eq:baralphabeta}
\begin{aligned}
\bar{\alpha}_{\bf k}^{l,l'}(t)\equiv e^{-i\bar{\omega}_{\bf k}t}{\alpha}_{\bf k}^{l,l'}(t)\,,\qquad \bar{\beta}_{\bf k}^{l,l'}(t)\equiv e^{-i\bar{\omega}_{\bf k}t}{\beta}_{\bf k}^{l,l'}(t)\,,
\end{aligned}
\end{equation}
and re-cast eq. \eqref{eq:alphabetaEoM} into
\begin{equation}
\label{eq:alphabetaEoM2}
\begin{aligned}
&\dot{\bar{\alpha}}^{l,l'}_{\bf k}(t)+i\bar{\omega}_{\bf k}{\bar{\alpha}}^{l,l'}_{\bf k}(t)=\tilde{\Omega}_{\bf k}(t)\left[\left(\tilde{c}_{\bf k}(t)({\bar{\beta}}^{l,-l'}_{\bf k}(t))^*-\tilde{d}_{\bf k}^{l'}(t)({\bar{\beta}}^{l,l'}_{\bf k}(t))^*\right)e^{2i\theta_{\bf k}(t)}-\tilde{f}_{\bf k}^{l'}(t){\bar{\alpha}}^{l,-l'}_{\bf k}(t)\right]\,,\\
&(\dot{\bar{\beta}}^{l,-l'}_{\bf k}(t))^*-i\bar{\omega}_{\bf k}({\bar{\beta}}^{l,-l'}_{\bf k}(t))^*=\\
&\qquad\qquad\qquad\qquad\qquad-\tilde{\Omega}_{\bf k}(t)\left[\left(\tilde{c}_{\bf k}(t){\bar{\alpha}}^{l,l'}_{\bf k}(t)+\tilde{d}_{\bf k}^{l'}(t){\bar{\alpha}}^{l,-l'}_{\bf k}(t)\right)e^{-2i\theta_{\bf k}(t)}-\tilde{f}_{\bf k}^{l'}(t)({\bar{\beta}}^{l,l'}_{\bf k}(t))^*\right]\,,
\end{aligned}
\end{equation}
where we introduce the periodic functions
\begin{equation}
\label{eq:PeriodicFunctions}
\begin{aligned}
&\tilde{\Omega}_{\bf k}(t)\equiv\frac{eE_3(t)m}{2\omega^2_{\bf k}(t)}=\tilde{\Omega}_{\bf k}(t+T)=\tilde{\Omega}_{\bf k}(t+2T)=...\,,\\
&\tilde{c}_{\bf k}(t)\equiv\frac{k_3-eA_3(t)}{\kappa_{\bf k}(t)}=\tilde{c}_{\bf k}(t+T)=\tilde{c}_{\bf k}(t+2T)=...\,,\\
&\tilde{d}_{\bf k}^{l'}(t)\equiv\frac{(l'k_1+ik_2)\omega_{\bf k}(t)}{\kappa_{\bf k}(t)m}=\tilde{d}_{\bf k}^{l'}(t+T)=\tilde{d}_{\bf k}^{l'}(t+2T)=...\,,\\
&\tilde{f}_{\bf k}^{l'}(t)\equiv\frac{(l'k_1+ik_2)\omega_{\bf k}(t)}{\kappa_{\bf k}^2(t)}=\tilde{f}_{\bf k}^{l'}(t+T)=\tilde{f}_{\bf k}^{l'}(t+2T)=...\,,\\
&\theta_{\bf k}(t)\equiv\int_{t_i}^tdt'(\omega_{\bf k}(t')-\bar{\omega}_{\bf k})=\theta_{\bf k}(t+T)=\theta_{\bf k}(t+2T)=...\,.
\end{aligned}
\end{equation}
We define the following Fourier expansions
\begin{equation}
\label{eq:FourierExpan}
\begin{aligned}
&\tilde{\Omega}_{\bf k}(t)\tilde{c}_{\bf k}(t)e^{\pm2i\theta_{\bf k}(t)}\equiv\sum_{n=-\infty}^{\infty}e^{in\Omega t}\mathcal{P}_{{\bf k},n}^\pm\,,\\ 
&\tilde{\Omega}_{\bf k}(t)\tilde{d}_{\bf k}^{l'}(t)e^{\pm2i\theta_{\bf k}(t)}\equiv\sum_{n=-\infty}^{\infty}e^{in\Omega t}\mathcal{Q}_{{\bf k},n}^{l',\pm}\,,\\
&\tilde{\Omega}_{\bf k}(t)\tilde{f}_{\bf k}^{l'}(t)\equiv\sum_{n=-\infty}^{\infty}e^{in\Omega t}\mathcal{R}_{{\bf k},n}^{l'}\,.
\end{aligned}
\end{equation}
Note that $(\mathcal{P}_{{\bf k},n}^{+})^*=\mathcal{P}_{{\bf k},-n}^{-}$, $(\mathcal{Q}_{{\bf k},n}^{l',+})^*=-\mathcal{Q}_{{\bf k},-n}^{-l',-}$ and $(\mathcal{R}_{{\bf k},n}^{l'})^*=-\mathcal{R}_{{\bf k},-n}^{-l'}$.

\begin{figure}
\centering
\includegraphics[width=.55\textwidth]{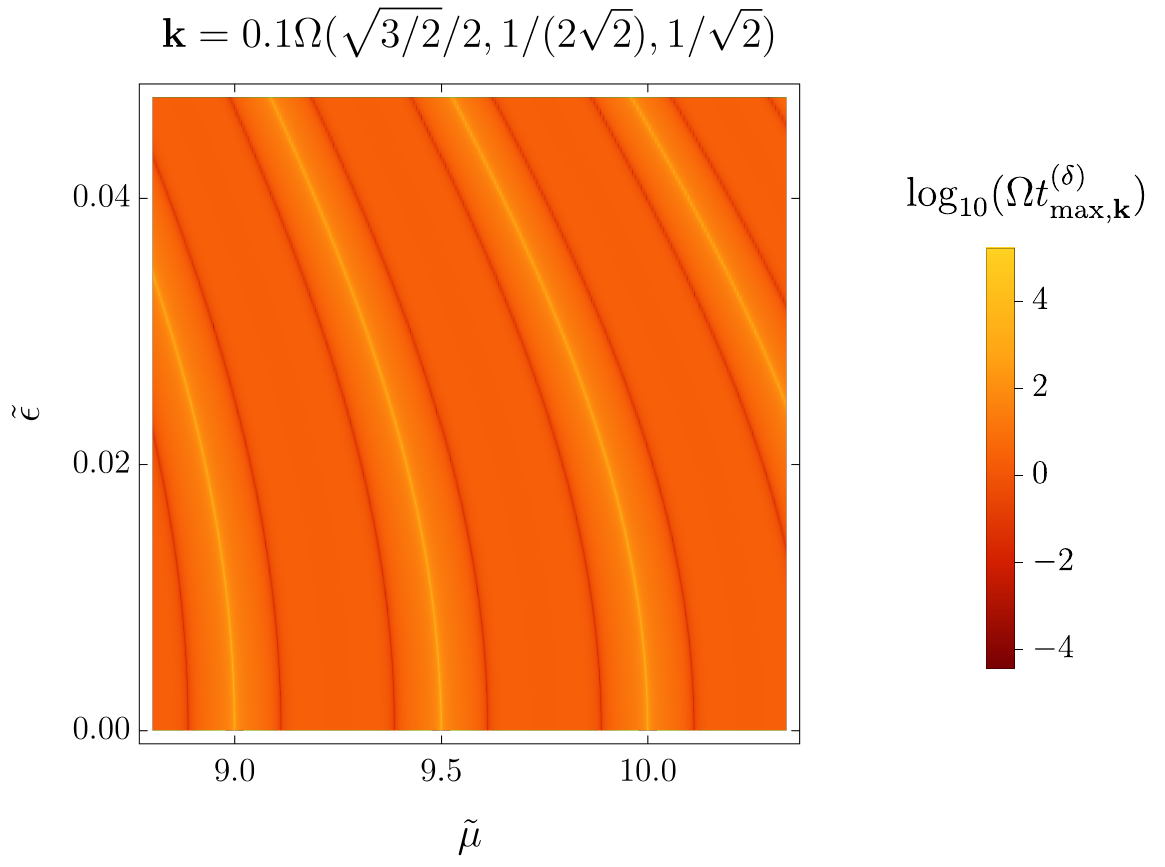}
\caption{The resonant pattern in parameter space for a misaligned, non-relativistic case. In color we have the period of long-term evolution from figs. \ref{fig:Tuned} and \ref{fig:DeTuned}, $t^{(\delta)}_{{\rm max},{\bf k}}$, which is related to the eigenvalues of the matrix in the Floquet solution, eq. \eqref{eq:FloquetEigenvalues}. On the axes we have the re-scaled electron mass, $\tilde{\mu}$, characterizing the frequency of the electric field background, eq. \eqref{eq:mudef}, and $\tilde{\epsilon}$, characterizing the electric field amplitude, eq. \eqref{eq:elecampl}. The resonant pattern consists of bright narrow resonance bands where $t^{(\delta)}_{{\rm max},{\bf k}}$ is maximal (exponentially large), $\delta\rightarrow0$, and the solution for the occupation number is given by the tuned solution in eq. \eqref{eq:tunedmu}. When $\tilde{\mu}\tilde{\epsilon}\ll1$, the resonance occurs for $\tilde{\mu}$ integer or half-integer, since $\bf k$ is misaligned with the axis of the electric field.}
\label{fig:Floquet}
\end{figure}

According to the Floquet theorem, the formal solution to eq. \eqref{eq:alphabetaEoM2} for the initial conditions in eq. \eqref{eq:BogInit} can be written in the Floquet normal form
\begin{equation}
\label{eq:FloqFormalSol}
\begin{aligned}
&\begin{pmatrix}
\bar{\alpha}_{\bf k}^{l,l}(t)\\
\bar{\alpha}_{\bf k}^{l,-l}(t)\\
(\bar{\beta}_{\bf k}^{l,-l}(t))^*\\
(\bar{\beta}_{\bf k}^{l,l}(t))^*
\end{pmatrix}=\mathcal{O}^l_{\bf k}(t,t_i)\begin{pmatrix}
    1\\0\\0\\0
\end{pmatrix}\,,\qquad\mathcal{O}^l_{\bf k}(t,t_i)=P_{\bf k}^l(t)\exp\left(\tilde{\Lambda}^l_{\bf k}(t-t_i)\right)\,,
\end{aligned}
\end{equation}
where the $4\times4$ matrix $P_{\bf k}^l(t)=P_{\bf k}^l(t+T)=P_{\bf k}^l(t+2T)=...$ is periodic, implying that the $4\times4$ complex matrix $\tilde{\Lambda}^l_{\bf k}$ is defined by $\mathcal{O}^l_{\bf k}(t_i+T,t_i)\equiv\exp(\tilde{\Lambda}^l_{\bf k}T)$. The eigenvalues of $\tilde{\Lambda}^l_{\bf k}$ are known as the Floquet exponents. The real parts of the complex eigenvalues are also known as Lyapunov exponents. However, by finding the Floquet solution numerically, we show that the eigenvalues are imaginary.\footnote{We note that the eigenvalues of $\tilde{\Lambda}^l_{\bf k}$ can be found numerically by finding the eigenvalues of $\mathcal{O}^l_{\bf k}(t_i+T,t_i)$. The matrix $\mathcal{O}^l_{\bf k}(t,t_i)$ has as its columns the four independent solutions to eq. \eqref{eq:alphabetaEoM2}, and it can be evolved from $\mathcal{O}^l_{\bf k}(t_i,t_i)=1_4$ to $\mathcal{O}^l_{\bf k}(t_i+T,t_i)$.} 

In particular, the periodic matrix $P^l_{\bf k}(t)$ encodes the short term modulations, determined by the short and intermediate time scales from Section \ref{sec:ThreeTimeScales}, see eqs. \eqref{eq:ShortTerm} and \eqref{eq:Intermediate}. On the other hand, the matrix $\exp\left(\tilde{\Lambda}^l_{\bf k}(t-t_i)\right)$ encodes the long term $\sin^2$ dependence, and the eigenvalues of $\tilde{\Lambda}^l_{\bf k}$ are pure imaginary and related to the longest time scale given in eq. \eqref{eq:LongTerm}. Numerically, we find
\begin{equation}
\begin{aligned}
\tilde{\Lambda}^l_{\bf k}=i\begin{pmatrix}
    \Omega\tilde{\delta} & 0 &-\mathcal{D}_{\bf k}&0\\
        0 & \Omega\tilde{\delta} &0&-\mathcal{D}_{\bf k}\\
        -\mathcal{D}_{\bf k}&0 & -\Omega\tilde{\delta} &0\\
        0&-\mathcal{D}_{\bf k}  &0& -\Omega\tilde{\delta}
\end{pmatrix}\,,\qquad\mathcal{D}_{\bf k}=\sqrt{\left(\dfrac{\pi}{2t^{(\delta)}_{{\rm max},{\bf k}}}\right)^2-\left(\Omega\tilde{\delta}\right)^2}\,,
\end{aligned}
\end{equation}
where
\begin{equation}
\begin{aligned}
\label{eq:deltaaligned}
\text{for}\,\,{\rm aligned}\,\,{\bf k}\!:\quad \tilde{\delta}=\delta\,,
\end{aligned}
\end{equation}
and
\begin{equation}
\begin{aligned}
\label{eq:deltamisaligned}
\text{for}\,\,{\rm misaligned}\,\,{\bf k}\!:\quad \tilde{\delta}=\sqrt{\left(\frac{\pi}{2\Omega t_{{\rm max},{\bf k}}}\right)^2+\delta^2-\frac{\pi}{2\Omega t_{{\rm max},{\bf k}}}\sqrt{\left(\frac{\pi}{2\Omega t_{{\rm max},{\bf k}}}\right)^2+\delta^2}}\,.
\end{aligned}
\end{equation}
Hence, for the four eigenvalues of $\tilde{\Lambda}^l_{\bf k}$, known as the Floquet exponents, we obtain numerically
\begin{equation}
\label{eq:FloquetEigenvalues}
\begin{aligned}
    \lambda^l_{{\bf k},1}=-\lambda^l_{{\bf k},2}=\lambda^l_{{\bf k},3}=-\lambda^l_{{\bf k},4}=\frac{i\pi}{2t_{{\rm max},{\bf k}}^{(\delta)}}\,.
\end{aligned}
\end{equation}

We now note that since exactly $1_{4\times4}=P^l_{\bf k}(t_i)=P^l_{\bf k}(t_i+qT)$ for $q\in\mathbb{N}_0$, we have that exactly
\begin{equation}
\label{eq:FloqSolution}
\begin{aligned}
&\begin{pmatrix}
\bar{\alpha}_{\bf k}^{l,l}(t_i+qT)\\
\bar{\alpha}_{\bf k}^{l,-l}(t_i+qT)\\
(\bar{\beta}_{\bf k}^{l,-l}(t_i+qT))^*\\
(\bar{\beta}_{\bf k}^{l,l}(t_i+qT))^*
\end{pmatrix}=\begin{pmatrix}
    \cos\left(\dfrac{\pi}{2} \dfrac{t_i+qT}{t_{{\rm max},{\bf k}}^{(\delta)}}\right)+i\dfrac{2}{\pi}\Omega t_{{\rm max},{\bf k}}^{(\delta)}\tilde{\delta}\sin\left(\dfrac{\pi}{2} \dfrac{t_i+qT}{t_{{\rm max},{\bf k}}^{(\delta)}}\right)\\0\\-i\sqrt{1-\left(\dfrac{2}{\pi}\Omega t_{{\rm max},{\bf k}}^{(\delta)}\tilde{\delta}\right)^2}\sin\left(\dfrac{\pi}{2} \dfrac{t_i+qT}{t_{{\rm max},{\bf k}}^{(\delta)}}\right)\\0
\end{pmatrix}\,,
\end{aligned}
\end{equation}
which we show in figs. \ref{fig:Tuned}, \ref{fig:DeTuned}, \ref{fig:Aligned} and \ref{fig:AlignedDetuned} for $t_i=0$ with the blue points. In eq. \eqref{eq:FloqSolution} we made use of the identity
\begin{equation}
\exp\left(\tilde{\Lambda}^l_{\bf k}t\right)=1_{4\times4}\cos\left(\sqrt{\mathcal{D}_{\bf k}^2+(\Omega\tilde{\delta})^2}t\right)+\tilde{\Lambda}^l_{\bf k}\frac{\sin\left(\sqrt{\mathcal{D}_{\bf k}^2+(\Omega\tilde{\delta})^2}t\right)}{\sqrt{\mathcal{D}_{\bf k}^2+(\Omega\tilde{\delta})^2}}\,.
\end{equation}

\begin{figure}
\centering
\includegraphics[width=.55\textwidth]{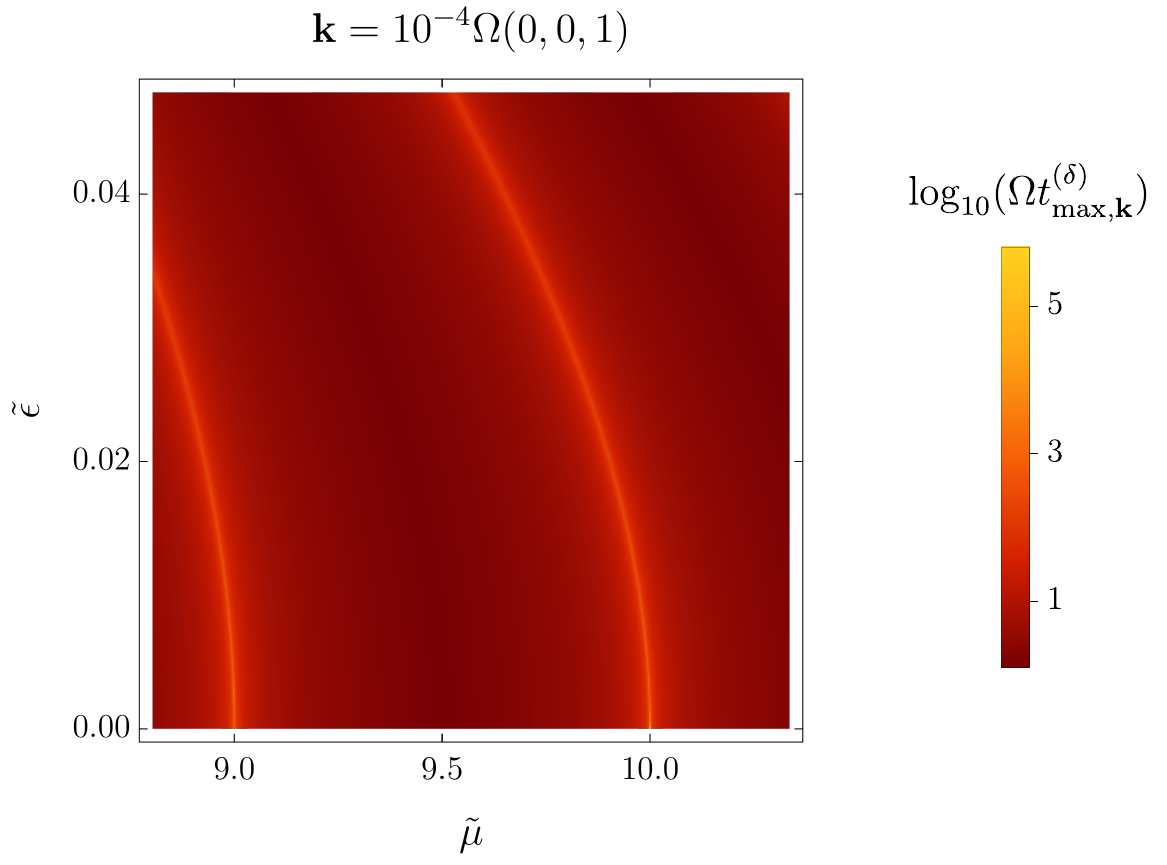}
\caption{The resonant pattern in parameter space for an aligned, non-relativistic case. In color is shown the period of the long-term evolution from figs. \ref{fig:Aligned}, \ref{fig:AlignedDetuned} and \ref{fig:AlignedPerturbative}, $t^{(\delta)}_{{\rm max},{\bf k}}$, related to the eigenvalues of the matrix in the Floquet solution, eq. \eqref{eq:FloquetEigenvalues}. On the horizontal axis we have the re-scaled electron mass, $\tilde{\mu}$, parameterizing the frequency of the electric field background, eq. \eqref{eq:mudef}, and on the vertical axis we have $\tilde{\epsilon}$, parameterizing the electric field amplitude, eq. \eqref{eq:elecampl}. The resonant pattern is comprised by bright narrow resonance bands where $t^{(\delta)}_{{\rm max},{\bf k}}$ is maximal, $\delta\rightarrow0$, and the occupation number is given by the tuned solution in eq. \eqref{eq:tunedmu}. For $\tilde{\mu}\tilde{\epsilon}\ll1$, the resonance occurs when $\tilde{\mu}$ is an integer, since $\bf k$ is aligned with the axis of the electric field..}
\label{fig:FloquetAligned}
\end{figure}

The magnitude of the inverse of the eigenvalues of $\tilde{\Lambda}^l_{\bf k}$, related to $t_{{\rm max},{\bf k}}^{(\delta)}$, see eq. \eqref{eq:FloquetEigenvalues}, is plotted for generic $\tilde{\mu}$ and $\tilde{\epsilon}$ for a misaligned non-relativistic case in fig. \ref{fig:Floquet} and an aligned non-relativistic case in fig. \ref{fig:FloquetAligned}. There is a resonant pattern consisting of narrow resonance bands where $t^{(\delta)}_{{\rm max},{\bf k}}$ is maximal and $\delta\rightarrow0$. Importantly, the resonance occurs when $\tilde{\mu}\tilde{\epsilon}\ll1$ for integer and half-integer values of $\tilde{\mu}$ in the misaligned non-relativistic case, and for integer values of $\tilde{\mu}$ in the aligned relativistic case. We derive these conditions in Sections \ref{sec:Secular}, \ref{sec:RabiMisal} and \ref{sec:RabiAl} and also generalize the resonant conditions for arbitrary $\tilde{\mu}\tilde{\epsilon}$. In Sections \ref{sec:RabiMisal} and \ref{sec:RabiAl} we derive the resonant values of $t^{(\delta)}_{{\rm max},{\bf k}}$ from first principles.

Finally, we note that the Floquet exponents (the eigenvalues of $\tilde{\Lambda}^{l}_{\bf k}$) are purely imaginary, see eq. \eqref{eq:FloquetEigenvalues}. This is expected, since a real part would lead to an exponential growth of the occupation numbers, which is precluded by the Pauli exclusion principle. The purely imaginary exponents give rise only to oscillations of the occupation numbers which is consistent with the Pauli exclusion principle. The frequency of oscillations, i.e., the magnitude of the imaginary Floquet exponents, is correlated with the amplitude of oscillations of the occupation numbers. The greater the frequency, the lower the amplitude. On resonance, the amplitude is maximal (unity, according to the constraint imposed by the Pauli exclusion principle) and the magnitude of the Floquet exponent is minimal. That is why the Floquet exponent, albeit purely imaginary, can be used as an indicator of resonance.

\section{Early-time secular solutions}
\label{sec:Secular}

Having discussed exact numerical solutions in Section \ref{sec:ResSols}, and exact formal solutions based on Floquet theory in Section \ref{sec:Floquet}, we now consider approximate solutions for the Bogoliubov coefficients. In this section we consider the early-time, $|t-t_i|\ll t_{{\rm max},{\bf k}}^{(\delta)}$, approximate solutions which on resonance take the form of secular terms. In Sections \ref{sec:RabiMisal} and \ref{sec:RabiAl} we consider the late-time, $|t-t_i|\sim t_{{\rm max},{\bf k}}^{(\delta)}$, approximate solutions which on and away from resonance take the form of Rabi-like oscillations.

In this section we show that the Bogoliubov coefficients at early times feature a secular term on resonance. We derive the full secular term. The secular term is present at early times when we are in the tuned (resonant) case. In this case, the existence of the secular solution imposes a resonant condition on a combination of the parameters, explaining the integer and half-integer values for the small-amplitude resonance in fig. \ref{fig:Floquet} and the integer values for the small-amplitude resonance in fig. \ref{fig:FloquetAligned}.

In the misaligned case, we derive the effective Bogoliubov equations, which are an approximate version of the exact Bogoliubov equations, and from it derive the secular resonant solutions. On the other hand, in the aligned case, we derive the secular resonant solutions from the exact Bogoliubov equations of motion, without any simplifying assumptions.

\begin{figure}
\centering
\includegraphics[width=.4\textwidth]{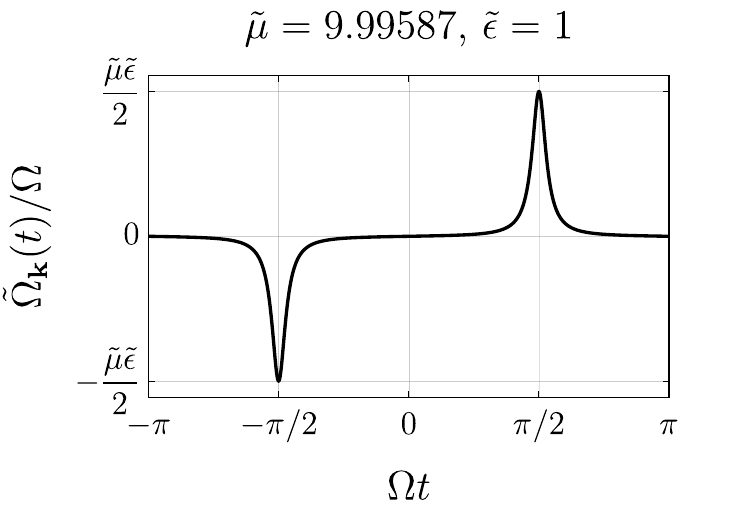}
\includegraphics[width=.4\textwidth]{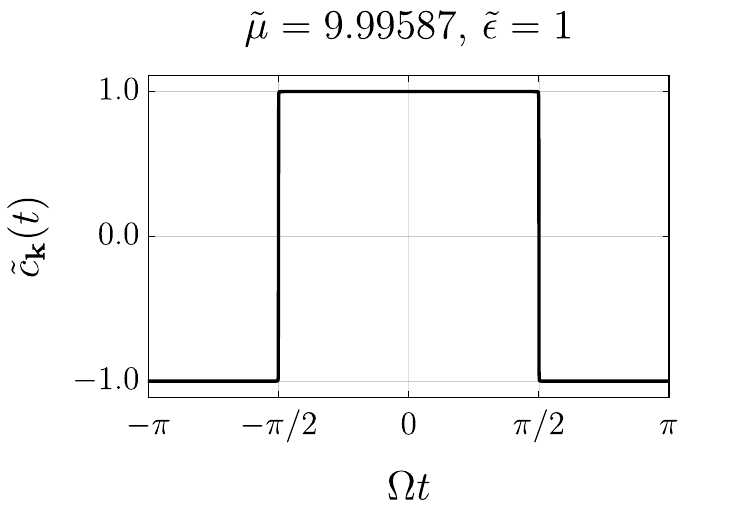}
\caption{The evolution of the periodic function $\tilde{\Omega}_{\bf k}(t)$, which we refer to as the Rabi coefficient (left panel, see also eq. \eqref{eq:Omegakmisal}) and the periodic function $\tilde{c}_{\bf k}(t)$ (right panel, see also eq. \eqref{eq:ckmisal}). The parameters are for the misaligned case given in fig. \ref{fig:Tuned}. $\tilde{\Omega}_{\bf k}(t)$ has the shape of two Lorentzians of opposite signs centered at $\Omega t\approx \pm\big((\pi/2)+(\tilde{k}_3/(\tilde{\mu}^2\tilde{\epsilon}))\big)\approx\pm\Omega t_{\bf k}$, see eq. \eqref{eq:tk}, with half-width at half-maximum $1/(\tilde{\mu}\tilde{\epsilon})$ and height $\pm\Omega\tilde{\mu}\tilde{\epsilon}/2$. $\tilde{c}_{\bf k}(t)$ in the limit of eq. \eqref{eq:conditionmisalignedcase} resembles a square wave varying between $-1$ and $1$, with a period $2\pi/\Omega$.}
\label{fig:Omegat}
\end{figure}

We begin by re-scaling the Bogoliubov coefficients 
\begin{equation}
\label{eq:tildealphabeta}
\begin{aligned}
\tilde{\alpha}_{\bf k}^{l,l'}(t)\equiv {\alpha}_{\bf k}^{l,l'}(t)e^{-i\int_{t_i}^t{\omega}_{\bf k}(t')dt'}\,,\qquad \tilde{\beta}_{\bf k}^{l,l'}(t)\equiv {\beta}_{\bf k}^{l,l'}(t)e^{-i\int_{t_i}^t{\omega}_{\bf k}(t')dt'}\,,
\end{aligned}
\end{equation}
and re-casting eq. \eqref{eq:alphabetaEoM} into\footnote{Note that the system in eq. \eqref{eq:alphabetaEoM2v2} is appropriate for numerical analysis, since it lacks exponential factors.}
\begin{equation}
\label{eq:alphabetaEoM2v2}
\begin{aligned}
&\dot{\tilde{\alpha}}^{l,l'}_{\bf k}(t)+i{\omega}_{\bf k}(t){\tilde{\alpha}}^{l,l'}_{\bf k}(t)=\tilde{\Omega}_{\bf k}(t)\left[\left(\tilde{c}_{\bf k}(t)({\tilde{\beta}}^{l,-l'}_{\bf k}(t))^*-\tilde{d}_{\bf k}^{l'}(t)({\tilde{\beta}}^{l,l'}_{\bf k}(t))^*\right)-\tilde{f}_{\bf k}^{l'}(t){\tilde{\alpha}}^{l,-l'}_{\bf k}(t)\right]\,,\\
&(\dot{\tilde{\beta}}^{l,-l'}_{\bf k}(t))^*-i{\omega}_{\bf k}(t)({\tilde{\beta}}^{l,-l'}_{\bf k}(t))^*=-\tilde{\Omega}_{\bf k}(t)\left[\left(\tilde{c}_{\bf k}(t){\tilde{\alpha}}^{l,l'}_{\bf k}(t)+\tilde{d}_{\bf k}^{l'}(t){\tilde{\alpha}}^{l,-l'}_{\bf k}(t)\right)-\tilde{f}_{\bf k}^{l'}(t)({\tilde{\beta}}^{l,l'}_{\bf k}(t))^*\right]\,,
\end{aligned}
\end{equation}
where $\tilde{\Omega}_{\bf k}(t)$, $\tilde{c}_{\bf k}(t)$, $\tilde{d}^{l'}_{\bf k}(t)$, $\tilde{f}^{l'}_{\bf k}(t)$ are defined in eq. \eqref{eq:PeriodicFunctions}.

\subsection{Secular terms in the misaligned case}
\label{sec:SecularMisal}

In the misaligned case $k_1\neq0$, $k_2\neq0$, $k_3\neq0$, implying that in addition to $\tilde{c}_{\bf k}(t)\neq0$, we have $\tilde{d}^{l'}_{\bf k}(t)\neq0$ and $\tilde{f}^{l'}_{\bf k}(t)\neq0$, see eq. \eqref{eq:PeriodicFunctions}. It implies that for a given $l$, all four coupled quantities, $\tilde{\alpha}^{l,l}_{\bf k}(t)$, $\tilde{\alpha}^{l,-l}_{\bf k}(t)$, $\tilde{\beta}^{l,-l}_{\bf k}(t)$, $\tilde{\beta}^{l,l}_{\bf k}(t)$, evolve with time, see eq. \eqref{eq:alphabetaEoM2v2}. We now show that in the non-relativistic non-perturbative limit
\begin{equation}
\label{eq:conditionmisalignedcase}
\begin{aligned}
\sqrt{\tilde{k}_1^2+\tilde{k}_2^2+\tilde{k}_3^2}\ll\tilde{\mu}\ll\tilde{\mu}^2\tilde{\epsilon}
\end{aligned}
\end{equation}
the four coupled quantities effectively decouple into two sets of coupled quantities, $\{\tilde{\alpha}^{l,l}_{\bf k}(t)$, $\tilde{\beta}^{l,-l}_{\bf k}(t)\}$, and $\{\tilde{\alpha}^{l,-l}_{\bf k}(t),\tilde{\beta}^{l,l}_{\bf k}(t)\}$. We next derive the effective dynamics of the two sets of coupled quantities, and then show how the secular solutions emerge.

\subsubsection{Effective dynamics}

\begin{figure}
\centering
\includegraphics[width=.4\textwidth]{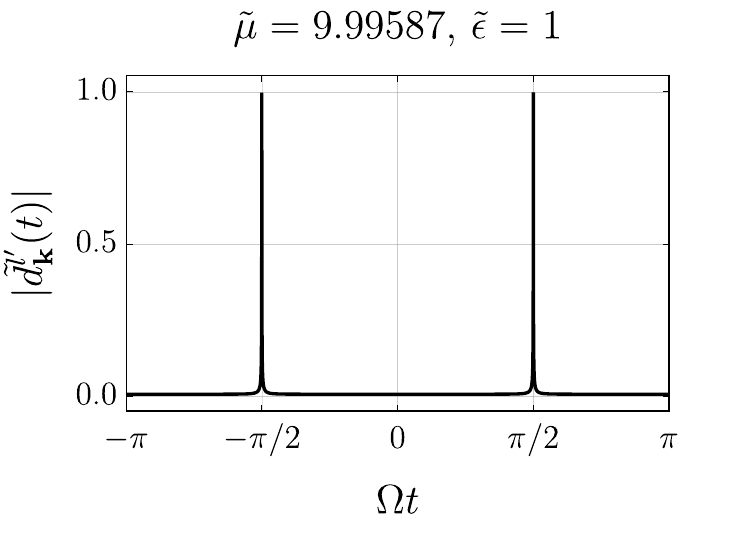}
\includegraphics[width=.4\textwidth]{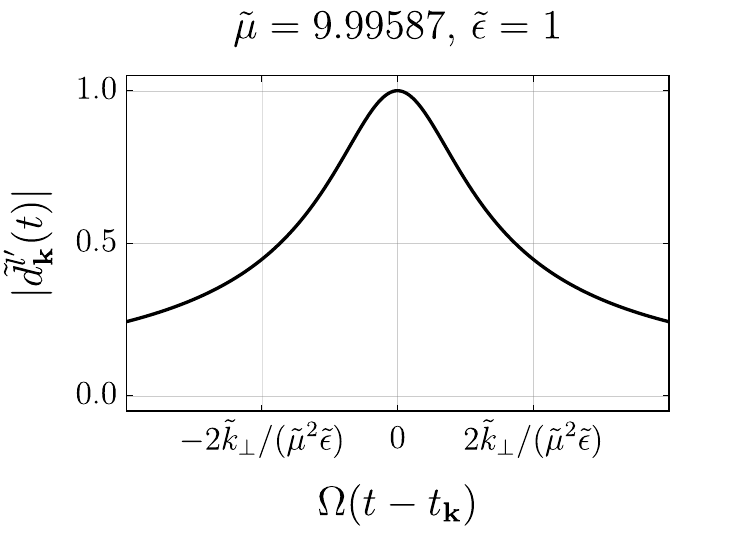}
\caption{The evolution of the periodic function $|\tilde{d}_{\bf k}^{l'}(t)|$ (left panel), see also eq. \eqref{eq:dkmisal}. The parameters are for the misaligned case given in fig. \ref{fig:Tuned}. $|\tilde{d}_{\bf k}^{l'}(t)|$ has the shape of two square-root Lorentzians centered at $\Omega t\approx \pm\big((\pi/2)+(\tilde{k}_3/(\tilde{\mu}^2\tilde{\epsilon}))\big)\approx\pm\Omega t_{\bf k}$, see eq. \eqref{eq:tk}, with (see right panel) half-width at half-maximum $2\tilde{k}_\perp^2/(\tilde{\mu}^2\tilde{\epsilon})\equiv2\sqrt{\tilde{k}_1^2+\tilde{k}_2^2}/(\tilde{\mu}^2\tilde{\epsilon})\ll1$ and height $1$.}
\label{fig:dt}
\end{figure}

In the misaligned case the reason for the emergence of effective dynamics involving two sets of coupled quantities $\{\tilde{\alpha}^{l,l}_{\bf k}(t),\tilde{\beta}^{l,-l}_{\bf k}(t)\}$, and $\{\tilde{\alpha}^{l,-l}_{\bf k}(t),\tilde{\beta}^{l,l}_{\bf k}(t)\}$ for a given $l$ are the special shapes of the functions $\tilde{\Omega}_{\bf k}(t)$, $\tilde{c}_{\bf k}(t)$, $\tilde{d}^{l'}_{\bf k}(t)$ and $\tilde{f}^{l'}_{\bf k}(t)$.

The periodic function from eq. \eqref{eq:PeriodicFunctions}, which we refer to as the Rabi coefficient,
\begin{equation}
\begin{aligned}
\label{eq:Omegakmisal}
\tilde{\Omega}_{\bf k}(t)=\frac{\Omega}{2}\frac{\tilde{\mu}^3\tilde{\epsilon}\sin\left(\Omega t\right)}{\tilde{k}_1^2+\tilde{k}_2^2+\tilde{\mu}^2+\left(\tilde{k}_3+\tilde{\mu}^2\tilde{\epsilon}\cos(\Omega t)\right)^2}\,,
\end{aligned}
\end{equation}
in the non-relativistic non-perturbative limit, eq. \eqref{eq:conditionmisalignedcase}, in the interval $-\pi\leq \Omega t\leq\pi$ reduces approximately to two Lorentzians of opposite signs centered at $\Omega t\approx \pm\big((\pi/2)+(\tilde{k}_3/(\tilde{\mu}^2\tilde{\epsilon}))\big)\approx\pm \Omega t_{\bf k}$, see eq. \eqref{eq:tk}, with half-width at half-maximum $1/(\tilde{\mu}\tilde{\epsilon})$ and height $\pm\Omega\tilde{\mu}\tilde{\epsilon}/2$, see fig. \ref{fig:Omegat}.

The periodic function from eq. \eqref{eq:PeriodicFunctions}
\begin{equation}
\begin{aligned}
\label{eq:ckmisal}
\tilde{c}_{\bf k}(t)=\frac{\tilde{k}_3+\tilde{\mu}^2\tilde{\epsilon}\cos(\Omega t)}{\sqrt{\tilde{k}_1^2+\tilde{k}_2^2+\left(\tilde{k}_3+\tilde{\mu}^2\tilde{\epsilon}\cos(\Omega t)\right)^2}}\,,
\end{aligned}
\end{equation}
in the non-relativistic non-perturbative limit, eq. \eqref{eq:conditionmisalignedcase}, reduces approximately to a square wave varying between $-1$ and $1$, with a period $2\pi/\Omega$, see fig. \ref{fig:Omegat}.

The periodic function from eq. \eqref{eq:PeriodicFunctions}
\begin{equation}
\begin{aligned}
\label{eq:dkmisal}
\tilde{d}^{l'}_{\bf k}(t)=\frac{l'\tilde{k}_1+i\tilde{k}_2}{\tilde{\mu}}\sqrt{1+\dfrac{\tilde{\mu}^2}{\tilde{k}_1^2+\tilde{k}_2^2+\left(\tilde{k}_3+\tilde{\mu}^2\tilde{\epsilon}\cos(\Omega t)\right)^2}}\,,
\end{aligned}
\end{equation}
in the non-relativistic non-perturbative limit, eq. \eqref{eq:conditionmisalignedcase}, in the interval $-\pi\leq t\leq\pi$ reduces approximately to two narrow ($\delta$-function like) square-root Lorentzians centered at $\Omega t\approx \pm \Omega t_{\bf k}$, with half-width at half-maximum $2\tilde{k}_\perp/(\tilde{\mu}^2\tilde{\epsilon})\equiv2\sqrt{\tilde{k}_1^2+\tilde{k}_2^2}/(\tilde{\mu}^2\tilde{\epsilon})\ll1$ and height $1$, see fig. \ref{fig:dt}.

\begin{figure}
\centering
\includegraphics[width=.4\textwidth]{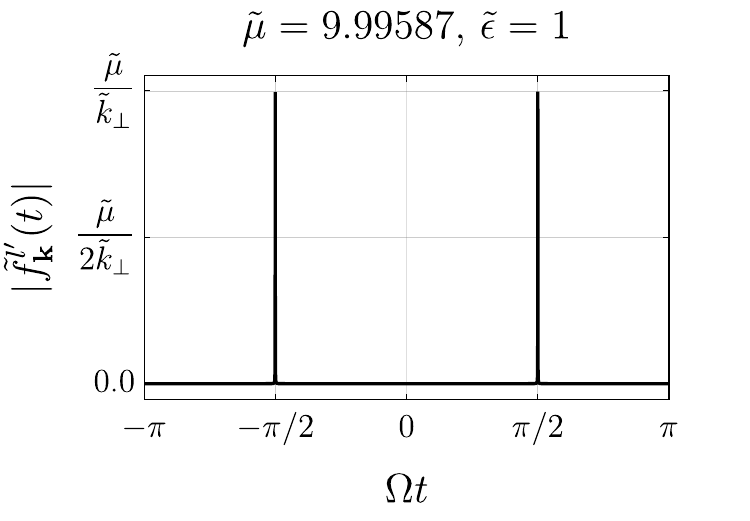}
\includegraphics[width=.4\textwidth]{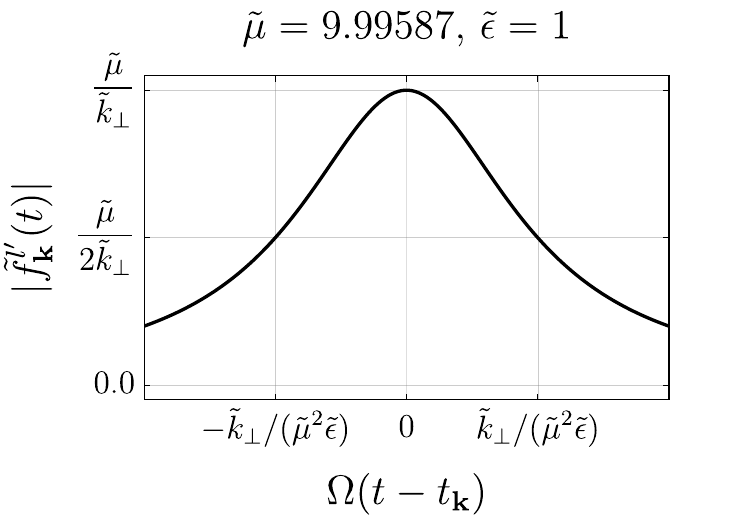}
\caption{The evolution of the periodic function $|\tilde{f}_{\bf k}^{l'}(t)|$ (left panel), see also eq. \eqref{eq:fkmisal}. The parameters are for the misaligned case given in fig. \ref{fig:Tuned}. $|\tilde{f}_{\bf k}^{l'}(t)|$ has the shape of two Lorentzians centered at $\Omega t\approx \pm\big((\pi/2)+(\tilde{k}_3/(\tilde{\mu}^2\tilde{\epsilon}))\big)\approx\pm\Omega t_{\bf k}$, see eq. \eqref{eq:tk}, with (see right panel) half-width at half-maximum $\tilde{k}_\perp/(\tilde{\mu}^2\tilde{\epsilon})\equiv\sqrt{\tilde{k}_1^2+\tilde{k}_2^2}/(\tilde{\mu}^2\tilde{\epsilon})\ll1$ and height $\tilde{\mu}/\tilde{k}_\perp\gg1$.}
\label{fig:ft}
\end{figure}

The periodic function from eq. \eqref{eq:PeriodicFunctions}
\begin{equation}
\begin{aligned}
\label{eq:fkmisal}
\tilde{f}^{l'}_{\bf k}(t)=\frac{l'\tilde{k}_1+i\tilde{k}_2}{\sqrt{\tilde{k}_1^2+\tilde{k}_2^2+\left(\tilde{k}_3+\tilde{\mu}^2\tilde{\epsilon}\cos(\Omega t)\right)^2}}\sqrt{1+\dfrac{\tilde{\mu}^2}{\tilde{k}_1^2+\tilde{k}_2^2+\left(\tilde{k}_3+\tilde{\mu}^2\tilde{\epsilon}\cos(\Omega t)\right)^2}}\,,
\end{aligned}
\end{equation}
in the non-relativistic non-perturbative limit, eq. \eqref{eq:conditionmisalignedcase}, in the interval $-\pi\leq t\leq\pi$ reduces approximately to two narrow ($\delta$-function like) and tall Lorentzians centered at $\Omega t\approx \pm \Omega t_{\bf k}$, with half-width at half-maximum $\tilde{k}_\perp/(\tilde{\mu}^2\tilde{\epsilon})\equiv\sqrt{\tilde{k}_1^2+\tilde{k}_2^2}/(\tilde{\mu}^2\tilde{\epsilon})\ll1$ and height $\tilde{\mu}/\tilde{k}_\perp\gg1$, see fig. \ref{fig:ft}.

The localization of $\tilde{\Omega}(t)$ near $\Omega t=\Omega t_q=\pi/2+q\pi$, where $q\in\mathbb{N}_0$, implies that the evolution of $|\alpha^{l,l'}_{\bf k}|^2$ and $|\beta^{l,l'}_{\bf k}|^2$ happens only near these points, explaining the square-wave-like shape of $M_{\bf k}(t)$ in the non-relativistic, non-perturbative limit, see eq. \eqref{eq:nonpert}.

\begin{figure}
\centering
\includegraphics[height=4.15cm]{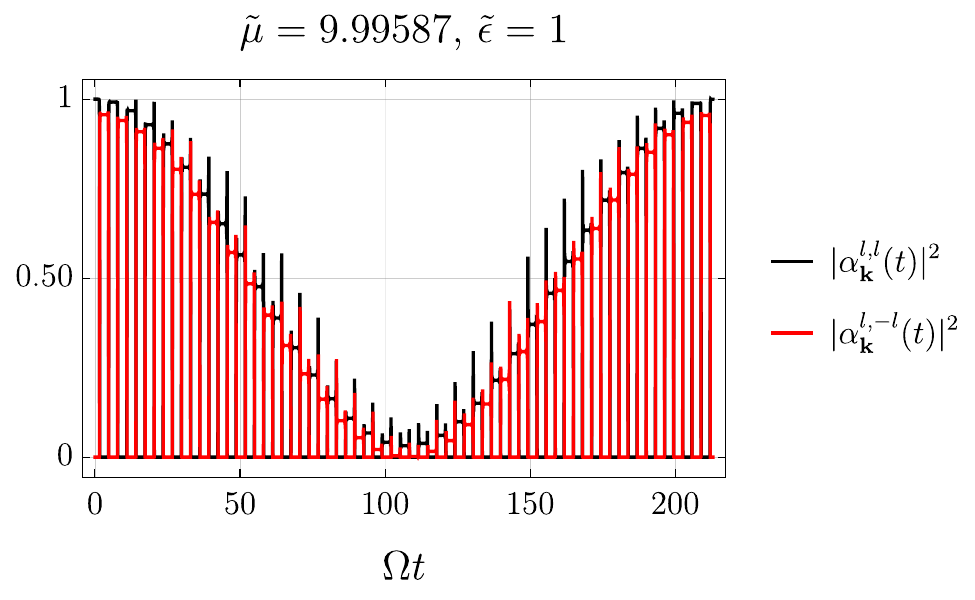}
\quad
\includegraphics[height=4.15cm]{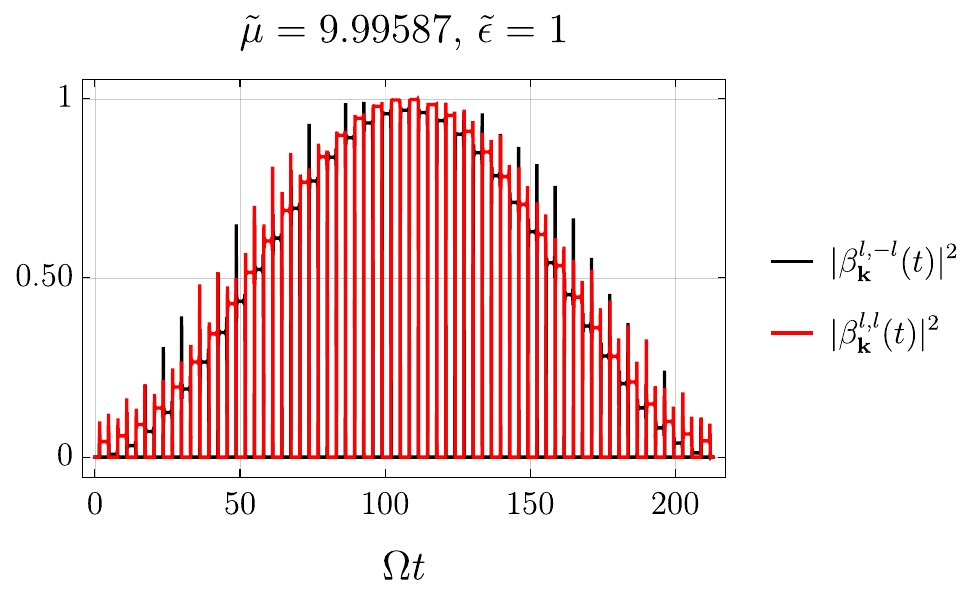}
\caption{The evolution of the absolute value of the Bogoliubov coefficients in the misaligned case. The parameters are from fig. \ref{fig:Tuned}. We note the alternating pattern -- either $\alpha^{l,l}_{\bf k}(t)\neq0$, $\beta^{l,-l}_{\bf k}(t)\neq0$ and $\alpha^{l,-l}_{\bf k}(t)=\beta^{l,l}_{\bf k}(t)=0$, or $\alpha^{l,-l}_{\bf k}(t)\neq0$, $\beta^{l,l}_{\bf k}(t)\neq0$ and $\alpha^{l,l}_{\bf k}(t)=\beta^{l,-l}_{\bf k}(t)=0$. The period of alternation is $\pi/\Omega$, see also fig. \ref{fig:alphabetaseparatemisalzoomin}. This pattern, involving discontinuities in the Bogoliubov coefficients, is due to the $\delta$-function behaviour of $f_{\bf k}^{l'}(t)$ in the misaligned case. Note that $f_{\bf k}^{l'}(t)\neq0$ only in the misaligned case.}
\label{fig:alphabetaseparatemisal}
\end{figure}

\begin{figure}
\centering
\includegraphics[height=4.15cm]{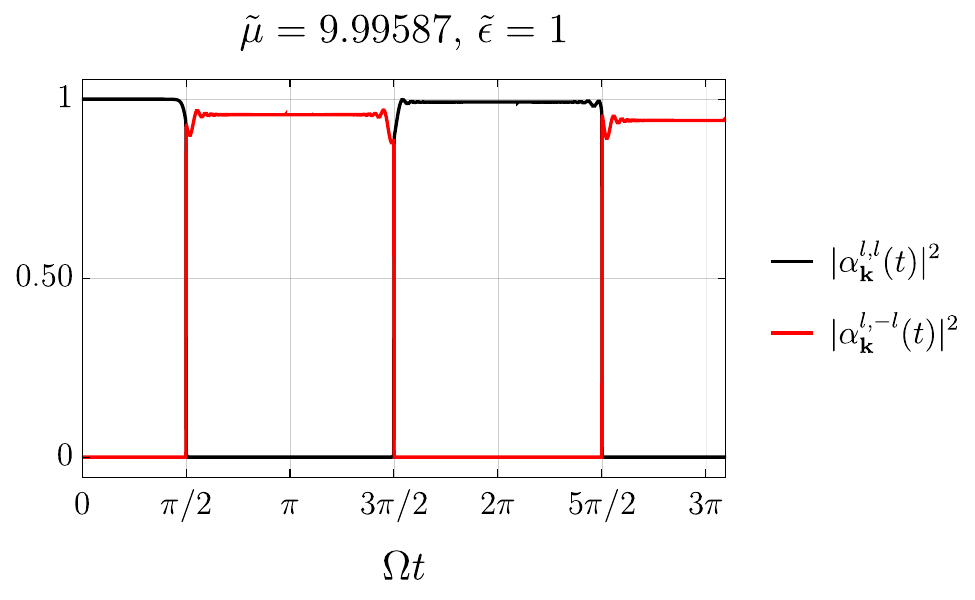}
\quad
\includegraphics[height=4.15cm]{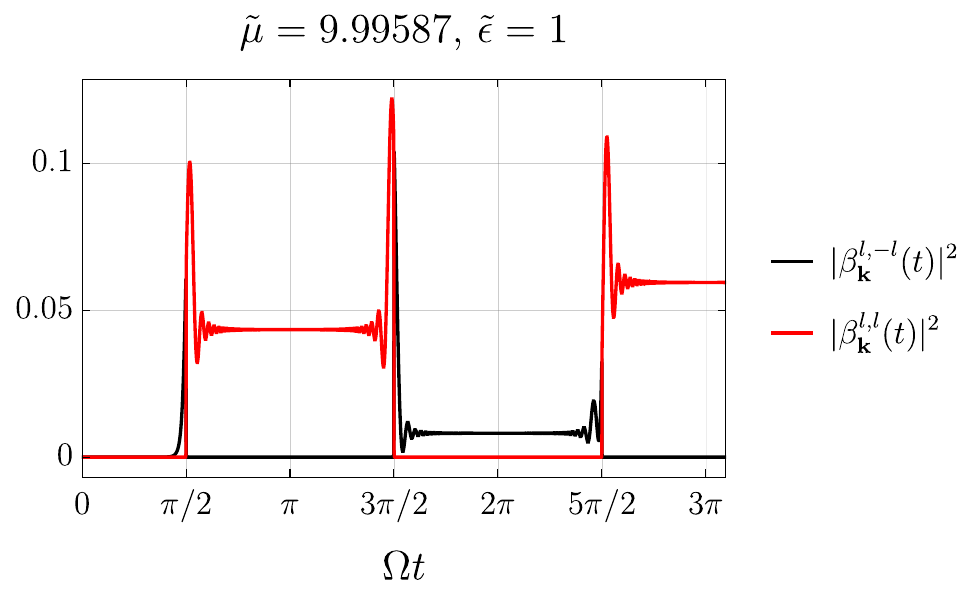}
\caption{Same as fig. \ref{fig:alphabetaseparatemisal}, but for a smaller range of $\Omega t$. One can clearly see the discontinuities in the Bogoliubov coefficients, due to the $\delta$-function behaviour of $\tilde{\Omega}_{\bf k}(t)f_{\bf k}^{l'}(t)$ at $\Omega t=\Omega t_q=\pi/2+q\pi$, where $q\in\mathbb{N}_0$.}
\label{fig:alphabetaseparatemisalzoomin}
\end{figure}

\begin{figure}
\centering
\includegraphics[height=3.8cm]{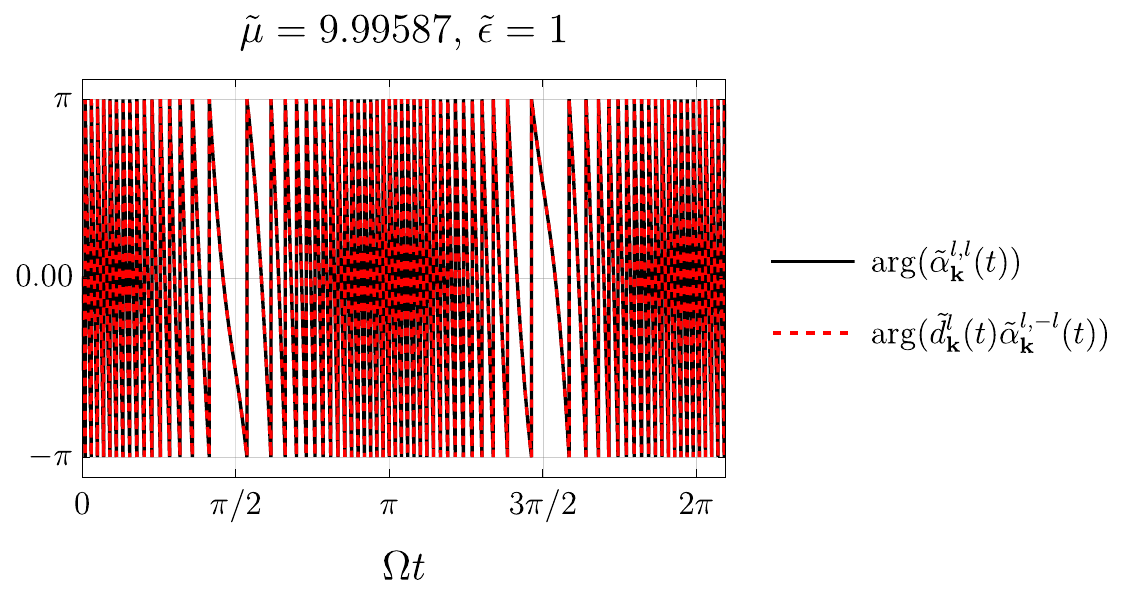}
\quad
\includegraphics[height=3.8cm]{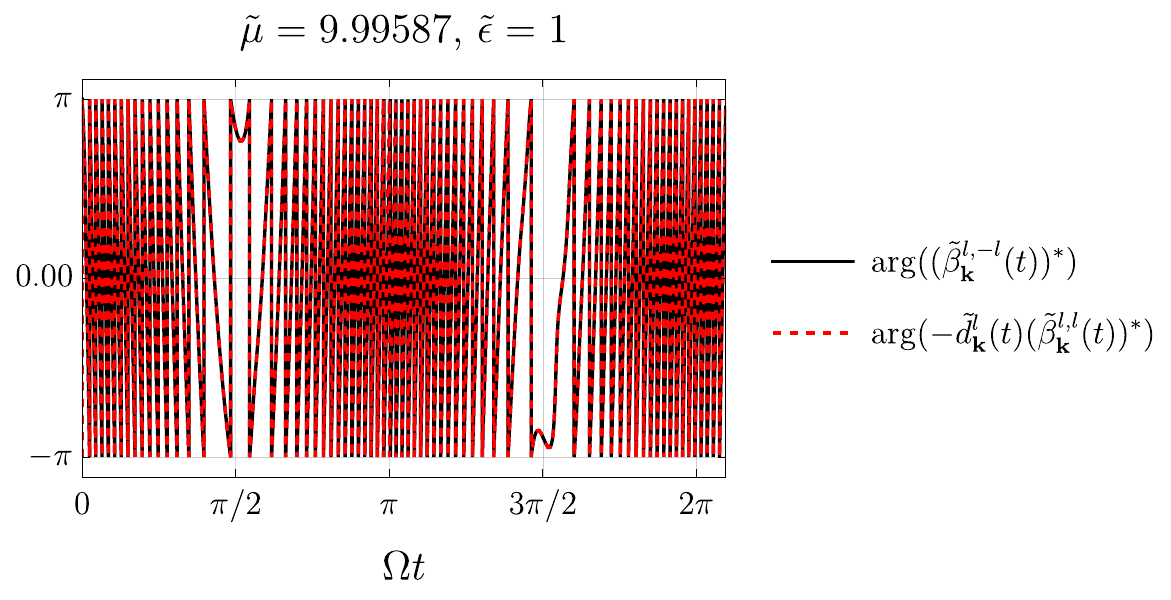}
\caption{The evolution of the argument of the Bogoliubov coefficients in the misaligned case. The parameters are from figs. \ref{fig:alphabetaseparatemisal} and \ref{fig:alphabetaseparatemisalzoomin}. We note the sign difference between the relations among the $\alpha$s and the $\beta$s. It is important for the derivation of the effective equations of motion in the misaligned case, see eq. \eqref{eq:alphabetaEoMeffective} and discussion around it.}
\label{fig:alphabetaarg}
\end{figure}

The $\delta$-function like behavior of $\tilde{d}^{l'}_{\bf k}(t)$ and $\tilde{f}^{l'}_{\bf k}(t)$ at $t_q$ makes the two functions relevant only at these points. Furthermore, since $|\tilde{f}^{l'}_{\bf k}(t)|\gg|\tilde{d}^{l'}_{\bf k}(t)|$, we can ignore $\tilde{d}^{l'}_{\bf k}(t)$. The $\delta$-function like behavior\footnote{We note that $|\tilde{\Omega}_{\bf k}(t)\tilde{f}_{\bf k}^{l'}(t)|\approx\sum_q\delta(t-t_q)$.} of $\tilde{f}^{l'}_{\bf k}(t)$ gives rise to discontinuities in $\alpha^{l,l'}_{\bf k}$ and also in $\beta^{l,l'}_{\bf k}$, see figs. \ref{fig:alphabetaseparatemisal} and \ref{fig:alphabetaseparatemisalzoomin}. In particular, at $t_q$ 
\begin{equation}
\label{eq:discalpha}
\begin{aligned}
\lim_{\epsilon\rightarrow0}|\alpha^{l,l'}_{\bf k}(t_q(1-\epsilon))|\approx\lim_{\epsilon\rightarrow0}|\alpha^{l,-l'}_{\bf k}(t_q(1+\epsilon))|\,,
\end{aligned}
\end{equation}
and
\begin{equation}
\label{eq:discbeta}
\begin{aligned}
\lim_{\epsilon\rightarrow0}|\beta^{l,l'}_{\bf k}(t_q(1-\epsilon))|\approx\lim_{\epsilon\rightarrow0}|\beta^{l,-l'}_{\bf k}(t_q(1+\epsilon))|\,.
\end{aligned}
\end{equation}
Also, because of the initial conditions in eq. \eqref{eq:BogInit},
\begin{equation}
\label{eq:alphavanish}
\begin{aligned}
\alpha^{l,-l}_{\bf k}(t+q\pi)=\alpha^{l,l}_{\bf k}(t+(q+1/2)\pi)\approx0\,,\qquad -\pi/2\leq t\leq\pi/2\,,
\end{aligned}
\end{equation}
and
\begin{equation}
\label{eq:betavanish}
\begin{aligned}
\beta^{l,l}_{\bf k}(t+q\pi)=\beta^{l,-l}_{\bf k}(t+(q+1/2)\pi)\approx0\,,\qquad -\pi/2\leq t\leq\pi/2\,.
\end{aligned}
\end{equation}
Finally, we note that there is a relation between the complex phases of the Bogoliubov coefficients, see fig. \ref{fig:alphabetaarg}. In particular, 
\begin{equation}
\begin{aligned}
\label{eq:Phases}
\arg\tilde{\alpha}^{l,l}_{\bf k}(t)&=\arg(\tilde{d}_{\bf k}^l(t)\tilde{\alpha}^{l,-l}_{\bf k}(t))\,,\\
\arg((\tilde{\beta}^{l,-l}_{\bf k}(t))^*)&=\arg(-\tilde{d}_{\bf k}^l(t)(\tilde{\beta}^{l,l}_{\bf k}(t))^*)\,.
\end{aligned}
\end{equation}
The origin of these phase relations can be understood by considering the right-hand sides of eq. \eqref{eq:alphabetaEoM2v2}. In particular, eq. \eqref{eq:Phases} follows from the vanishing of the round brackets for $l'=-l$ in the right-hand sides of eq. \eqref{eq:alphabetaEoM2v2} at times $t+q\pi$, for $-\pi/2<t<\pi/2$, and from the vanishing of the round brackets for $l'=l$ in the right-hand sides of eq. \eqref{eq:alphabetaEoM2v2} at times $t+(q+1/2)\pi$, for $-\pi/2<t<\pi/2$. This vanishing is consistent with eqs. \eqref{eq:alphavanish} and \eqref{eq:betavanish}.

We note that due to the phase relation among the $\tilde{\beta}$ coefficients in eq. \eqref{eq:Phases} the sign flips of the non-zero $\tilde{\beta}$ every time the exchange in eq. \eqref{eq:discbeta} happens (the extra phase due to the argument of $\tilde{d}^l_{\bf k}(t)$ is present for both the $\tilde{\alpha}$s and the $\tilde{\beta}$s and thus can be ignored). This sign flip cancels the sign flip due to the square wave factor coming from $\tilde{c}_{\bf k}(t)$. The effective Bogoliubov equations become
\begin{equation}
\label{eq:alphabetaEoMeffective}
\begin{aligned}
&\dot{\tilde{\alpha}}^{l,l}_{\bf k}(t)+i{\omega}_{\bf k}(t){\tilde{\alpha}}^{l,l}_{\bf k}(t)=\tilde{\Omega}_{\bf k}(t)({\tilde{\beta}}^{l,-l}_{\bf k}(t))^*\,,\\
&(\dot{\tilde{\beta}}^{l,-l}_{\bf k}(t))^*-i{\omega}_{\bf k}(t)({\tilde{\beta}}^{l,-l}_{\bf k}(t))^*=-\tilde{\Omega}_{\bf k}(t){\tilde{\alpha}}^{l,l}_{\bf k}(t)\,,
\end{aligned}
\end{equation}
where in eq. \eqref{eq:alphabetaEoM2v2} we remove the $\tilde{d}^{l}_{\bf k}(t)$ term due to its smallness, we do not include the $\tilde{f}^{l}_{\bf k}(t)$ term since we consider only the ${\tilde{\alpha}}^{l,l}_{\bf k}(t)$ and ${\tilde{\beta}}^{l,-l}_{\bf k}(t)$ coefficients, and we remove the $\tilde{c}_{\bf k}(t)$ factor because of the $\tilde{\beta}$ sign flips in eq. \eqref{eq:Phases}.

From eq. \eqref{eq:alphabetaEoMeffective} we can derive the effective Bogoliubov equations for the original Bogoliubov coefficients, see eq. \eqref{eq:tildealphabeta},
\begin{equation}
\label{eq:alphabetaorigEoMeffective}
\begin{aligned}
&\dot{{\alpha}}^{l,l}_{\bf k}(t)=\tilde{\Omega}_{\bf k}(t)e^{2i\int_{t_i}^t\omega_{\bf k}(t')dt'}({{\beta}}^{l,-l}_{\bf k}(t))^*\,,\\
&(\dot{{\beta}}^{l,-l}_{\bf k}(t))^*=-\tilde{\Omega}_{\bf k}(t)e^{-2i\int_{t_i}^t\omega_{\bf k}(t')dt'}{{\alpha}}^{l,l}_{\bf k}(t)\,.
\end{aligned}
\end{equation}

We note that with the effective equations of motion given in eqs. \eqref{eq:alphabetaEoMeffective} and \eqref{eq:alphabetaorigEoMeffective} we impose the entire time dependence on $\alpha^{l,l}(t)$ and $\beta^{l,-l}(t)$, whilst $\alpha^{l,-l}(t)=0$ and $\beta^{l,l}(t)=0$.

\subsubsection{Secular solutions}

To make further progress we differentiate the effective equations of motion, eq. \eqref{eq:alphabetaEoMeffective}, with respect to time
\begin{equation}
\label{eq:alphabettaefectddt}
\begin{aligned}
&\ddot{\tilde{\alpha}}^{l,l}_{\bf k}(t)+i{\omega}_{\bf k}(t)\dot{\tilde{\alpha}}^{l,l}_{\bf k}(t)+i\dot{\omega}_{\bf k}(t){\tilde{\alpha}}^{l,l}_{\bf k}(t)=\tilde{\Omega}_{\bf k}(t)(\dot{\tilde{\beta}}^{l,-l}_{\bf k}(t))^*+\dot{\tilde{\Omega}}_{\bf k}(t)({\tilde{\beta}}^{l,-l}_{\bf k}(t))^*\,,\\
&(\ddot{\tilde{\beta}}^{l,-l}_{\bf k}(t))^*-i{\omega}_{\bf k}(t)(\dot{\tilde{\beta}}^{l,-l}_{\bf k}(t))^*-i\dot{{\omega}}_{\bf k}(t)({\tilde{\beta}}^{l,-l}_{\bf k}(t))^*=-\tilde{\Omega}_{\bf k}(t)\dot{\tilde{\alpha}}^{l,l}_{\bf k}(t)-\dot{\tilde{\Omega}}_{\bf k}(t){\tilde{\alpha}}^{l,l}_{\bf k}(t)\,.
\end{aligned}
\end{equation}
We ignore the terms containing time derivatives of the frequencies, i.e., neglect the terms containing $\dot{\tilde{\omega}}_{\bf k}(t)$ and $\dot{\tilde{\Omega}}_{\bf k}(t)$. Then after expressing $\dot{\tilde{\alpha}}^{l,l}_{\bf k}(t)$ and ${\tilde{\alpha}}^{l,l}_{\bf k}(t)$, and $(\dot{\tilde{\beta}}^{l,-l}_{\bf k}(t))^*$ and $({\tilde{\beta}}^{l,-l}_{\bf k}(t))^*$ from eq. \eqref{eq:alphabetaEoMeffective}, eq. \eqref{eq:alphabettaefectddt} reduces to
\begin{equation}
\begin{aligned}
&\ddot{\tilde{\alpha}}^{l,l}_{\bf k}(t)+({\omega}_{\bf k}^2(t)+\tilde{\Omega}_{\bf k}^2(t)){\tilde{\alpha}}^{l,l}_{\bf k}(t)=0\,,\\
&(\ddot{\tilde{\beta}}^{l,-l}_{\bf k}(t))^*+({\omega}_{\bf k}^2(t)+\tilde{\Omega}_{\bf k}^2(t))({\tilde{\beta}}^{l,-l}_{\bf k}(t))^*=0\,.
\end{aligned}
\end{equation}
For the solutions to this equation to match (to zeroth order in $\tilde{\Omega}_{\bf k}(t)$) the particular solutions of eq. \eqref{eq:alphabetaEoMeffective} we have
\begin{equation}
\begin{aligned}
&{\tilde{\alpha}}^{l,l}_{\bf k}(t)\propto \exp\left(-i\overline{({\omega}_{\bf k}^2(t')+\tilde{\Omega}_{\bf k}^2(t'))^{1/2}}t\right)\,,\\
&{\tilde{\beta}}^{l,-l}_{\bf k}(t)\propto \exp\left(i\overline{({\omega}_{\bf k}^2(t')+\tilde{\Omega}_{\bf k}^2(t'))^{1/2}}t\right)\,,
\end{aligned}
\end{equation}
where we take the averaged frequency (over one background period, $T=2\pi/\Omega$) 
\begin{equation}
\overline{({\omega}_{\bf k}^2(t')+\tilde{\Omega}_{\bf k}^2(t'))^{1/2}}\equiv\frac{1}{T}\int_0^Tdt'({\omega}_{\bf k}^2(t')+\tilde{\Omega}_{\bf k}^2(t'))^{1/2},
\end{equation}
since we ignore terms containing $\dot{{\omega}}_{\bf k}(t)$ and $\dot{\tilde{\Omega}}_{\bf k}(t)$. For the original Bogoliubov coefficients, see eq. \eqref{eq:tildealphabeta}, we then have
\begin{equation}
\label{eq:alphabetaoscmisal}
\begin{aligned}
&{{\alpha}}^{l,l}_{\bf k}(t)\propto \exp\left(i\left(\overline{{\omega}_{\bf k}(t')}-\overline{({\omega}_{\bf k}^2(t')+\tilde{\Omega}_{\bf k}^2(t'))^{1/2}}\right)t\right)\,,\\
&{{\beta}}^{l,-l}_{\bf k}(t)\propto \exp\left(-i\left(\overline{{\omega}_{\bf k}(t')}-\overline{({\omega}_{\bf k}^2(t')+\tilde{\Omega}_{\bf k}^2(t'))^{1/2}}\right)t\right)\,,
\end{aligned}
\end{equation}
where we still take the averaged frequency since we ignore terms containing $\dot{{\omega}}_{\bf k}(t)$ and $\dot{\tilde{\Omega}}_{\bf k}(t)$. For the initial conditions in eq. \eqref{eq:BogInit} we then have
\begin{equation}
\label{eq:alphabetamisalignedansatz}
\begin{aligned}
&{{\alpha}}^{l,l}_{\bf k}(t)\approx \exp\left(i\left(\overline{{\omega}_{\bf k}(t')}-\overline{({\omega}_{\bf k}^2(t')+\tilde{\Omega}_{\bf k}^2(t'))^{1/2}}\right)t\right)\,,\\
&{{\beta}}^{l,-l}_{\bf k}(t)=(\mathcal{B}_{\bf k}^{l,-l}(t))^* \exp\left(-i\left(\overline{{\omega}_{\bf k}(t')}-\overline{({\omega}_{\bf k}^2(t')+\tilde{\Omega}_{\bf k}^2(t'))^{1/2}}\right)t\right)\,,
\end{aligned}
\end{equation}
where the amplitude of $\alpha^{l,l}_{\bf k}$ is unity since we are interested in the solution at early times. For the same reason the amplitude of $\beta^{l,-l}_{\bf k}$ is small, $|\mathcal{B}_{\bf k}^{l,-l}|\ll1$, but as we show in Section \ref{sec:misalignedres} it can grow in a secular manner on resonance. Note that $\mathcal{B}_{\bf k}^{l,-l}(t)$ accounts for all ignored terms containing $\dot{\tilde{\omega}}_{\bf k}(t)$ and $\dot{\tilde{\Omega}}_{\bf k}(t)$. 

After substituting eq. \eqref{eq:alphabetamisalignedansatz} into the second equation in eq. \eqref{eq:alphabetaorigEoMeffective} we obtain the equation of motion for $\mathcal{B}^{l,-l}_{\bf k}(t)$
\begin{equation}
\label{eq:secularmisallignedv0}
\dot{\mathcal{B}}^{l,-l}_{\bf k}(t)-i\left(\overline{{\omega}_{\bf k}(t')}-\overline{({\omega}_{\bf k}^2(t')+\tilde{\Omega}_{\bf k}^2(t'))^{1/2}}\right){\mathcal{B}}^{l,-l}_{\bf k}(t)\approx-\tilde{\Omega}_{\bf k}(t)e^{-2i\theta_{\bf k}(t)}e^{-2i\overline{({\omega}_{\bf k}^2(t')+\tilde{\Omega}_{\bf k}^2(t'))^{1/2}}t}\,.
\end{equation}
Since $\omega^2_{\bf k}(t)\gg\tilde{\Omega}^2_{\bf k}(t)$, eq. \eqref{eq:secularmisallignedv0} reduces to
\begin{equation}
\label{eq:secularmisallignedv1}
\dot{\mathcal{B}}^{l,-l}_{\bf k}(t)\approx-\tilde{\Omega}_{\bf k}(t)e^{-2i\theta_{\bf k}(t)}e^{-2i\overline{({\omega}_{\bf k}^2(t')+\tilde{\Omega}_{\bf k}^2(t'))^{1/2}}t}\,.
\end{equation}

\begin{figure}
\centering
\includegraphics[width=.55\textwidth]{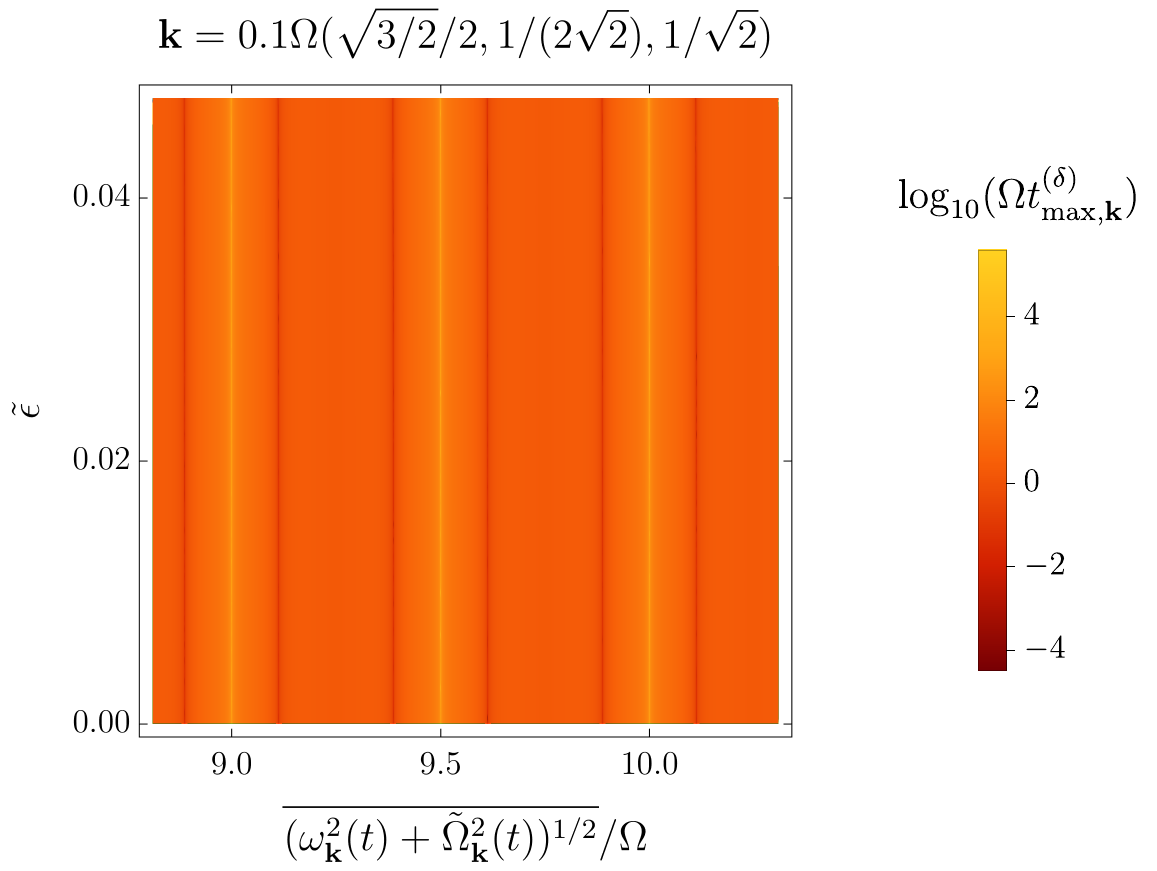}
\caption{Same as fig. \ref{fig:Floquet}, but with a horizontal axis which reflects the resonant condition in eq. \eqref{eq:conditionres}. According to eq. \eqref{eq:conditionres}, the value on the horizontal axis has to be an integer or half-integer for resonance to occur in the misaligned case. This is depicted by the vertical bands at $9$, $9.5$ and $10$ on the horizontal axis.}
\label{fig:FlouetbarOmega}
\end{figure}

\subsubsection{Condition for secular solution and resonance}
\label{sec:misalignedres}

The solution to eq. \eqref{eq:secularmisallignedv1} is
\begin{equation}
{\mathcal{B}}^{l,-l}_{\bf k}(t)=-\int_{t_i}^t dt'\,\tilde{\Omega}_{\bf k}(t')e^{-2i\theta_{\bf k}(t')}e^{-2i\overline{({\omega}_{\bf k}^2(t'')+\tilde{\Omega}_{\bf k}^2(t''))^{1/2}}t'}\,.
\end{equation}
Since $\tilde{\Omega}_{\bf k}(t)$ and $\theta_{\bf k}(t)$ are periodic with period $T=2\pi/\Omega$, see eq. \eqref{eq:PeriodicFunctions}, we can write the expansion
\begin{equation}
\label{eq:cminus}
\tilde{\Omega}_{\bf k}(t)e^{-2i\theta_{\bf k}(t)}=\sum_{n=-\infty}^{\infty}e^{in\Omega t}\mathcal{C}^-_{{\bf k},n}\,.
\end{equation}
Hence, we have an oscillatory solution
\begin{equation}
\mathcal{B}^{l,-l}_{\bf k}(t)=\sum_{n=-\infty}^{\infty}\frac{-\mathcal{C}^-_{{\bf k},n}e^{in\Omega t-2i\overline{({\omega}_{\bf k}^2(t')+\tilde{\Omega}_{\bf k}^2(t'))^{1/2}}t}}{i\left(n\Omega-2\overline{({\omega}_{\bf k}^2(t')+\tilde{\Omega}_{\bf k}^2(t'))^{1/2}}\right)}\,,\text{if} \left(\frac{2}{\Omega}\right)\overline{({\omega}_{\bf k}^2(t)+\tilde{\Omega}_{\bf k}^2(t))^{1/2}}\neq n\in\mathbb{N}_0\,.
\end{equation}
However, we have a secular solution
\begin{equation}
\label{eq:resonancesecular}
\begin{aligned}
\mathcal{B}^{l,-l}_{\bf k}(t)=&\sum_{n\neq n'}\left(\frac{-\mathcal{C}^-_{{\bf k},n}e^{i\left(n-n'\right)\Omega t}}{i\left(n-n'\right)\Omega}\right)-t\mathcal{C}^-_{{\bf k},n=n'}\,,\quad\text{if} \left(\frac{2}{\Omega}\right)\overline{({\omega}_{\bf k}^2(t)+\tilde{\Omega}_{\bf k}^2(t))^{1/2}}= n'\in\mathbb{N}_0\,.
\end{aligned}
\end{equation}
The condition in eq. \eqref{eq:resonancesecular} for a secular solution is the condition for resonance in the misaligned case. We show how to calculate the factor in the resonance term, $\mathcal{C}^-_{{\bf k},n=n'}$, in Section \ref{sec:RabiFreqMisal}. It is non-zero for even and odd $n'$. We refer to the integer $n'$ as the resonant number and to the condition in eq. \eqref{eq:resonancesecular} as the resonant condition.

We note that the resonant condition in eq. \eqref{eq:resonancesecular} in the non-relativistic, small-electric-field-amplitude limit reduces to
\begin{equation}
    2\tilde{\mu}\approx n'\in\mathbb{N}_0\,.
\end{equation}
This is reflected in the values of $\tilde{\mu}$ for the narrow bands for $\tilde{\epsilon}\rightarrow0$ in fig. \ref{fig:Floquet}. On the other hand, the resonant condition in eq. \eqref{eq:resonancesecular} in the non-relativistic limit, for a generic electric-field amplitude, i.e., arbitrary $\tilde{\epsilon}$, is 
\begin{equation}
\label{eq:conditionres}
\left(\frac{2}{\Omega}\right)\overline{({\omega}_{\bf k}^2(t)+\tilde{\Omega}_{\bf k}^2(t))^{1/2}}= n'\in\mathbb{N}_0\,.
\end{equation}
This is reflected in the horizontal axis and by the vertical bands in fig. \ref{fig:FlouetbarOmega}. 

\subsection{Secular terms in the aligned case}
\label{sec:SecularAl}

In the aligned case $k_1=0$, $k_2=0$, $k_3\neq0$, implying that $\tilde{c}_{\bf k}(t)\neq0$, whilst $\tilde{d}^{l'}_{\bf k}(t)=0$ and $\tilde{f}^{l'}_{\bf k}(t)=0$, see eq. \eqref{eq:PeriodicFunctions}. It implies that for a given $l$, the four quantities, $\tilde{\alpha}^{l,l}_{\bf k}(t)$, $\tilde{\alpha}^{l,-l}_{\bf k}(t)$, $\tilde{\beta}^{l,-l}_{\bf k}(t)$, $\tilde{\beta}^{l,l}_{\bf k}(t)$, decouple into two sets of coupled quantities, $\{\tilde{\alpha}^{l,l}_{\bf k}(t)$, $\tilde{\beta}^{l,-l}_{\bf k}(t)\}$, and $\{\tilde{\alpha}^{l,-l}_{\bf k}(t)$, $\tilde{\beta}^{l,l}_{\bf k}(t)\}$, see eq. \eqref{eq:alphabetaEoM2v2}. In particular, in the aligned case, the exact equations of motion are, see eq. \eqref{eq:alphabetaEoM2v2},
\begin{equation}
\label{eq:alphabetaEoMaligned}
\begin{aligned}
&\dot{\tilde{\alpha}}^{l,l'}_{\bf k}(t)+i\omega_{\bf k}(t){\tilde{\alpha}}^{l,l'}_{\bf k}(t)=\tilde{\Omega}_{\bf k}(t)\tilde{c}_{\bf k}(t)({\tilde{\beta}}^{l,-l'}_{\bf k}(t))^*\,,\\
&(\dot{\tilde{\beta}}^{l,-l'}_{\bf k}(t))^*-i\omega_{\bf k}(t)({\tilde{\beta}}^{l,-l'}_{\bf k}(t))^*=-\tilde{\Omega}_{\bf k}(t)\tilde{c}_{\bf k}(t){\tilde{\alpha}}^{l,l'}_{\bf k}(t)\,,
\end{aligned}
\end{equation}
and for the original Bogoliubov coefficients, eq. \eqref{eq:tildealphabeta}, they become
\begin{equation}
\label{eq:alphabetaorigEoMaligned}
\begin{aligned}
&\dot{{\alpha}}^{l,l'}_{\bf k}(t)=\tilde{\Omega}_{\bf k}(t)\tilde{c}_{\bf k}(t)e^{2i\int_{t_i}^t\omega_{\bf k}(t')dt'}({{\beta}}^{l,-l'}_{\bf k}(t))^*\,,\\
&(\dot{{\beta}}^{l,-l'}_{\bf k}(t))^*=-\tilde{\Omega}_{\bf k}(t)\tilde{c}_{\bf k}(t)e^{-2i\int_{t_i}^t\omega_{\bf k}(t')dt'}{{\alpha}}^{l,l'}_{\bf k}(t)\,.
\end{aligned}
\end{equation}
We also note that in the aligned case $\tilde{c}_{\bf k}(t)$ is exactly a rectangular wave, approaching a square wave in the limit $|\tilde{k}_3|/(\tilde{\mu}^2\tilde{\epsilon})\rightarrow0$.

\subsubsection{Secular solutions}

We next differentiate the equations of motion, eq. \eqref{eq:alphabetaEoMaligned}, with respect to time
\begin{equation}
\label{eq:alphabettaddt}
\begin{aligned}
&\ddot{\tilde{\alpha}}^{l,l'}_{\bf k}(t)+i{\omega}_{\bf k}(t)\dot{\tilde{\alpha}}^{l,l'}_{\bf k}(t)+i\dot{\omega}_{\bf k}(t){\tilde{\alpha}}^{l,l'}_{\bf k}(t)=\tilde{\Omega}_{\bf k}(t)\tilde{c}_{\bf k}(t)(\dot{\tilde{\beta}}^{l,-l'}_{\bf k}(t))^*+({\tilde{\beta}}^{l,-l}_{\bf k}(t))^*\frac{d}{dt}\left({\tilde{\Omega}}_{\bf k}(t)\tilde{c}_{\bf k}(t)\right)\,,\\
&(\ddot{\tilde{\beta}}^{l,-l'}_{\bf k}(t))^*-i{\omega}_{\bf k}(t)(\dot{\tilde{\beta}}^{l,-l'}_{\bf k}(t))^*-i\dot{{\omega}}_{\bf k}(t)({\tilde{\beta}}^{l,-l'}_{\bf k}(t))^*=\\
&\qquad\qquad\qquad\qquad\qquad\qquad\qquad\qquad\qquad\qquad-\tilde{\Omega}_{\bf k}(t)\dot{\tilde{\alpha}}^{l,l'}_{\bf k}(t)-{\tilde{\alpha}}^{l,l'}_{\bf k}(t)\frac{d}{dt}\left({\tilde{\Omega}}_{\bf k}(t)\tilde{c}_{\bf k}(t)\right)\,.
\end{aligned}
\end{equation}
We neglect the terms containing time derivatives of the time-dependent factors, i.e., ignore the terms containing $\dot{\tilde{\omega}}_{\bf k}(t)$, $\dot{\tilde{\Omega}}_{\bf k}(t)$ and $\dot{\tilde{c}}_{\bf k}(t)$. Next upon expressing $\dot{\tilde{\alpha}}^{l,l'}_{\bf k}(t)$ and ${\tilde{\alpha}}^{l,l'}_{\bf k}(t)$, and $(\dot{\tilde{\beta}}^{l,-l'}_{\bf k}(t))^*$ and $({\tilde{\beta}}^{l,-l'}_{\bf k}(t))^*$ from eq. \eqref{eq:alphabetaEoMaligned}, eq. \eqref{eq:alphabettaddt} becomes
\begin{equation}
\begin{aligned}
&\ddot{\tilde{\alpha}}^{l,l'}_{\bf k}(t)+\left({\omega}_{\bf k}^2(t)+\tilde{\Omega}_{\bf k}^2(t)\tilde{c}_{\bf k}^2(t)\right){\tilde{\alpha}}^{l,l'}_{\bf k}(t)=0\,,\\
&(\ddot{\tilde{\beta}}^{l,-l'}_{\bf k}(t))^*+\left({\omega}_{\bf k}^2(t)+\tilde{\Omega}_{\bf k}^2(t)\tilde{c}_{\bf k}^2(t)\right)({\tilde{\beta}}^{l,-l'}_{\bf k}(t))^*=0\,.
\end{aligned}
\end{equation}
The solutions to this equation match (to zeroth order in $\tilde{\Omega}_{\bf k}(t)\tilde{c}_{\bf k}(t)$) the particular solutions of eq. \eqref{eq:alphabetaEoMaligned} when
\begin{equation}
\begin{aligned}
&{\tilde{\alpha}}^{l,l'}_{\bf k}(t)\propto \exp\left(-i\overline{({\omega}_{\bf k}^2(t')+\tilde{\Omega}_{\bf k}^2(t')\tilde{c}^2_{\bf k}(t'))^{1/2}}t\right)\,,\\
&{\tilde{\beta}}^{l,-l'}_{\bf k}(t)\propto \exp\left(i\overline{({\omega}_{\bf k}^2(t')+\tilde{\Omega}_{\bf k}^2(t')\tilde{c}^2_{\bf k}(t'))^{1/2}}t\right)\,,
\end{aligned}
\end{equation}
where the average frequency is taken (over one background period, $T=2\pi/\Omega$) since we neglect terms containing $\dot{{\omega}}_{\bf k}(t)$, $\dot{\tilde{\Omega}}_{\bf k}(t)$ and $\dot{\tilde{c}}_{\bf k}(t)$. The original Bogoliubov coefficients, see eq. \eqref{eq:tildealphabeta}, then become
\begin{equation}
\label{eq:alphabetaoscal}
\begin{aligned}
&{{\alpha}}^{l,l'}_{\bf k}(t)\propto \exp\left(i\left(\overline{{\omega}_{\bf k}(t')}-\overline{({\omega}_{\bf k}^2(t')+\tilde{\Omega}_{\bf k}^2(t')\tilde{c}^2_{\bf k}(t'))^{1/2}}\right)t\right)\,,\\
&{{\beta}}^{l,-l'}_{\bf k}(t)\propto \exp\left(-i\left(\overline{{\omega}_{\bf k}(t')}-\overline{({\omega}_{\bf k}^2(t')+\tilde{\Omega}_{\bf k}^2(t')\tilde{c}^2_{\bf k}(t'))^{1/2}}\right)t\right)\,,
\end{aligned}
\end{equation}
where we again take the averaged frequency since we neglect terms containing $\dot{{\omega}}_{\bf k}(t)$, $\dot{\tilde{\Omega}}_{\bf k}(t)$ and $\dot{\tilde{c}}_{\bf k}(t)$. The initial conditions in eq. \eqref{eq:BogInit} then imply
\begin{equation}
\label{eq:alphabetaalignedansatz}
\begin{aligned}
&{{\alpha}}^{l,l'}_{\bf k}(t)\approx \delta^{l,l'}\exp\left(i\left(\overline{{\omega}_{\bf k}(t')}-\overline{({\omega}_{\bf k}^2(t')+\tilde{\Omega}_{\bf k}^2(t')\tilde{c}^2_{\bf k}(t'))^{1/2}}\right)t\right)\,,\\
&{{\beta}}^{l,-l'}_{\bf k}(t)=\delta^{l,l'}(\mathcal{B}_{\bf k}^{l,-l'}(t))^* \exp\left(-i\left(\overline{{\omega}_{\bf k}(t')}-\overline{({\omega}_{\bf k}^2(t')+\tilde{\Omega}_{\bf k}^2(t')\tilde{c}^2_{\bf k}(t'))^{1/2}}\right)t\right)\,,
\end{aligned}
\end{equation}
where there is no summation over repeated indeces. The amplitude of $\alpha^{l,l}$ is one since we consider the solution at early times. For the same reason the amplitude of $\beta$ is much less than one, $|\mathcal{B}_{\bf k}^{l,-l'}|\ll1$, but as is shown in Section \ref{sec:alignedres} it can grow in a secular fashion on resonance. Note that $\mathcal{B}_{\bf k}^{l,-l'}(t)$ captures the effect from all neglected terms containing $\dot{{\omega}}_{\bf k}(t)$, $\dot{\tilde{\Omega}}_{\bf k}(t)$ and $\dot{\tilde{c}}_{\bf k}(t)$. 

Upon substituting eq. \eqref{eq:alphabetaalignedansatz} into the second equation in eq. \eqref{eq:alphabetaorigEoMaligned} we arrive at the equation of motion for $\mathcal{B}^{l,-l}_{\bf k}(t)$
\begin{equation}
\label{eq:secularallignedv0}
\begin{aligned}
\dot{\mathcal{B}}^{l,-l}_{\bf k}(t)-&i\left(\overline{{\omega}_{\bf k}(t')}-\overline{({\omega}_{\bf k}^2(t')+\tilde{\Omega}_{\bf k}^2(t')\tilde{c}^2_{\bf k}(t'))^{1/2}}\right){\mathcal{B}}^{l,-l}_{\bf k}(t)\\
&\approx-\tilde{\Omega}_{\bf k}(t)\tilde{c}_{\bf k}(t)e^{-2i\theta_{\bf k}(t)}e^{-2i\overline{({\omega}_{\bf k}^2(t')+\tilde{\Omega}_{\bf k}^2(t')\tilde{c}^2_{\bf k}(t'))^{1/2}}t}\,.
\end{aligned}
\end{equation}
Since $\omega^2_{\bf k}(t)\gg\tilde{\Omega}^2_{\bf k}(t)\tilde{c}^2_{\bf k}(t)$, eq. \eqref{eq:secularallignedv0} simplifies to
\begin{equation}
\label{eq:secularallignedv1}
\dot{\mathcal{B}}^{l,-l}_{\bf k}(t)\approx-\tilde{\Omega}_{\bf k}(t)\tilde{c}_{\bf k}(t)e^{-2i\theta_{\bf k}(t)}e^{-2i\overline{({\omega}_{\bf k}^2(t')+\tilde{\Omega}_{\bf k}^2(t')\tilde{c}^2_{\bf k}(t'))^{1/2}}t}\,.
\end{equation}

\begin{figure}
\centering
\includegraphics[width=.55\textwidth]{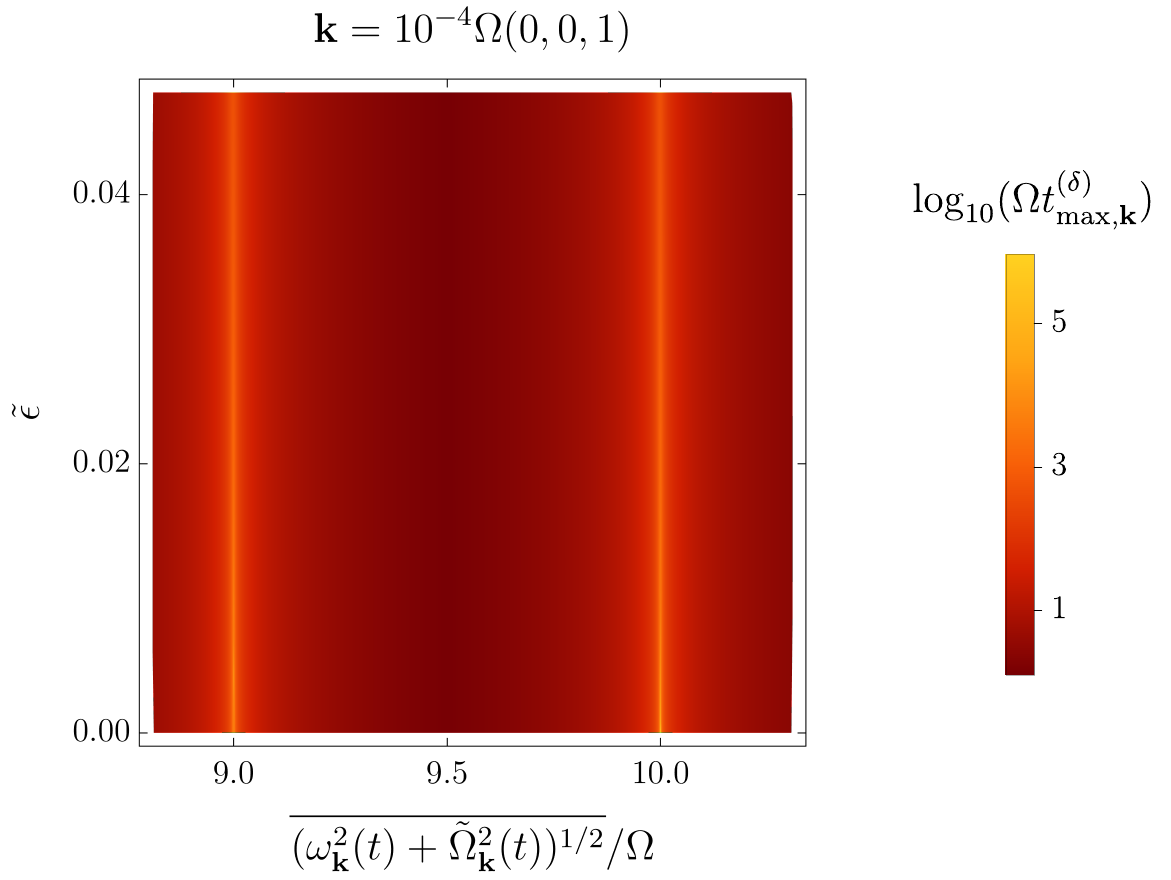}
\caption{Same as fig. \ref{fig:FloquetAligned}, but with a horizontal axis which reflects the resonant condition in eq. \eqref{eq:conditionresaligned}. Note that in the aligned case $\tilde{c}_{\bf k}^2(t)=1$ exactly for all $t$, see fig. \ref{fig:OmegatAligned}. According to eq. \eqref{eq:conditionresaligned}, the value on the horizontal axis has to be an integer or half-integer for resonance to occur in the aligned case. Furthermore, due to the vanishing of the coefficient in the secular solution, $\mathcal{P}^-_{{\bf k},n=n'}$, for $n'$ odd, eqs. \eqref{eq:resonancesecularaligned} and \eqref{eq:pminus}, the value on the horizontal axis has to be an integer. This is depicted by the vertical bands at $9$ and $10$ on the horizontal axis.}
\label{fig:FloquetOmegaAligned}
\end{figure}

\subsubsection{Condition for secular solution and resonance}
\label{sec:alignedres}

The solution to eq. \eqref{eq:secularallignedv1} is
\begin{equation}
\begin{aligned}
{\mathcal{B}}^{l,-l}_{\bf k}(t)&=-\int_{t_i}^t dt'\,\tilde{\Omega}_{\bf k}(t')e^{-2i\theta_{\bf k}(t')}e^{-2i\overline{({\omega}_{\bf k}^2(t'')+\tilde{\Omega}_{\bf k}^2(t'')\tilde{c}^2_{\bf k}(t''))^{1/2}}t'}\\
&=-\sum_{n=-\infty}^{\infty}\mathcal{P}_{{\bf k},n}^-\int_{t_i}^t dt'\,e^{in\Omega t'}e^{-2i\overline{({\omega}_{\bf k}^2(t'')+\tilde{\Omega}_{\bf k}^2(t'')\tilde{c}^2_{\bf k}(t''))^{1/2}}t'}\,,
\end{aligned}
\end{equation}
where in the second line we use the definition of $\mathcal{P}_{{\bf k},n}^-$ from eq. \eqref{eq:FourierExpan}. Thus, we have an oscillatory solution
\begin{equation}
\begin{aligned}
&\mathcal{B}^{l,-l}_{\bf k}(t)=\\
&\sum_{n=-\infty}^{\infty}\frac{-\mathcal{P}_{{\bf k},n}^-e^{in\Omega t-2i\overline{({\omega}_{\bf k}^2(t')+\tilde{\Omega}_{\bf k}^2(t')\tilde{c}^2_{\bf k}(t'))^{1/2}}t}}{i\left(n\Omega-2\overline{({\omega}_{\bf k}^2(t')+\tilde{\Omega}_{\bf k}^2(t')\tilde{c}^2_{\bf k}(t'))^{1/2}}\right)}\,,\text{if} \left(\frac{2}{\Omega}\right)\overline{({\omega}_{\bf k}^2(t)+\tilde{\Omega}_{\bf k}^2(t)\tilde{c}^2_{\bf k}(t))^{1/2}}\neq n\in\mathbb{N}_0\,.
\end{aligned}
\end{equation}
On the other hand, we have a secular solution
\begin{equation}
\label{eq:resonancesecularaligned}
\begin{aligned}
\mathcal{B}^{l,-l}_{\bf k}(t)=&\sum_{n\neq n'}\left(\frac{-\mathcal{P}_{{\bf k},n}^-e^{i(n-n')\Omega t}}{i\left(n-n'\right)\Omega}\right)-t\mathcal{P}^-_{{\bf k},n=n'}\,,\quad\text{if} \left(\frac{2}{\Omega}\right)\overline{({\omega}_{\bf k}^2(t)+\tilde{\Omega}_{\bf k}^2(t)\tilde{c}^2_{\bf k}(t))^{1/2}}= n'\in\mathbb{N}_0\,.
\end{aligned}
\end{equation}
The condition for a secular solution is the condition for resonance in the aligned case. We show how to calculate the factor in the resonance term, $\mathcal{P}_{{\bf k},n=n'}^-$, in Section \ref{sec:RabiFreqAl}. It is non-zero only for even $n'$, and we refer to $n'$ as the resonant number, and we refer to the condition in eq. \eqref{eq:resonancesecularaligned} as the resonant condition.

Note the resonant condition in eq. \eqref{eq:resonancesecularaligned} in the non-relativistic, small-electric-field-amplitude limit reduces to
\begin{equation}
    2\tilde{\mu}\approx n'\in\mathbb{N}_0\,.
\end{equation}
It accounts for the integer values of $\tilde{\mu}$ in fig. \ref{fig:FloquetAligned} in the limit of $\tilde{\epsilon}\rightarrow0$. It also gives rise to half-integer values of $\tilde{\mu}$ in the limit of $\tilde{\epsilon}\rightarrow0$ which are not present in fig. \ref{fig:FloquetAligned}. The reason for that is given in Section \ref{sec:RabiFreqAl}. 

The resonant condition in eq. \eqref{eq:resonancesecularaligned} in the non-relativistic, generic electric-field amplitude, i.e., arbitrary $\tilde{\epsilon}$, is
\begin{equation}
\label{eq:conditionresaligned}
\left(\frac{2}{\Omega}\right)\overline{({\omega}_{\bf k}^2(t)+\tilde{\Omega}_{\bf k}^2(t)\tilde{c}^2_{\bf k}(t))^{1/2}}= n'\in\mathbb{N}_0\,. 
\end{equation}
This is reflected in the horizontal axis and the vertical bands in fig. \ref{fig:FloquetOmegaAligned}. The reason for the absence of half-integer $n'$ bands in the figure is the vanishing of $\mathcal{P}_{{\bf k},n=n'}^-$ for $n'$ odd, which we show in Section \ref{sec:RabiFreqAl}.

\section{Late-time Rabi oscillations and exponential suppression for misalignment}
\label{sec:RabiMisal}

We continue our approximate analytic treatment of the Bogoliubov solutions in the misaligned case, which we started in Section \ref{sec:SecularMisal}. There we showed that at early times, $|t-t_i|\ll t^{(\delta)}_{{\rm max},\bf k}$, on resonance the Bogoliubov coefficients develop secular terms. We now show that at late times, $|t-t_i|\sim t^{(\delta)}_{{\rm max},\bf k}$, these secular terms turn into Rabi-like oscillations. We show that the Rabi-like dynamics occurs on resonance, but also away from resonance, with the latter giving rise to a definition of the detuning parameter, $\delta$.

We begin with a derivation of the Rabi solutions from the effective equations of motion given in eqs. \eqref{eq:alphabetaEoMeffective} and \eqref{eq:alphabetaorigEoMeffective}. We then calculate the Rabi frequency explicitly and show that it is exponentially suppressed in the small electric-field amplitude regime, $\tilde{\epsilon}\ll1$.

\subsection{Rabi-like oscillations}

We now show that the long term dynamics in the misalignment case are reminiscent of Rabi oscillations. On resonance, the Bogoliubov coefficients undergo oscillations at the Rabi frequency, which match the early time secular solution derived in Section \ref{sec:SecularMisal}. Away from resonance, the Bogoliubov coefficients undergo oscillations at the generalized Rabi frequency, leading to the definition of the detuning parameter, $\delta$.

\subsubsection{Effective dynamics}

Our starting point are the oscillatory Bogoliubov coefficients in the misalignment case, eq. \eqref{eq:alphabetaoscmisal}. At late times they take the form
\begin{equation}
\label{eq:alphabetamisalignedansatzlatetimes}
\begin{aligned}
&{{\alpha}}^{l,l}_{\bf k}(t)=\mathcal{A}^{l,l}_{\bf k}(t) \exp\left(i\left(\overline{{\omega}_{\bf k}(t')}-\overline{({\omega}_{\bf k}^2(t')+\tilde{\Omega}_{\bf k}^2(t'))^{1/2}}\right)t\right)\,,\\
&{{\beta}}^{l,-l}_{\bf k}(t)=(\mathcal{B}_{\bf k}^{l,-l}(t))^* \exp\left(-i\left(\overline{{\omega}_{\bf k}(t')}-\overline{({\omega}_{\bf k}^2(t')+\tilde{\Omega}_{\bf k}^2(t'))^{1/2}}\right)t\right)\,,
\end{aligned}
\end{equation}
where at early times $\mathcal{A}^{l,l}_{\bf k}(t)\rightarrow1$, see eq. \eqref{eq:alphabetamisalignedansatz}, and at early times $\mathcal{B}^{l,-l}_{\bf k}(t)$ is calculated in Section \ref{sec:misalignedres}.

Upon substituting eq. \eqref{eq:alphabetamisalignedansatzlatetimes} into eq. \eqref{eq:alphabetaorigEoMeffective} we obtain the coupled equations of motion for $\mathcal{A}^{l,l}_{\bf k}(t)$ and $\mathcal{B}^{l,-l}_{\bf k}(t)$
\begin{equation}
\label{eq:Rabimisallignedv0}
\begin{aligned}
\dot{\mathcal{A}}^{l,l}_{\bf k}(t)+i\left(\overline{{\omega}_{\bf k}(t')}-\overline{({\omega}_{\bf k}^2(t')+\tilde{\Omega}_{\bf k}^2(t'))^{1/2}}\right)&{\mathcal{A}}^{l,l}_{\bf k}(t)\\
=\tilde{\Omega}_{\bf k}(t)e^{2i\theta_{\bf k}(t)}&e^{2i\overline{({\omega}_{\bf k}^2(t')+\tilde{\Omega}_{\bf k}^2(t'))^{1/2}}t}{\mathcal{B}}^{l,-l}_{\bf k}(t)\,,\\
\dot{\mathcal{B}}^{l,-l}_{\bf k}(t)-i\left(\overline{{\omega}_{\bf k}(t')}-\overline{({\omega}_{\bf k}^2(t')+\tilde{\Omega}_{\bf k}^2(t'))^{1/2}}\right)&{\mathcal{B}}^{l,-l}_{\bf k}(t)\\=-\tilde{\Omega}_{\bf k}(t)&e^{-2i\theta_{\bf k}(t)}e^{-2i\overline{({\omega}_{\bf k}^2(t')+\tilde{\Omega}_{\bf k}^2(t'))^{1/2}}t}{\mathcal{A}}^{l,l}_{\bf k}(t)\,.
\end{aligned}
\end{equation}
Since $\omega^2_{\bf k}(t)\gg\tilde{\Omega}^2_{\bf k}(t)$, eq. \eqref{eq:Rabimisallignedv0} becomes
\begin{equation}
\label{eq:Rabimisallignedv1}
\begin{aligned}
&\dot{\mathcal{A}}^{l,l}_{\bf k}(t)
\approx\tilde{\Omega}_{\bf k}(t)e^{2i\theta_{\bf k}(t)}e^{2i\overline{({\omega}_{\bf k}^2(t')+\tilde{\Omega}_{\bf k}^2(t'))^{1/2}}t}{\mathcal{B}}^{l,-l}_{\bf k}(t)\,,\\
&\dot{\mathcal{B}}^{l,-l}_{\bf k}(t)\approx-\tilde{\Omega}_{\bf k}(t)e^{-2i\theta_{\bf k}(t)}e^{-2i\overline{({\omega}_{\bf k}^2(t')+\tilde{\Omega}_{\bf k}^2(t'))^{1/2}}t}{\mathcal{A}}^{l,l}_{\bf k}(t)\,.
\end{aligned}
\end{equation}

\subsubsection{Rotating-wave approximation}

To solve the system in eq. \eqref{eq:Rabimisallignedv1} we carry out the Fourier expansion of its coefficients, which are periodic. In particular,
\begin{equation}
\label{eq:cplus}
\tilde{\Omega}_{\bf k}(t)e^{2i\theta_{\bf k}(t)}=\sum_{n=-\infty}^{\infty}e^{in\Omega t}\mathcal{C}^+_{{\bf k},n}\,,
\end{equation}
and the minus (i.e., complex-conjugate) counterpart is given in eq. \eqref{eq:cminus}. Note that
\begin{equation}
    \left(\mathcal{C}_{{\bf k},-n}^+\right)^*=\mathcal{C}_{{\bf k},n}^-\,.
\end{equation}
Eq. \eqref{eq:Rabimisallignedv1} then becomes
\begin{equation}
\label{eq:Rabimisalignedc}
\begin{aligned}
&\dot{\mathcal{A}}^{l,l}_{\bf k}(t)=\mathcal{B}^{l,-l}_{\bf k}(t)\sum_{n=-\infty}^{\infty}\left(\mathcal{C}_{{\bf k},-n}^-\right)^*e^{in\Omega t}e^{2i\overline{({\omega}_{\bf k}^2(t')+\tilde{\Omega}_{\bf k}^2(t'))^{1/2}}t}\,,\\
&\dot{\mathcal{B}}^{l,-l}_{\bf k}(t)=-\mathcal{A}^{l,l}_{\bf k}(t)\sum_{n=-\infty}^{\infty}\mathcal{C}_{{\bf k},n}^-e^{in\Omega t}e^{-2i\overline{({\omega}_{\bf k}^2(t')+\tilde{\Omega}_{\bf k}^2(t'))^{1/2}}t}\,.
\end{aligned}
\end{equation}
To apply the rotating-wave approximation we first define
\begin{equation}
\label{eq:RWA}
\begin{aligned}
\left(\frac{2}{\Omega}\right)\overline{(\omega^2_{\bf k}(t)+\tilde{\Omega}_{\bf k}^2(t))^{1/2}}\equiv n'+2\delta\,,\quad n'\in\mathbb{N}_0\,,\quad0<\delta<1/2\,,
\end{aligned}
\end{equation}
where $\delta$ is the detuning parameter. We then note that the $\mathcal{A}$ and $\mathcal{B}$ factors evolve much more slowly than the exponential terms. Hence, after averaging eq. \eqref{eq:Rabimisalignedc} over several background oscillations (over few $T=2\pi/\Omega$) only the $n'$ terms survive in the sums and we obtain
\begin{equation}
\label{eq:RabimisalignedRWA}
\begin{aligned}
&\dot{\mathcal{A}}^{l,l}_{\bf k}(t)=\mathcal{B}^{l,-l}_{\bf k}(t)\left(\mathcal{C}_{{\bf k},n'}^-\right)^*e^{i2 \Omega \delta t}\,,\\
&\dot{\mathcal{B}}^{l,-l}_{\bf k}(t)=-\mathcal{A}^{l,l}_{\bf k}(t)\mathcal{C}_{{\bf k},n'}^-e^{-i2\Omega\delta t}\,,
\end{aligned}
\end{equation}
which constitutes the rotating wave approximation.

\subsubsection{Rabi-like solutions}

\begin{figure}
\centering
\includegraphics[width=.4\textwidth]{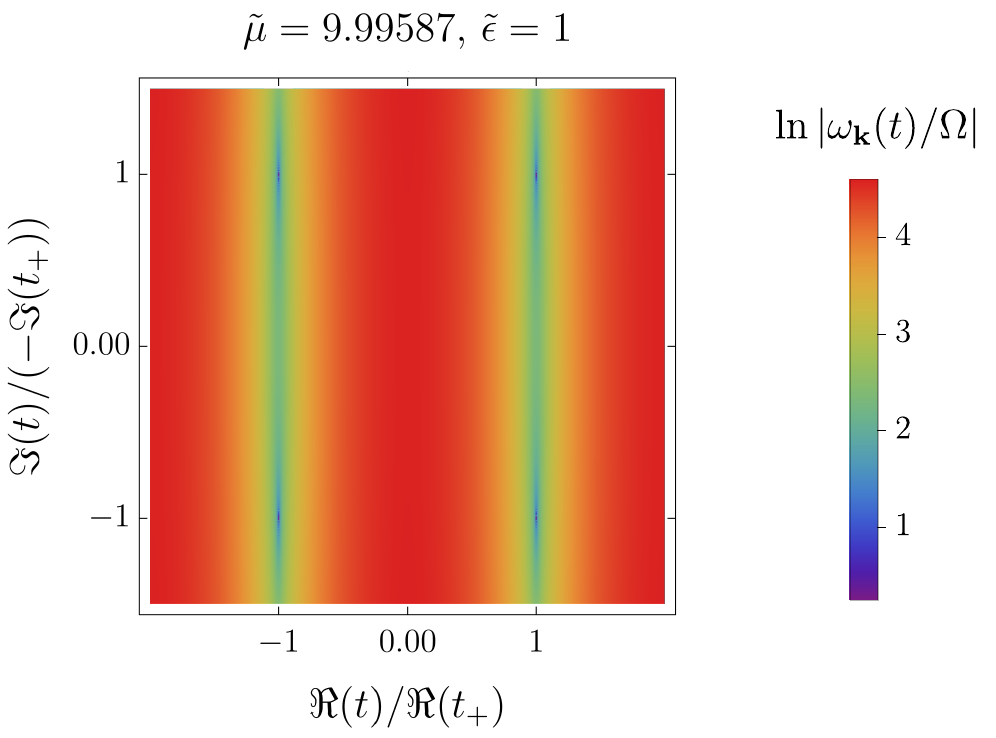}\qquad
\includegraphics[width=.4\textwidth]{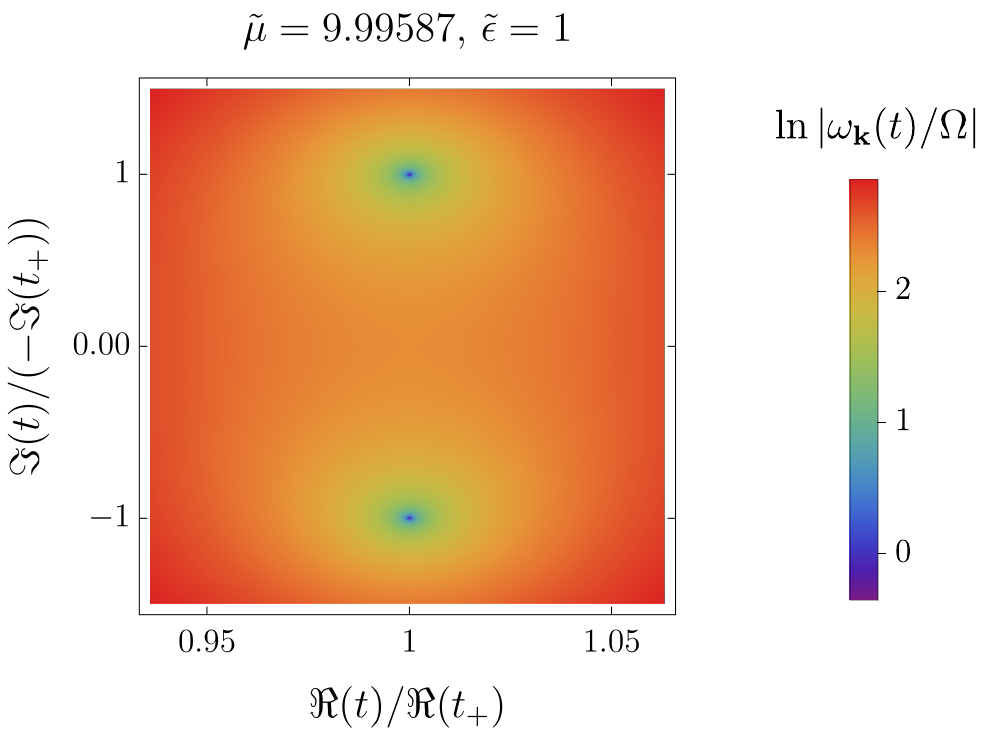}
\caption{The absolute value of the electron-field angular frequency, $|\omega_{\bf k}(t)|$, see eq. \eqref{eq:omegacos}, in the complex $t$-plane. The parameters are from fig. \ref{fig:Tuned}. There are zeros at $\pm t_+$ and $\pm(t_+)^*$, where $t_+$ is given in eq. \eqref{eq:branchsaddlepole}. Since the hierarchy in eq. \eqref{eq:conditionmisalignedcase} holds, $\Re(t_+)\approx\pi/2$, and $0<-\Im(t_+)\ll\Re(t_+)$. For the used parameters $\Im(t_+)\approx-0.06\Re(t_+)$. The zeros of $\omega_{\bf k}(t)$ correspond to saddle points of the exponential arguments in eq. \eqref{eq:Cminus} for $\delta=0$.}
\label{fig:Absomega}
\end{figure}

The solutions to eq. \eqref{eq:RabimisalignedRWA}, which satisfy the initial conditions in eq. \eqref{eq:BogInit}, are
\begin{equation}
\begin{aligned}
&\mathcal{A}^{l,l}_{\bf k}(t)=\left(\cos\left(\sqrt{|\mathcal{C}_{{\bf k},n'}^{-}|^2+\Omega^2\delta^2}t\right)-\frac{i\Omega\delta \sin\left(\sqrt{|\mathcal{C}_{{\bf k},n'}^{-}|^2+\Omega^2\delta^2}t\right)}{\sqrt{|\mathcal{C}_{{\bf k},n'}^{-}|^2+\Omega^2\delta^2}}\right)e^{i\Omega\delta t}\,,\\
&\mathcal{B}^{l,-l}_{\bf k}(t)=-\frac{\mathcal{C}_{{\bf k},n'}^{-} \sin\left(\sqrt{|\mathcal{C}_{{\bf k},n'}^{-}|^2+\Omega^2\delta^2}t\right)}{\sqrt{|\mathcal{C}_{{\bf k},n'}^{-}|^2+\Omega^2\delta^2}}e^{-i\Omega\delta t}\,.
\end{aligned}
\end{equation}
Hence, the occupation numbers become
\begin{equation}
\label{eq:Rabimisaloccnumb}
\begin{aligned}
\tilde{n}_{a,{\bf k}}(t)=\left|\mathcal{B}^{l,-l}_{\bf k}(t)\right|^2=\frac{|\mathcal{C}_{{\bf k},n'}^{-}|^2 }{|\mathcal{C}_{{\bf k},n'}^{-}|^2+\Omega^2\delta^2}\sin^2\left(\sqrt{|\mathcal{C}_{{\bf k},n'}^{-}|^2+\Omega^2\delta^2}t\right)\,.
\end{aligned}
\end{equation}
Upon comparing eq. \eqref{eq:Rabimisaloccnumb} with eq. \eqref{eq:detunedmu}, we see that the Rabi solutions capture the $(t_{{\rm max},{\bf k}}^{(\delta)}/t_{{\rm max},{\bf k}})^2\sin^2(\pi t/(2t^{(\delta)}_{{\rm max},{\bf k}}))$ dependence and that
\begin{equation}
\label{eq:tmaxdeltaRabi}
t^{(\delta)}_{{\rm max},{\bf k}}=\frac{\pi}{2}\frac{1}{\sqrt{|\mathcal{C}^-_{{\bf k},n'}|^2+\Omega^2\delta^2}}\,.
\end{equation}
Note that in the $\delta=0$ case, we are in the tuned case given in eq. \eqref{eq:tunedmu}, and that
\begin{equation}
\label{eq:tmaxRabi}
t_{{\rm max},{\bf k}}=\frac{\pi}{2}\frac{1}{|\mathcal{C}_{{\bf k},n'}^-|}\,.
\end{equation}
Eqs. \eqref{eq:tmaxdeltaRabi} and \eqref{eq:tmaxRabi} yield
\begin{equation}
\left(\frac{1}{t^{(\delta)}_{{\rm max},{\bf k}}}\right)^2=\left(\frac{1}{t_{{\rm max},{\bf k}}}\right)^2+\left(\frac{2\Omega\delta}{\pi}\right)^2\,,
\end{equation}
where $\delta$ is defined in eq. \eqref{eq:RWA}.

\subsection{Exponentially-suppressed Rabi frequency}
\label{sec:RabiFreqMisal}

In the misaligned case, the Rabi frequency is $|\mathcal{C}^-_{{\bf k},n'}|$, see eq. \eqref{eq:RabimisalignedRWA}, and gives the long-term time scale in the tuned case, eq. \eqref{eq:tmaxRabi}. The generalized Rabi frequency is $\sqrt{|\mathcal{C}^-_{{\bf k},n'}|^2+\Omega^2\delta^2}$ and determines the long-term time scale in the detuned case, eq. \eqref{eq:tmaxdeltaRabi}. We now calculate analytically $|\mathcal{C}^-_{{\bf k},n'}|$, and show that it is exponentially suppressed for small electric-field amplitudes, $\tilde{\epsilon}\rightarrow0$. We note that we still assume the hierarchy in eq. \eqref{eq:conditionmisalignedcase}.

\begin{figure}
\centering
\includegraphics[width=.4\textwidth]{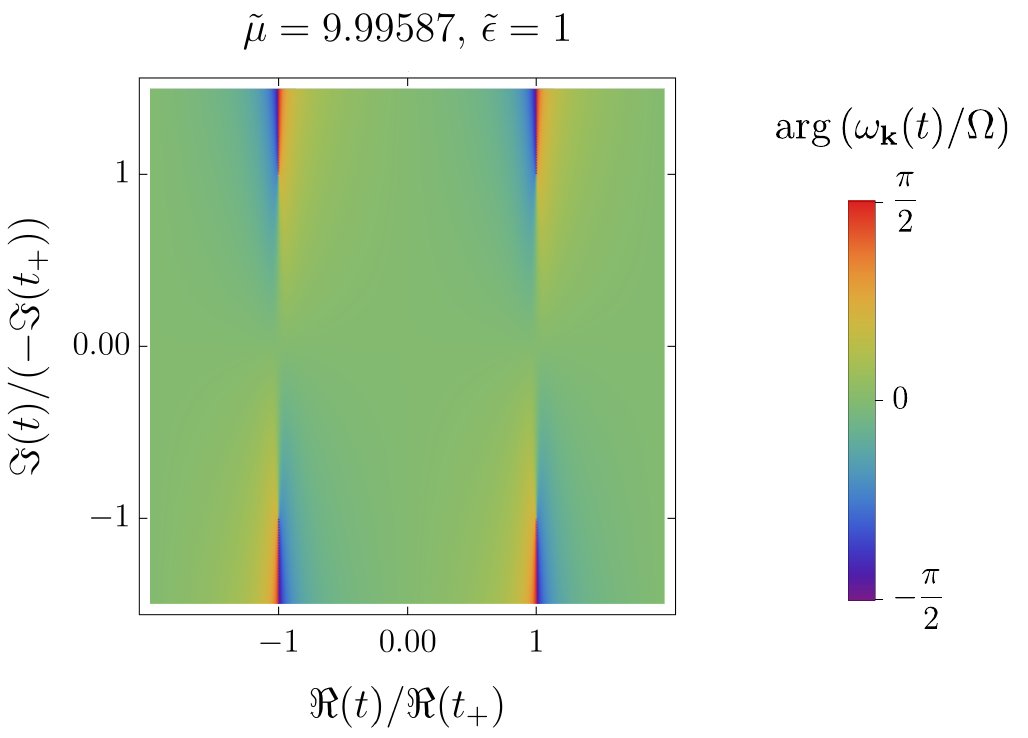}\qquad
\includegraphics[width=.4\textwidth]{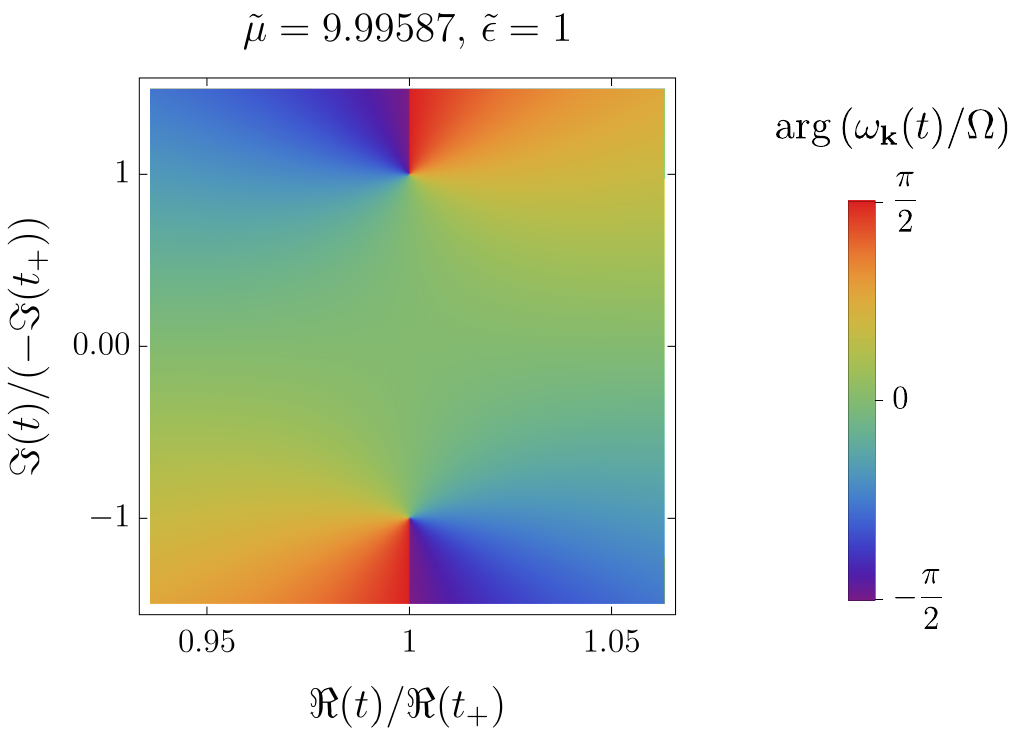}
\caption{Same as fig. \ref{fig:Absomega}, but for the argument of the electron-field angular frequency, $\arg(\omega_{\bf k}(t))$, in the complex $t$-plane. The zeros of $\omega_{\bf k}(t)$ are also branch points, due to the square root in eq. \eqref{eq:omegacos}.}
\label{fig:Argomega}
\end{figure}

We start from the expression, coming from the definition in eq. \eqref{eq:cminus},
\begin{equation}
\label{eq:Cminus}
\mathcal{C}^-_{{\bf k},n'}=\frac{1}{2\pi}\int_{-\pi/\Omega}^{\pi/\Omega}dt\,e^{-in'\Omega t}\tilde{\Omega}_{{\bf k}}(t)e^{-2i\theta_{\bf k}(t)}\,.
\end{equation}
In principle, an analytic expression for $\theta_{\bf k}(t)$ can be found in terms of elliptic functions. We do not provide it, because it is cumbersome and not illuminative. The exponential argument in the integrand in eq. \eqref{eq:Cminus} can be written as, $n'\Omega t+2\theta_{\bf k}(t)\approx2\int_{0}^t\omega_{\bf k}(t')dt'-2\delta\Omega t$, and $\omega_{\bf k}(t)$ is plotted in the complex $t$-plane in figs. \ref{fig:Absomega} and \ref{fig:Argomega}. We note that the points
\begin{equation}
\begin{aligned}
\label{eq:branchsaddlepole}
t\approx\frac{1}{\Omega}\left(\pm\frac{\pi}{2}\pm\frac{\tilde{k}_3}{\tilde{\mu}^2\tilde{\epsilon}}- i\frac{\sqrt{\tilde{k}_1^2+\tilde{k}_2^2+\tilde{\mu}^2}}{\tilde{\mu}^2\tilde{\epsilon}}\right)\equiv t_\pm\,,
\end{aligned}
\end{equation}
are simultaneously branch points and zeros of $\omega_{\bf k}(t)$. Consequently, they are simultaneously branch points and (for $\delta\rightarrow0$) saddle points of $n'\Omega t+2\theta_{\bf k}(t)$. Furthermore, the points in eq. \eqref{eq:branchsaddlepole} are poles of $\tilde{\Omega}_{\bf k}(t)$. Note that $t_+=-(t_-)^*$. Furthermore, according to eq. \eqref{eq:conditionmisalignedcase}, $\Im(t_\pm)\rightarrow0$.

\begin{figure}
\centering
\includegraphics[width=.4\textwidth]{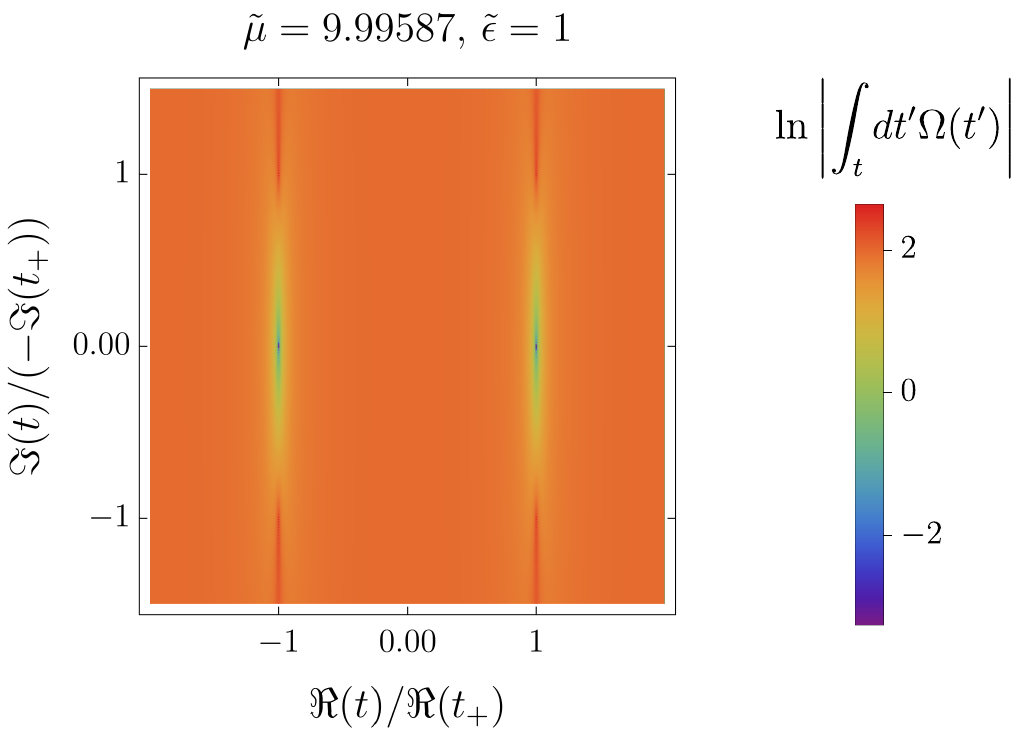}\qquad
\includegraphics[width=.4\textwidth]{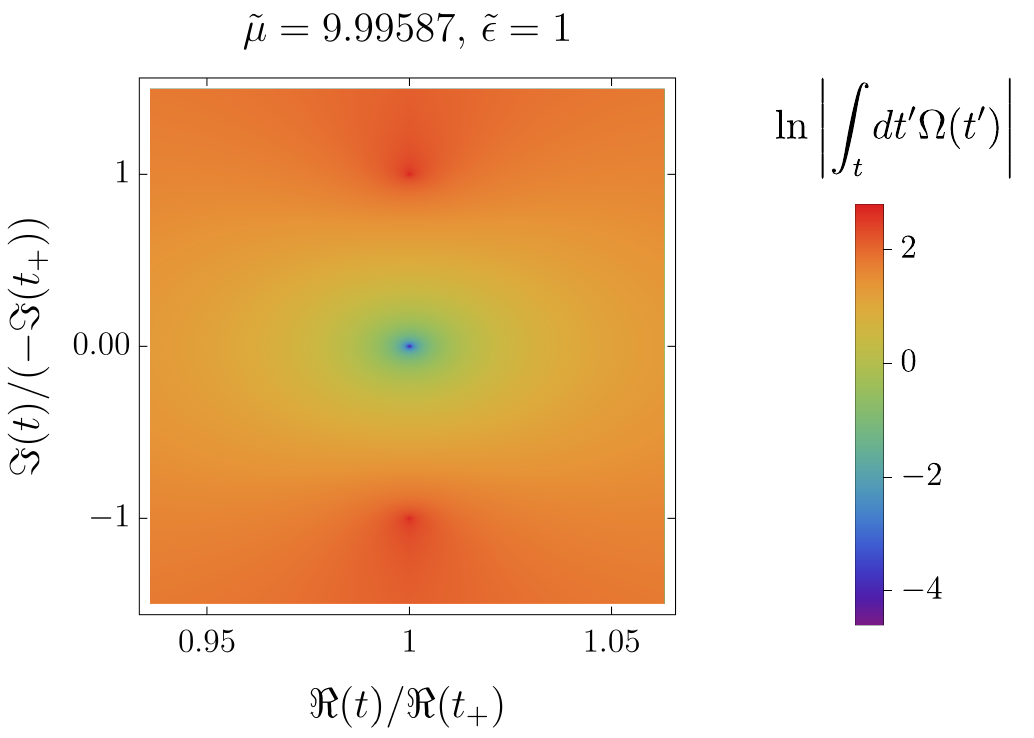}
\caption{The absolute value of the integral in eq. \eqref{eq:IntOmega} in the complex $t$-plane, used to evaluate the Rabi frequency in the misaligned case, eq. \eqref{eq:cminusinterm}. The parameters used are those from fig. \ref{fig:Absomega}. There are zeros at $\pm\Re(t_+)$ and singularities at $\pm t_+$ and $\pm(t_+)^*$.}
\label{fig:AbsArcTan}
\end{figure}

\begin{figure}
\centering
\includegraphics[width=.4\textwidth]{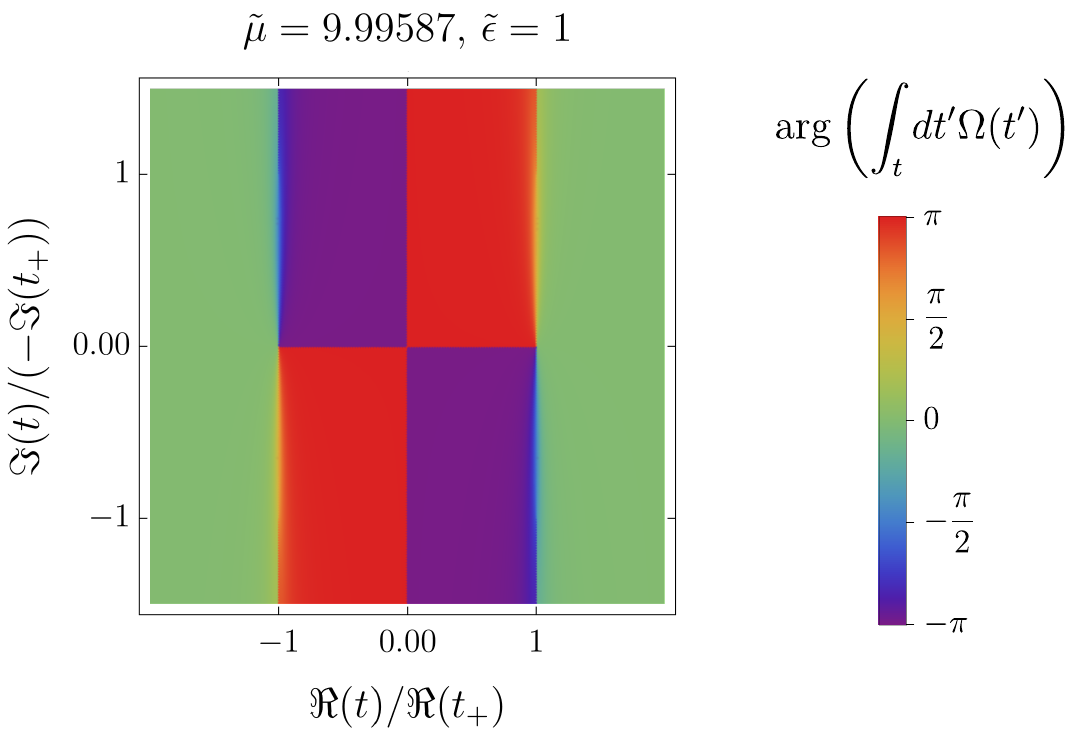}\qquad
\includegraphics[width=.4\textwidth]{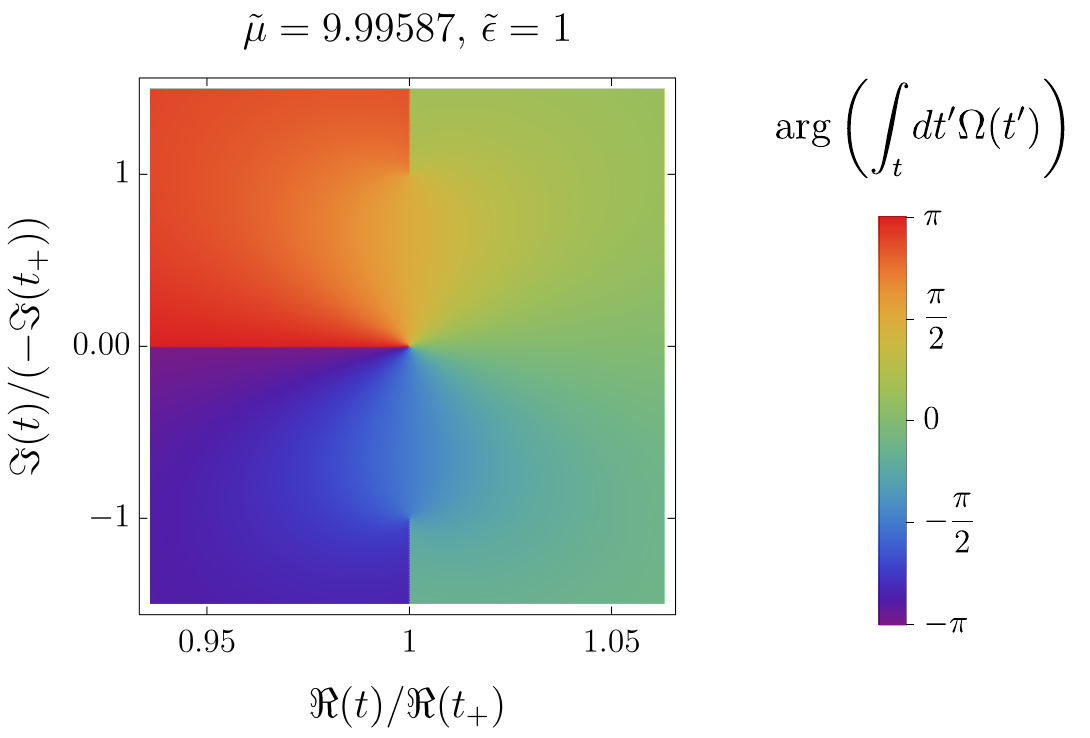}
\caption{Same as fig. \ref{fig:AbsArcTan}, but for the argument of the integral in eq. \eqref{eq:IntOmega} in the complex $t$-plane. The singularities at $\pm t_+$ and $\pm(t_+)^*$ in fig. \ref{fig:AbsArcTan} are also branch points.}
\label{fig:ArgArcTan}
\end{figure}

According to Cauchy integral theorem the integral in eq. \eqref{eq:Cminus} equals
\begin{equation}
\begin{aligned}
&\mathcal{C}_{{\bf k},n'}^-=\frac{1}{2\pi}\times\\
&\left(\int_{-\pi/\Omega}^{\Re(-t_+^*)}\!\!+\int_{\Re(-t_+^*)}^{-t_+^*}\!\!+\int^{\Re(-t_+^*)}_{-t_+^*}\!\!+\int_{\Re(-t_+^*)}^{\Re(t_+)}\!\!+\int_{\Re(t_+)}^{t_+}\!\!+\int^{\Re(t_+)}_{t_+}\!\!+\int^{\pi/\Omega}_{\Re(t_+)}\right)dt\,e^{-in'\Omega t}\tilde{\Omega}_{{\bf k}}(t)e^{-2i\theta_{\bf k}(t)}.
\end{aligned}
\end{equation}
We also reduce the integration domain, by adding the appropriately transformed integrand from the removed domain
\begin{equation}
\begin{aligned}
&\mathcal{C}_{{\bf k},n'}^-=\frac{1}{2\pi}\times\\
&\left(\int_{0}^{\Re(t_+)}\!\!+\int_{\Re(t_+)}^{t_+}\!\!+\int^{\Re(t_+)}_{t_+}\!\!+\int^{\pi/\Omega}_{\Re(t_+)}\right)dt\left(\tilde{\Omega}_{\bf k}(t)e^{-in'\Omega t}e^{-2i\theta_{\bf k}(t)}+\tilde{\Omega}_{\bf k}(-t^*)e^{in'\Omega t^*}e^{-2i\theta_{\bf k}(-t^*)}\right).
\end{aligned}
\end{equation}
Since $\tilde{\Omega}_{\bf k}(t)=-\tilde{\Omega}_{\bf k}(-t^*)$, then
\begin{equation}
\begin{aligned}
\label{eq:Cminusintegral}
&\mathcal{C}_{{\bf k},n'}^-=\frac{1}{2\pi}\times\\
&\left(\int_{0}^{\Re(t_+)}\!\!+\int_{\Re(t_+)}^{t_+}\!\!+\int^{\Re(t_+)}_{t_+}\!\!+\int^{\pi/\Omega}_{\Re(t_+)}\right)dt\left(e^{-in'\Omega t}e^{-2i\theta_{\bf k}(t)}-e^{in'\Omega t^*}e^{-2i\theta_{\bf k}(-t^*)}\right)\tilde{\Omega}_{\bf k}(t).
\end{aligned}
\end{equation}
The integral receives the dominant contribution from the vicinity of $t_+$ where the saddle point of $n'\Omega t+2\theta_{\bf k}(t)$ lies, implying we can use the values of the exponents and the remaining integral at that point
\begin{equation}
\label{eq:cminusinterm}
\begin{aligned}
\mathcal{C}_{{\bf k},n'}^-\approx\frac{1}{2\pi}\left(e^{-in'\Omega t_+}e^{-2i\theta_{\bf k}(t_+)}-e^{in'\Omega t_+^*}e^{-2i\theta_{\bf k}(-t_+^*)}\right)\left(\int_{t_+-\epsilon}^{t_+}\!\!+\int^{t_++\epsilon}_{t_+}\right) dt\, \tilde{\Omega}_{\bf k}(t)\,,
\end{aligned}
\end{equation}
where we slightly deform the integration contour from eq. \eqref{eq:Cminusintegral} and $\epsilon\ll1$. $\epsilon$ is chosen in such a way that $n'\Omega t+2\theta_{\bf k}(t)$ is approximately constant within the domain of radius $\epsilon$ around $t_+$. We now note that
\begin{equation}
\begin{aligned}
\label{eq:IntOmega}
\int_t dt'\, \tilde{\Omega}_{\bf k}(t')=-\frac{1}{2}\frac{\tilde{\mu}}{\sqrt{\tilde{k}_1^2+\tilde{k}_2^2+\tilde{\mu}^2}}\arctan\left(\frac{\tilde{k}_3+\tilde{\mu}^2\tilde{\epsilon}\cos(\Omega t)}{\sqrt{\tilde{k}_1^2+\tilde{k}_2^2+\tilde{\mu}^2}}\right)\,,
\end{aligned}
\end{equation}
which has singularities coinciding with the branch points at $t_{\pm}$ and $(t_{\pm})^*$, see figs. \ref{fig:AbsArcTan} and \ref{fig:ArgArcTan}. The singularities cancel between the integrals in eq. \eqref{eq:cminusinterm}. After choosing $\epsilon=|\Im(t_+)|\ll1$ we have
\begin{equation}
\label{eq:OmegaIntegralmisaligned}
\begin{aligned}
&\left(\int_{t_+-\epsilon}^{t_+}\!\!+\int^{t_++\epsilon}_{t_+}\right) dt\, \tilde{\Omega}_{\bf k}(t)\Bigg|_{\epsilon=|\Im(t_+)|}\approx-1\,.
\end{aligned}
\end{equation}

We next evaluate the exponents in eq. \eqref{eq:cminusinterm}
\begin{equation}
\label{eq:exponentsmisaligned}
\begin{aligned}
n'\Omega t_++2\theta_{\bf k}(t_+)\approx2\int_0^{t_+}dt\,\omega_{\bf k}(t)-2\delta\Omega t_+\,.
\end{aligned}
\end{equation}
The integral is evaluated along the following contour 
\begin{equation}
\begin{aligned}
\int_0^{t_+}dt\,\omega_{\bf k}(t)=\int_0^{\Re(t_+)}dt\,\omega_{\bf k}(t)+\int_{\Re(t_+)}^{t_+}dt\,\omega_{\bf k}(t)\,.
\end{aligned}
\end{equation}
Given eq. \eqref{eq:conditionmisalignedcase}, we have
\begin{equation}
\label{eq:intomegamis1}
\begin{aligned}
\int_0^{\Re(t_+)}dt\,\omega_{\bf k}(t)&=\int_0^{\frac{\pi}{2\Omega}-\frac{\tilde{k}_3}{\tilde{\mu}^2\tilde{\epsilon}\Omega}}dt\,\Omega\sqrt{\tilde{k}_1^2+\tilde{k}_2^2+\tilde{\mu}^2+\left(\tilde{k}_3+\tilde{\mu}^2\tilde{\epsilon}\cos(\Omega t)\right)^2}\\
&\approx\int_0^{\frac{\pi}{2\Omega}}dt\,\Omega\sqrt{\tilde{k}_1^2+\tilde{k}_2^2+\tilde{\mu}^2+\tilde{\mu}^4\tilde{\epsilon}^2\cos^2(\Omega t)}\\
&\approx\int_0^{\frac{\pi}{2\Omega}}dt\,\Omega\Bigg(\sqrt{\tilde{k}_1^2+\tilde{k}_2^2+\tilde{\mu}^2+\left(\tilde{k}_3+\tilde{\mu}^2\tilde{\epsilon}\cos(\Omega t)\right)^2}\\
&\qquad\qquad\qquad-\frac{\left(\tilde{k}_3+\tilde{\mu}^2\tilde{\epsilon}\cos(\Omega t)\right)\tilde{k}_3}{\sqrt{\tilde{k}_1^2+\tilde{k}_2^2+\tilde{\mu}^2+\left(\tilde{k}_3+\tilde{\mu}^2\tilde{\epsilon}\cos(\Omega t)\right)^2}}\Bigg)\\
&\approx n' \frac{\pi}{4}+\delta\frac{\pi}{2}-\tilde{k}_3\frac{\pi}{2}\,,
\end{aligned}
\end{equation}
where in the last expression we used eq. \eqref{eq:RWA}. Furthermore, assuming eq. \eqref{eq:conditionmisalignedcase},
\begin{equation}
\label{eq:intomegamis2}
\begin{aligned}
\int_{\Re(t_+)}^{t_+}dt\,\omega_{\bf k}(t)&=\int_{\frac{\pi}{2\Omega}-\frac{\tilde{k}_3}{\tilde{\mu}^2\tilde{\epsilon}\Omega}}^{\frac{\pi}{2\Omega}-\frac{\tilde{k}_3}{\tilde{\mu}^2\tilde{\epsilon}\Omega}+i\Im(t_+)}dt\,\Omega\sqrt{\tilde{k}_1^2+\tilde{k}_2^2+\tilde{\mu}^2+\left(\tilde{k}_3+\tilde{\mu}^2\tilde{\epsilon}\cos(\Omega t)\right)^2}\\
&\approx\frac{\tilde{k}_1^2+\tilde{k}_2^2+\tilde{\mu}^2}{\tilde{\mu}^2\tilde{\epsilon}}\int_0^{-i} dx\sqrt{1+x^2}\\
&=\frac{\tilde{k}_1^2+\tilde{k}_2^2+\tilde{\mu}^2}{\tilde{\mu}^2\tilde{\epsilon}}\frac{1}{2}\left(x\sqrt{1+x^2}+{\rm arcsinh}(x)\right)\Big|_{x=0}^{x=-i}\\
&\approx -i\frac{\pi}{4\tilde{\epsilon}}\,.
\end{aligned}
\end{equation}
From eqs. \eqref{eq:exponentsmisaligned}, \eqref{eq:intomegamis1} and \eqref{eq:intomegamis2} follows
\begin{equation}
\label{eq:exponentmisaligned1}
\begin{aligned}
n'\Omega t_++2\theta_{\bf k}(t_+)\approx n'\frac{\pi}{2}-\tilde{k}_3\pi-i\frac{\pi}{2\tilde{\epsilon}}\,,
\end{aligned}
\end{equation}
and it can be shown in a similar manner that 
\begin{equation}
\label{eq:exponentmisaligned2}
\begin{aligned}
n'\Omega t_+^*-2\theta_{\bf k}(-t_+^*)\approx n'\frac{\pi}{2}-\tilde{k}_3\pi+i\frac{\pi}{2\tilde{\epsilon}}\,.
\end{aligned}
\end{equation}
Hence, eq. \eqref{eq:Cminus}, in the limit in eq. \eqref{eq:conditionmisalignedcase}, according to eqs. \eqref{eq:cminusinterm}, \eqref{eq:OmegaIntegralmisaligned}, \eqref{eq:exponentmisaligned1}, \eqref{eq:exponentmisaligned2}, becomes
\begin{equation}
\label{eq:Cminusfinal}
\begin{aligned}
\mathcal{C}^-_{{\bf k},n'}=\frac{i}{\pi}\exp\left({-\dfrac{\pi}{2\tilde{\epsilon}}}\right)\sin\left(n'\dfrac{\pi}{2}-\tilde{k}_3\pi\right)\,.
\end{aligned}
\end{equation}

Finally, the long-term time scale from eq. \eqref{eq:tmaxRabi} becomes, after substituting eq. \eqref{eq:Cminusfinal},
\begin{equation}
\begin{aligned}
t_{{\rm max},{\bf k}}=\frac{\pi^2\exp\left(\dfrac{\pi}{2\tilde{\epsilon}}\right)}{2\Omega\left|\sin\left(n'\dfrac{\pi}{2}-\tilde{k}_3\pi\right)\right|}\,.
\end{aligned}
\end{equation}
In the limit of small electric-field amplitude, $\tilde{\epsilon}\ll1$, $t_{{\rm max},{\bf k}}$ is exponentially large, and therefore $\pi/(2t_{{\rm max},{\bf k}})$ (i.e., the Rabi frequency) is exponentially suppressed.

\section{Late-time Rabi oscillations and linear suppression for alignment}
\label{sec:RabiAl}
We now proceed with our approximate analytic description of the Bogoliubov solutions in the aligned case, which we began in Section \ref{sec:SecularAl}. There we proved that at early times, $|t-t_i|\ll t^{(\delta)}_{{\rm max},\bf k}$, on resonance the Bogoliubov coefficients acquire secular terms. We now prove that at late times, $|t-t_i|\sim t^{(\delta)}_{{\rm max},\bf k}$, these secular terms become Rabi-like oscillations. We prove that the Rabi-like dynamics takes place on resonance, but also away from resonance, and the latter leads to a definition of the detuning parameter, $\delta$, in the case of alignment (in a similar manner to the case of misalignment in the preceding section).

We start with a derivation of the Rabi solutions from the equations of motion in eqs. \eqref{eq:alphabetaEoMaligned} and \eqref{eq:alphabetaorigEoMaligned}. We next compute the Rabi frequency explicitly and prove that it is linearly suppressed in the small electric-field amplitude regime, $\tilde{\epsilon}\ll1$.

\subsection{Rabi-like oscillations}
Similarly to the misalignment case, we show that the long term dynamics in the alignment case feature Rabi oscillations. On resonance, the Bogoliubov coefficients oscillate at the Rabi frequency. The resonant oscillations match the early time secular solution from Section \ref{sec:SecularAl}. Away from resonance, the Bogoliubov coefficients oscillate at the generalized Rabi frequency, giving rise to the definition of the detuning parameter, $\delta$, in the alignment case.

We start from the oscillatory Bogoliubov coefficients in the alignment case, eq. \eqref{eq:alphabetaoscal}. At late times they take the form
\begin{equation}
\label{eq:alphabetaalignedansatzlatetimes}
\begin{aligned}
&{{\alpha}}^{l,l'}_{\bf k}(t)=\mathcal{A}_{\bf k}^{l,l'}(t) \exp\left(i\left(\overline{{\omega}_{\bf k}(t')}-\overline{({\omega}_{\bf k}^2(t')+\tilde{\Omega}_{\bf k}^2(t')\tilde{c}^2_{\bf k}(t'))^{1/2}}\right)t\right)\,,\\
&{{\beta}}^{l,-l'}_{\bf k}(t)=(\mathcal{B}_{\bf k}^{l,-l'}(t))^* \exp\left(-i\left(\overline{{\omega}_{\bf k}(t')}-\overline{({\omega}_{\bf k}^2(t')+\tilde{\Omega}_{\bf k}^2(t')\tilde{c}^2_{\bf k}(t'))^{1/2}}\right)t\right)\,,
\end{aligned}
\end{equation}
and at early times $\mathcal{A}^{l,l'}_{\bf k}(t)\rightarrow\delta^{l,l'}$, see eq. \eqref{eq:alphabetaalignedansatz}, whereas at early times $\mathcal{B}^{l,-l'}_{\bf k}(t)$ is calculated in Section \ref{sec:alignedres}.

After substituting eq. \eqref{eq:alphabetaalignedansatzlatetimes} into eq. \eqref{eq:alphabetaorigEoMaligned} we arrive at the system of coupled equations of motion for $\mathcal{A}^{l,l'}_{\bf k}(t)$ and $\mathcal{B}^{l,-l'}_{\bf k}(t)$
\begin{equation}
\label{eq:Rabiallignedv0}
\begin{aligned}
\dot{\mathcal{A}}^{l,l'}_{\bf k}(t)+i\left(\overline{{\omega}_{\bf k}(t')}-\overline{({\omega}_{\bf k}^2(t')+\tilde{\Omega}_{\bf k}^2(t')\tilde{c}^2_{\bf k}(t'))^{1/2}}\right)&{\mathcal{A}}^{l,l'}_{\bf k}(t)\\
=\tilde{\Omega}_{\bf k}(t)\tilde{c}_{\bf k}(t)e^{2i\theta_{\bf k}(t)}e^{2i\overline{({\omega}_{\bf k}^2(t')+\tilde{\Omega}_{\bf k}^2(t')\tilde{c}^2_{\bf k}(t'))^{1/2}}t}&{\mathcal{B}}^{l,-l'}_{\bf k}(t)\,,\\
\dot{\mathcal{B}}^{l,-l'}_{\bf k}(t)-i\left(\overline{{\omega}_{\bf k}(t')}-\overline{({\omega}_{\bf k}^2(t')+\tilde{\Omega}_{\bf k}^2(t')\tilde{c}^2_{\bf k}(t'))^{1/2}}\right)&{\mathcal{B}}^{l,-l'}_{\bf k}(t)\\=-\tilde{\Omega}_{\bf k}(t)\tilde{c}_{\bf k}(t)e^{-2i\theta_{\bf k}(t)}e^{-2i\overline{({\omega}_{\bf k}^2(t')+\tilde{\Omega}_{\bf k}^2(t')\tilde{c}^2_{\bf k}(t'))^{1/2}}t}&{\mathcal{A}}^{l,l'}_{\bf k}(t)\,.
\end{aligned}
\end{equation}
Due to $\omega^2_{\bf k}(t)\gg\tilde{\Omega}^2_{\bf k}(t)\tilde{c}^2_{\bf k}(t)$ and the initial conditions for the Bogoliubov coefficients given in eq. \eqref{eq:BogInit}, eq. \eqref{eq:Rabiallignedv0} simplifies for $l'=l$ to
\begin{equation}
\label{eq:Rabiallignedv1}
\begin{aligned}
&\dot{\mathcal{A}}^{l,l}_{\bf k}(t)
\approx\tilde{\Omega}_{\bf k}(t)\tilde{c}_{\bf k}(t)e^{2i\theta_{\bf k}(t)}e^{2i\overline{({\omega}_{\bf k}^2(t')+\tilde{\Omega}_{\bf k}^2(t')\tilde{c}^2_{\bf k}(t'))^{1/2}}t}{\mathcal{B}}^{l,-l}_{\bf k}(t)\,,\\
&\dot{\mathcal{B}}^{l,-l}_{\bf k}(t)\approx-\tilde{\Omega}_{\bf k}(t)\tilde{c}_{\bf k}(t)e^{-2i\theta_{\bf k}(t)}e^{-2i\overline{({\omega}_{\bf k}^2(t')+\tilde{\Omega}_{\bf k}^2(t')\tilde{c}^2_{\bf k}(t'))^{1/2}}t}{\mathcal{A}}^{l,l}_{\bf k}(t)\,,
\end{aligned}
\end{equation}
and vanishes for $l'=-l$.

\subsubsection{Rotating-wave approximation}

To make further progress with the system in eq. \eqref{eq:Rabiallignedv1} we implement a Fourier expansion of its coefficients, which are periodic. More specifically, we make use of the first line in eq. \eqref{eq:FourierExpan}. Then eq. \eqref{eq:Rabiallignedv1} can be re-cast into
\begin{equation}
\label{eq:RabialignedP}
\begin{aligned}
&\dot{\mathcal{A}}^{l,l}_{\bf k}(t)=\mathcal{B}^{l,-l}_{\bf k}(t)\sum_{n=-\infty}^{\infty}\left(\mathcal{P}_{{\bf k},-n}^-\right)^*e^{in\Omega t}e^{2i\overline{({\omega}_{\bf k}^2(t')+\tilde{\Omega}_{\bf k}^2(t')\tilde{c}_{\bf k}^2(t'))^{1/2}}t}\,,\\
&\dot{\mathcal{B}}^{l,-l}_{\bf k}(t)=-\mathcal{A}^{l,l}_{\bf k}(t)\sum_{n=-\infty}^{\infty}\mathcal{P}_{{\bf k},n}^-e^{in\Omega t}e^{-2i\overline{({\omega}_{\bf k}^2(t')+\tilde{\Omega}_{\bf k}^2(t')\tilde{c}_{\bf k}^2(t'))^{1/2}}t}\,.
\end{aligned}
\end{equation}
To implement the rotating-wave approximation we define
\begin{equation}
\label{eq:RWAaligned}
\begin{aligned}
\left(\frac{2}{\Omega}\right)\overline{(\omega^2_{\bf k}(t)+\tilde{\Omega}_{\bf k}^2(t)\tilde{c}_{\bf k}^2(t))^{1/2}}\equiv n'+2\delta\,,\quad n'\in\mathbb{N}_0\,,\quad0<\delta<1/2\,,
\end{aligned}
\end{equation}
where $\delta$ is the detuning parameter in the aligned case. We next take into account that the $\mathcal{A}$ and $\mathcal{B}$ functions evolve with time much more slowly than the exponential factors. Thus, the averaging of eq. \eqref{eq:RabialignedP} over several background oscillations (over few $T=2\pi/\Omega$) implies that only the $n'$ terms remain in the sums and we arrive at
\begin{equation}
\label{eq:RabialignedRWA}
\begin{aligned}
&\dot{\mathcal{A}}^{l,l}_{\bf k}(t)=\mathcal{B}^{l,-l}_{\bf k}(t)\left(\mathcal{P}_{{\bf k},n'}^-\right)^*e^{i2 \Omega \delta t}\,,\\
&\dot{\mathcal{B}}^{l,-l}_{\bf k}(t)=-\mathcal{A}^{l,l}_{\bf k}(t)\mathcal{P}_{{\bf k},n'}^-e^{-i2\Omega\delta t}\,,
\end{aligned}
\end{equation}
which is the rotating wave approximation in the alignment case.

\subsubsection{Rabi-like solutions}

\begin{figure}
\centering
\includegraphics[width=.4\textwidth]{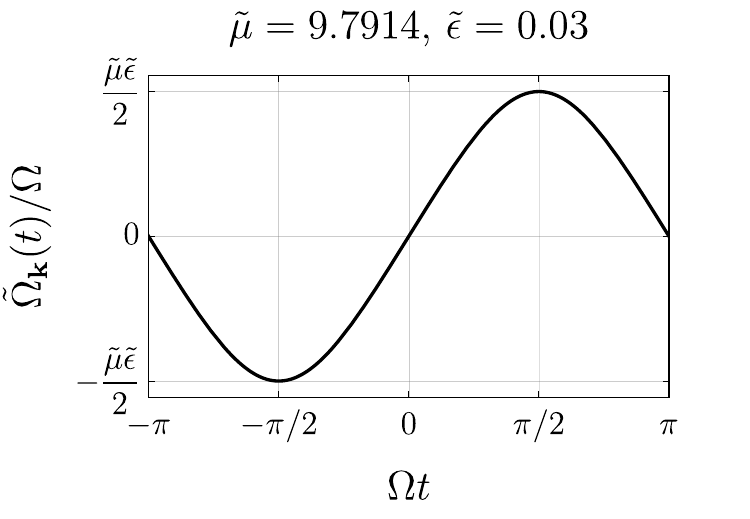}
\includegraphics[width=.4\textwidth]{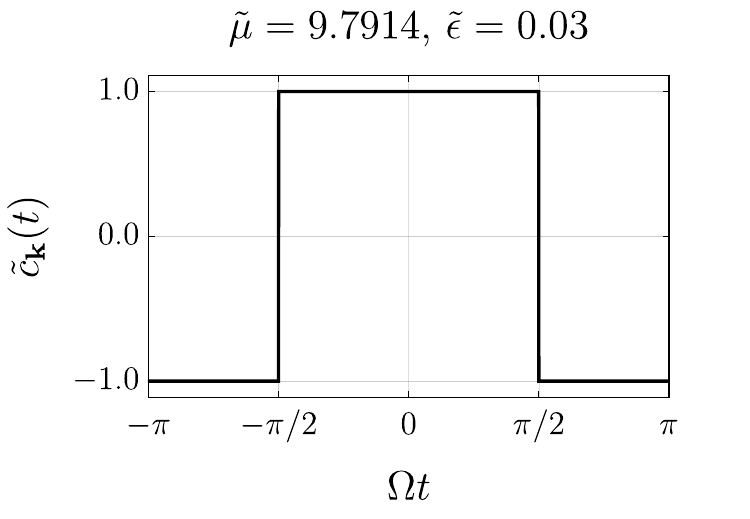}
\caption{The evolution of the periodic function $\tilde{\Omega}_{\bf k}(t)$, which we refer to as the Rabi coefficient (left panel, see also eq. \eqref{eq:omegaal}) and the periodic function $\tilde{c}_{\bf k}(t)$ (right panel, see also eq. \eqref{eq:ckmisal}). The parameters are for the aligned case given in fig. \ref{fig:AlignedPerturbative}. $\tilde{\Omega}_{\bf k}(t)$ has the shape of a sin with a height of $\Omega\tilde{\mu}\tilde{\epsilon}/2$. $\tilde{c}_{\bf k}(t)$ in the aligned case is exactly ($\tilde{c}_{\bf k}^2(t)=1$ for all $t$) a rectangular wave, approaching a square wave varying between $-1$ and $1$, with a period $2\pi/\Omega$ in the limit of eq. \eqref{eq:conditionalignedcase}.}
\label{fig:OmegatAligned}
\end{figure}

Eq. \eqref{eq:RabialignedRWA} has solutions, respecting the initial conditions in eq. \eqref{eq:BogInit}, given by
\begin{equation}
\begin{aligned}
&\mathcal{A}^{l,l}_{\bf k}(t)=\left(\cos\left(\sqrt{|\mathcal{P}_{{\bf k},n'}^{-}|^2+\Omega^2\delta^2}t\right)-\frac{i\Omega\delta \sin\left(\sqrt{|\mathcal{P}_{{\bf k},n'}^{-}|^2+\Omega^2\delta^2}t\right)}{\sqrt{|\mathcal{P}_{{\bf k},n'}^{-}|^2+\Omega^2\delta^2}}\right)e^{i\Omega\delta t}\,,\\
&\mathcal{B}^{l,-l}_{\bf k}(t)=-\frac{\mathcal{P}_{{\bf k},n'}^{-} \sin\left(\sqrt{|\mathcal{P}_{{\bf k},n'}^{-}|^2+\Omega^2\delta^2}t\right)}{\sqrt{|\mathcal{P}_{{\bf k},n'}^{-}|^2+\Omega^2\delta^2}}e^{-i\Omega\delta t}\,.
\end{aligned}
\end{equation}
Thus, the occupation numbers reduce to
\begin{equation}
\label{eq:Rabimisaloccnumbal}
\begin{aligned}
\tilde{n}_{a,{\bf k}}(t)=\left|\mathcal{B}^{l,-l}_{\bf k}(t)\right|^2=\frac{|\mathcal{P}_{{\bf k},n'}^{-}|^2 }{|\mathcal{P}_{{\bf k},n'}^{-}|^2+\Omega^2\delta^2}\sin^2\left(\sqrt{|\mathcal{P}_{{\bf k},n'}^{-}|^2+\Omega^2\delta^2}t\right)\,.
\end{aligned}
\end{equation}
A comparison of eq. \eqref{eq:Rabimisaloccnumbal} with eq. \eqref{eq:detunedmual} shows that the Rabi solutions account for the $(t_{{\rm max},{\bf k}}^{(\delta)}/t_{{\rm max},{\bf k}})^2\sin^2(\pi t/(2t^{(\delta)}_{{\rm max},{\bf k}}))$ factors and that
\begin{equation}
\label{eq:tmaxdeltaRabial}
t^{(\delta)}_{{\rm max},{\bf k}}=\frac{\pi}{2}\frac{1}{\sqrt{|\mathcal{P}^-_{{\bf k},n'}|^2+\Omega^2\delta^2}}\,.
\end{equation}
For $\delta=0$, we are in the tuned regime given in eq. \eqref{eq:tunedmu}, and
\begin{equation}
\label{eq:tmaxRabial}
t_{{\rm max},{\bf k}}=\frac{\pi}{2}\frac{1}{|\mathcal{P}_{{\bf k},n'}^-|}\,.
\end{equation}

\subsection{Linearly-suppressed Rabi frequency}
\label{sec:RabiFreqAl}

The Rabi frequency is $|\mathcal{P}^-_{{\bf k},n'}|$ in the aligned case. It gives the long-term time scale in the tuned case, eq. \eqref{eq:tmaxRabial}. The long-term time scale in the detuned case, eq. \eqref{eq:tmaxdeltaRabial}, is given by the generalized Rabi frequency $\sqrt{|\mathcal{P}^-_{{\bf k},n'}|^2+\Omega^2\delta^2}$. We now compute analytically $|\mathcal{P}^-_{{\bf k},n'}|$, and show that it is linearly suppressed for perturbatively small electric-field amplitudes, $\tilde{\epsilon}\ll\tilde{\mu}^{-1}$ in the non-relativistic limit
\begin{equation}
\label{eq:conditionalignedcase}
\begin{aligned}
\tilde{k}_3\ll\tilde{\mu}^2\tilde{\epsilon}\ll\tilde{\mu}\,.
\end{aligned}
\end{equation}

We begin with the expression, following from the definition in the first line in eq. \eqref{eq:FourierExpan},
\begin{equation}
\label{eq:Pminus}
\mathcal{P}^-_{{\bf k},n'}=\frac{1}{2\pi}\int_{-\pi/\Omega}^{\pi/\Omega}dt\,e^{-in'\Omega t}\tilde{\Omega}_{{\bf k}}(t)\tilde{c}_{\bf k}(t)e^{-2i\theta_{\bf k}(t)}\,.
\end{equation}
In the limit of eq. \eqref{eq:conditionalignedcase}
\begin{equation}
\label{eq:omegaal}
\begin{aligned}
\tilde{\Omega}_{\bf k}(t)\approx\frac{\Omega}{2}\tilde{\mu}\tilde{\epsilon}\sin\left(\Omega t\right)\,,\qquad \theta_{\bf k}(t)\approx0\,,
\end{aligned}
\end{equation}
and $\tilde{c}_{\bf k}(t)$ is a square wave varying between $-1$ and $1$, with a period $2\pi/\Omega$, see fig. \ref{fig:OmegatAligned}. Hence,
\begin{equation}
\label{eq:pminus}
\begin{aligned}
\mathcal{P}_{{\bf k},n'}^-=\begin{cases}
        0\,,\qquad &\text{if $n'$ is odd},
        \\
        -\Omega\dfrac{\tilde{\mu}\tilde{\epsilon}i^{n'+1}n'}{\pi(n'^2-1)}\,, &\text{if $n'$ is even}.
        \end{cases}
\end{aligned}
\end{equation}
Furthermore, in the limit of eq. \eqref{eq:conditionalignedcase}, eq. \eqref{eq:RWAaligned} reduces to
\begin{equation}
\label{eq:mualignedcond}
\begin{aligned}
2\tilde{\mu}\approx n'+2\delta\,,
\end{aligned}
\end{equation}
implying that on resonance, $\delta\rightarrow0$, due to eqs. \eqref{eq:pminus} and \eqref{eq:mualignedcond},
\begin{equation}
\label{eq:mualigned}
\begin{aligned}
2\tilde{\mu}=n',\qquad \text{$n'$ is even}\,,
\end{aligned}
\end{equation}
accounting for the integer values of $\tilde{\mu}$ in fig. \ref{fig:FloquetAligned} in the limit of $\tilde{\epsilon}\rightarrow0$, and also for the absence of half-integer values.

Thus, eq. \eqref{eq:Pminus}, in the limit of eq. \eqref{eq:conditionalignedcase}, according to eqs. \eqref{eq:pminus}, \eqref{eq:mualigned} reduces to
\begin{equation}
\label{eq:Pminusfinal}
\begin{aligned}
\mathcal{P}_{{\bf k},n'}^-=\begin{cases}
        0\,,\qquad &\text{if $n'$ is odd},
        \\
        -\Omega\dfrac{\tilde{\epsilon}}{2\pi}i^{n'+1}\dfrac{n'^2}{(n'^2-1)}\,, &\text{if $n'$ is even}.
        \end{cases}
\end{aligned}
\end{equation}

Therefore, the long-term time scale from eq. \eqref{eq:tmaxRabial} takes the form, upon substituting eq. \eqref{eq:Pminusfinal},
\begin{equation}
\label{eq:tmaxal}
\begin{aligned}
t_{{\rm max},{\bf k}}=\frac{\pi^2}{\Omega\tilde{\epsilon}}\frac{n'^2-1}{n'^2}\,,\qquad\text{for $n'$ even}\,.
\end{aligned}
\end{equation}
Hence, in the limit of perturbatively small electric-field amplitude, $\tilde{\epsilon}\ll\tilde{\mu}^{-1}$, the Rabi frequency $\pi/(2t_{{\rm max},{\bf k}})$ is linearly suppressed. In that limit we note that for $1\ll2\tilde{\mu}=n'$
\begin{equation}
t_{{\rm max},{\bf k}}\approx\frac{\pi^2}{\Omega\tilde{\epsilon}}\,,
\end{equation}
for all large even $n'$.

\section{Parametric dependence of the Resonant Schwinger effect}
\label{sec:parameters}
Having described the various types of solutions for the Bogoliubov coefficients in Section \ref{sec:ResSols}, explored semi-analytically their resonant patterns in Section \ref{sec:Floquet}, found the conditions for resonance in Section \ref{sec:Secular}, determined the time scales of resonant growth in Sections \ref{sec:RabiMisal} and \ref{sec:RabiAl} in parameter regimes allowing analytic treatment, we now investigate systematically all regions in parameter space.

The solutions depend on the five dimensionless parameters\footnote{The time scales are given in units of the inverse of the angular frequency of the oscillating electric field, $\Omega$, see eq. \eqref{eq:Eper}.}
\begin{equation}
\begin{aligned}
\tilde{\theta},\,\tilde{k},\,\delta,\,\tilde{\epsilon},\,\tilde{\mu}\,,
\end{aligned}
\end{equation}
where
\begin{equation}
\begin{aligned}
\cos\tilde{\theta}=\frac{\tilde{k}_3}{\tilde{k}}\,,
\end{aligned}
\end{equation}
gives the cosine of the angle between the axis of the electric field and the axis of the electron-positron pair,
\begin{equation}
\begin{aligned}
\tilde{k}=\sqrt{\tilde{k}_1^2+\tilde{k}_2^2+\tilde{k}_3^2}\,,
\end{aligned}
\end{equation}
is the magnitude of the normalized momentum, see eq. \eqref{eq:normalizedmomentumcomponents}, $\delta$ is the detuning parameter defined in eq. \eqref{eq:RWA} for $|\cos\tilde{\theta}|\neq1$ and in eq. \eqref{eq:RWAaligned} for $|\cos\tilde{\theta}|=1$, $\tilde{\epsilon}$ is the normalized electric field amplitude, see eq. \eqref{eq:elecampl}, and $\tilde{\mu}$ is the normalized electron mass, see eq. \eqref{eq:mudef}. The solutions do not depend on the ratio $\tilde{k}_1/\tilde{k}_\perp$ for a fixed $\tilde{k}_\perp=\sqrt{\tilde{k}_1^2+\tilde{k}_2^2}$, i.e., there is axial symmetry around the axis of the electric field, and there is dependence only on the polar angle, $\tilde{\theta}$, but not on the azimuthal angle $\tilde{\varphi}\equiv\arccos\left(\tilde{k}_1/\tilde{k}_\perp\right)$ as a consequence of the axial symmetry of the electric field background. 

\subsection{Detuned regime}
When the detuning parameter is sizable
\begin{equation}
\begin{aligned}
\delta=\mathcal{O}(1)\,,
\end{aligned}
\end{equation}
we are away from the resonance regime, i.e., we are away from the resonance bands such as those in figs. \ref{fig:Floquet}, \ref{fig:FloquetAligned}, \ref{fig:FlouetbarOmega}, \ref{fig:FloquetOmegaAligned} and there is no pair-particle production
\begin{equation}
\begin{aligned}
\beta^{l,l'}_{\bf k}(t)\approx0\,,
\end{aligned}    
\end{equation}
see right panels in figs. \ref{fig:DeTuned}, \ref{fig:AlignedDetuned} and Section \ref{sec:Nonrespp}. This is the general case, which is not of experimental interest.

\subsection{Tuned regime}

In the special case of the tuned regime, when the detuning parameter is vanishingly small
\begin{equation}
\begin{aligned}
|\delta|\ll1\,,
\end{aligned}
\end{equation}
we are in the resonance regime, i.e., we are near or in the resonance bands such as those in figs. \ref{fig:Floquet}, \ref{fig:FloquetAligned}, \ref{fig:FlouetbarOmega}, \ref{fig:FloquetOmegaAligned}, and we can have significant pair-particle production
\begin{equation}
\begin{aligned}
0<|\beta^{l,l'}_{\bf k}(t)|\leq1\,,
\end{aligned}
\end{equation}
see left panels in figs. \ref{fig:Tuned}, \ref{fig:DeTuned}, \ref{fig:Aligned}, \ref{fig:AlignedDetuned}, \ref{fig:AlignedPerturbative}. The evolution of the occupation number is given by the Rabi-like solutions, eqs. \eqref{eq:Rabimisaloccnumb} and \eqref{eq:Rabimisaloccnumbal}.

The tuned regime is divided into two cases -- the case of misaligned momentum with the electric-field axis ($|\cos\tilde{\theta}|\neq1$), and the case of aligned momentum with the electric-field axis ($|\cos\tilde{\theta}|=1$). The case of misaligned momentum, Section \ref{sec:Misalmtm}, gives rise to very slow (exponentially suppressed) pair-particle production rate and is not of experimental interest. The case of aligned momentum, Section \ref{sec:Almtm}, can give rise to fast (only linearly suppressed) pair-particle production rate and is of experimental interest.

\subsubsection{Misaligned momentum}
\label{sec:Misalmtm}

In the tuned regime, in the case of misaligned momentum with the electric-field axis,
\begin{equation}
\begin{aligned}
|\cos\tilde{\theta}|\neq1\,,
\end{aligned}
\end{equation}
the occupation number follows Rabi-like dynamics, eq. \eqref{eq:Rabimisaloccnumb}, and when $\delta=0$ exactly, the amplitude of the Rabi oscillations of the occupation number is $1$. However, the frequency of Rabi oscillations is very slow (exponentially suppressed). Hence, even though the particle production is sizable, the rate of particle production is very slow (exponentially suppressed), and the case of misaligned momentum in the tuned regime is not of experimental interest. We now discuss the various subsets of particle production depending on the sizes of $\tilde{k}$, $\tilde{\epsilon}$ and $\tilde{\mu}$.

{\bf Non-relativistic momentum}. In the tuned regime, when the misaligned momentum is non-relativistic, we observe exponentially suppressed particle-production rate (Rabi frequency), eq. \eqref{eq:Cminusfinal}, when the electric-field amplitude is non-perturbatively large, $\tilde{k}\ll\tilde{\mu}\ll\tilde{\mu}^2\tilde{\epsilon}$. We find numerically the pair-production rate (Rabi frequency) is further suppressed upon decreasing the amplitude of the electric field, i.e., when $\tilde{k}\ll\tilde{\mu}^2\tilde{\epsilon}\ll\tilde{\mu}$, as well as $\tilde{\mu}^2\tilde{\epsilon}\ll\tilde{k}\ll\tilde{\mu}$; we cannot describe analytically the further suppression. We note that the further suppression is expected, since the electric field is weaker.

{\bf Relativistic momentum}. In the tuned regime, when the misaligned momentum is relativistic, we observe further suppression (of the already exponentially suppressed particle-production rate (Rabi frequency) in the non-relativistic large-electric-field amplitude case, eq. \eqref{eq:Cminusfinal}) for perturbatively small electric-field amplitudes, i.e., when $\tilde{\mu}\ll\tilde{\mu}^2\tilde{\epsilon}\ll\tilde{k}$, and $\tilde{\mu}^2\tilde{\epsilon}\ll\tilde{\mu}\ll\tilde{k}$. However, we cannot describe analytically the further suppression. We note that it is expected, since it takes more energy to produce relativistic particles in comparison to non-relativistic ones, and also the electric field is weaker. However, when $\tilde{\mu}\ll\tilde{k}\ll\tilde{\mu}^2\tilde{\epsilon}$, i.e., in the relativistic regime with a non-perturbatively large electric field amplitude, the particle-production rate (Rabi frequency) is roughly comparable to the exponentially suppressed rate in the case of the non-relativistic regime with a non-perturbatively large electric field amplitude, eq. \eqref{eq:Cminusfinal}. Nevertheless, we cannot derive the parametric dependence analytically. It has a complicated, non-monotonic form.

\begin{figure}
\centering
\includegraphics[width=.4\textwidth]{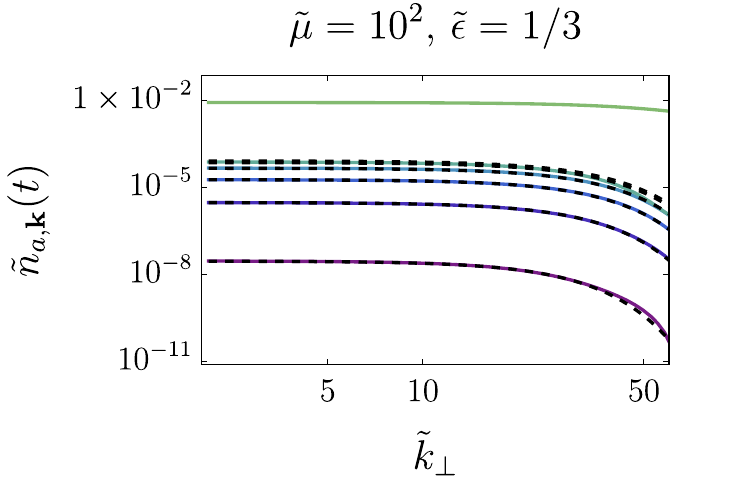}
\includegraphics[width=.4\textwidth]{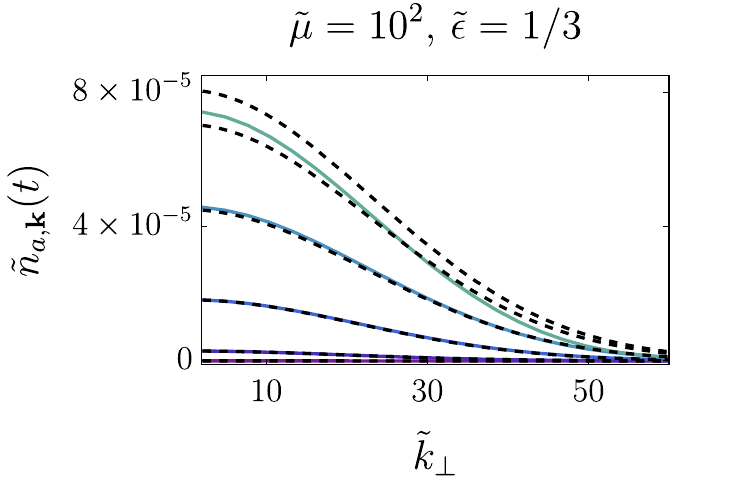}
\caption{In color we show the occupation numbers at time $\Omega t=\pi/2$, with the electric field from fig. \ref{fig:Eback}, starting from initial time $\Omega t_i=0$, for various wavenumbers ${\bf k}/\Omega=(\tilde{k}_1,\tilde{k}_2,\tilde{k}_3)$, without tuning, $\delta=\mathcal{O}(1)$. On the horizontal axis we have the magnitude of the component of the wavenumber transverse to the electric field, $\tilde{k}_\perp=\sqrt{\tilde{k}_1^2+\tilde{k}_2^2}$. From purple to aqua we have for the component of the wavenumber along the axis of the electric field $\tilde{k}_3=-2800, -2240, -1680, -1120, -560, 0$. All these modes fulfill the condition for particle production, $-\tilde{\mu}^2\tilde{\epsilon}<\tilde{k}_3<-\tilde{\mu}^2\tilde{\epsilon}\cos(\Omega t)$, and that is why they are excited. In black dashed, from bottom to top we show the corresponding formula for the occupations in the standard Schwinger effect, $\tilde{n}_{a,{\bf k}}=\exp(-\pi(m^2+k_\perp^2)/(e|E_3(t_{\bf k})|))$, where $t_{\bf k}$ is given in eq. \eqref{eq:tk}. For the purple and blue modes $\tilde{k}_3\ll-\tilde{\mu}^2\tilde{\epsilon}\cos(\Omega t)$, and they are approximately settled on the expected black dashed curves. For the aqua mode $\tilde{k}_3\sim-\tilde{\mu}^2\tilde{\epsilon}\cos(\Omega t)$, and it is still transitioning to its expected value. However, see also in fig. \ref{fig:SchwingerFormula3} the same modes at a later time, when transitioning is over and the modes are settled exactly on the expected black dashed curves.}
\label{fig:SchwingerFormula1}
\end{figure}

\subsubsection{Aligned momentum}
\label{sec:Almtm}

In the case of aligned momentum with the electric-field axis, in the tuned regime,
\begin{equation}
\begin{aligned}
|\cos\tilde{\theta}|=1\,,
\end{aligned}
\end{equation}
the occupation number exhibits Rabi-like oscillations, eq. \eqref{eq:Rabimisaloccnumbal}. In particular, for $\delta=0$ exactly, the amplitude of the Rabi oscillations of the occupation number equals $1$. Furthermore, the frequency of Rabi oscillations is relatively large (only linearly suppressed in electric-field amplitude). Thus, in addition to the particle production being significant, the rate of particle production is sizable, and the case of aligned momentum in the tuned regime is of experimental interest. We now outline the different subsets of particle production characterized by the sizes of $|\tilde{k}_3|$, $\tilde{\epsilon}$ and $\tilde{\mu}$.

{\bf Non-relativistic momentum}. In the tuned regime, for an aligned momentum which is non-relativistic, we find only linearly suppressed particle-production rate (Rabi frequency), eq. \eqref{eq:Pminusfinal}, when the electric-field amplitude is perturbatively small, $|\tilde{k}_3|\ll\tilde{\mu}^2\tilde{\epsilon}\ll\tilde{\mu}$. We find numerically the pair-production rate (Rabi frequency) upon increasing the amplitude of the electric field, i.e., when $|\tilde{k}_3|\ll\tilde{\mu}\ll\tilde{\mu}^2\tilde{\epsilon}$, approximately retains its analytic form, eq. \eqref{eq:Pminusfinal}, see fig. \ref{fig:Aligned}. On the other hand, upon decreasing the electric-field amplitude, i.e., when $\tilde{\mu}^2\tilde{\epsilon}\ll|\tilde{k}_3|\ll\tilde{\mu}$, we observe further suppression of the pair-production rate (Rabi frequency). We cannot describe the suppression analytically. We note that a suppression is expected, since the electric field is weaker.

{\bf Relativistic momentum}. When the aligned momentum in the tuned regime is relativistic, we observe further suppression (of the already linearly suppressed particle-production rate (Rabi frequency) in the non-relativistic small-electric-field-amplitude case, eq. \eqref{eq:Pminusfinal}) when the electric field amplitude is perturbatively small, i.e., for  $\tilde{\mu}\ll\tilde{\mu}^2\tilde{\epsilon}\ll|\tilde{k}_3|$ and $\tilde{\mu}^2\tilde{\epsilon}\ll\tilde{\mu}\ll|\tilde{k}_3|$. We cannot describe analytically the further suppression. We note that it is expected, since it takes more energy to produce relativistic particles in comparison to non-relativistic ones. Furthermore, in the tuned, aligned, relativistic regime with a non-perturbatively large electric field amplitude, $\tilde{\mu}\ll|\tilde{k}_3|\ll\tilde{\mu}^2\tilde{\epsilon}$, we find numerically that the pair-production rate (Rabi frequency) is suppressed in comparison with the analytic form, eq. \eqref{eq:Pminusfinal}.

\begin{figure}
\centering
\includegraphics[width=.4\textwidth]{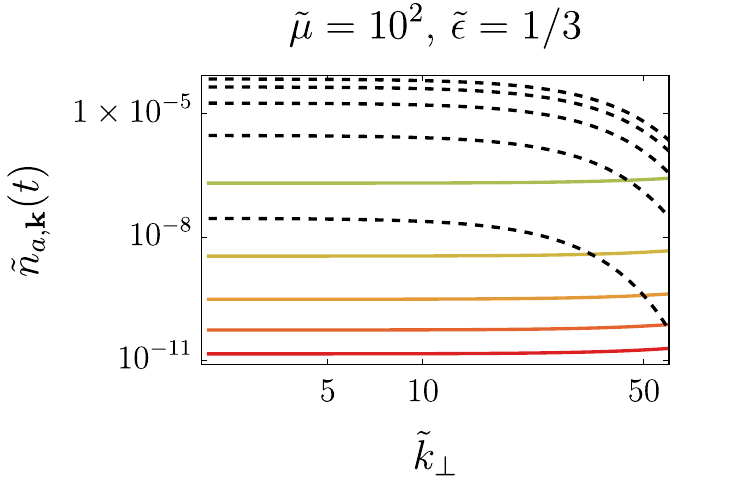}
\includegraphics[width=.4\textwidth]{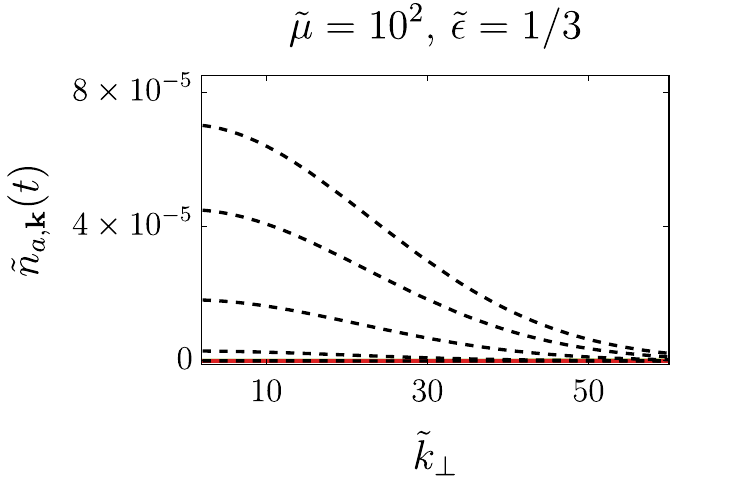}
\caption{Same as fig. \ref{fig:SchwingerFormula1}, but for different $\tilde{k}_3$. From green to red we have for the component of the wavenumber along the axis of the electric field $\tilde{k}_3=560, 1120, 1680, 2240, 2800$. All these modes fulfill the condition for no particle production, $-\tilde{\mu}^2\tilde{\epsilon}\cos(\Omega t)<\tilde{k}_3$, and that is why they are not excited. In black dashed, from top to bottom we show the corresponding formula for the occupations in the standard Schwinger effect, $\tilde{n}_{a,{\bf k}}=\exp(-\pi(m^2+k_\perp^2)/(e|E_3(t_{\bf k})|))$, where $t_{\bf k}$ is given in eq. \eqref{eq:tk}. None of the modes is settled on the expected black dashed curves, since no excitation has occurred yet. However, see also in fig. \ref{fig:SchwingerFormula4} the same modes at a later time, when excitation has occurred and the modes are settled exactly on the expected black dashed curves. We note that the black dashed curves are the same as the bottom five dashed curves in fig. \ref{fig:SchwingerFormula1}.}
\label{fig:SchwingerFormula2}
\end{figure}

\section{Non-resonant Schwinger production of electron-positron pairs}
\label{sec:Nonrespp}

After introducing in Section \ref{sec:Theory} the novel four-mode Bogoliubov formalism describing the pair-production of fermions in the time-dependent electric background given in Section \ref{sec:OscElecFld}, we then study the resonant solutions of the Bogoliubov coefficients in Sections \ref{sec:ResSols}-\ref{sec:parameters}. The resonant solutions occur for special sets of parameters, involving tuning. We now consider the Bogoliubov solutions for parameter sets not involving tuning, i.e., away from resonance, for the time-dependent electric background given in Section \ref{sec:OscElecFld}. We show that the Bogoliubov solutions in that regime reproduce precisely the results for the standard Schwinger effect involving pair-particle production in a constant electric field, validating our four-mode Bogoliubov formalism. 

\begin{figure}
\centering
\includegraphics[width=.4\textwidth]{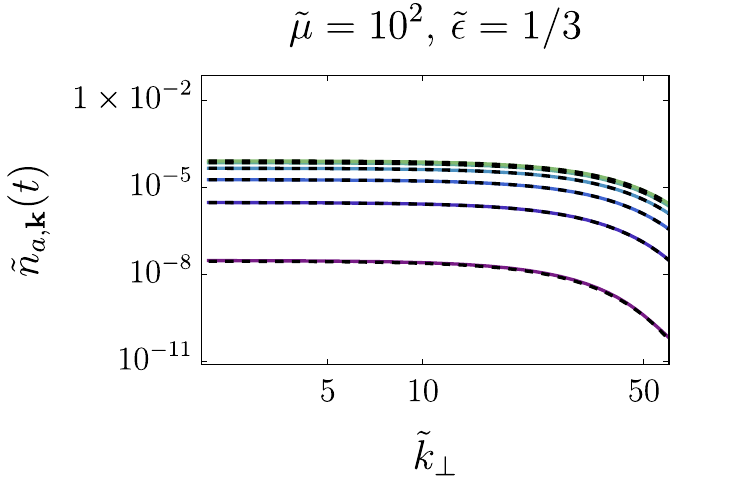}
\includegraphics[width=.4\textwidth]{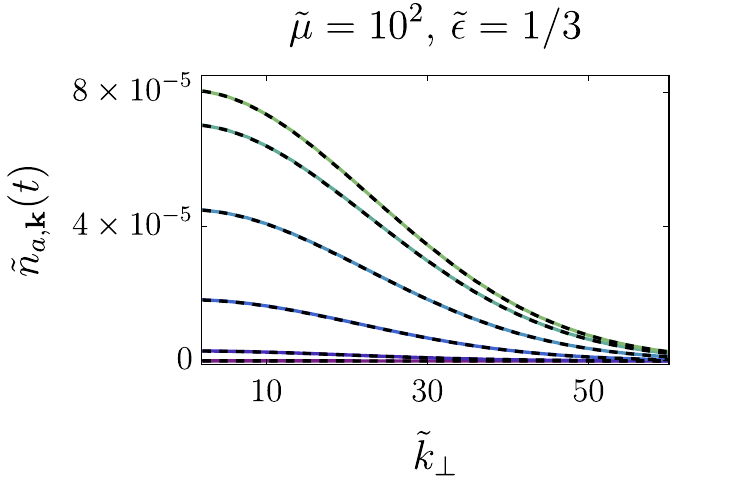}
\caption{Same as fig. \ref{fig:SchwingerFormula1}, but for $\Omega t=\pi$. Now for all modes $\tilde{k}_3\ll-\tilde{\mu}^2\tilde{\epsilon}\cos(\Omega t)$, transitioning is over and all modes are settled exactly on the expected black dashed curves for the standard Schwinger effect, proving the validity of our four-mode Bogoliubov formalism.}
\label{fig:SchwingerFormula3}
\end{figure}

\begin{figure}
\centering
\includegraphics[width=.4\textwidth]{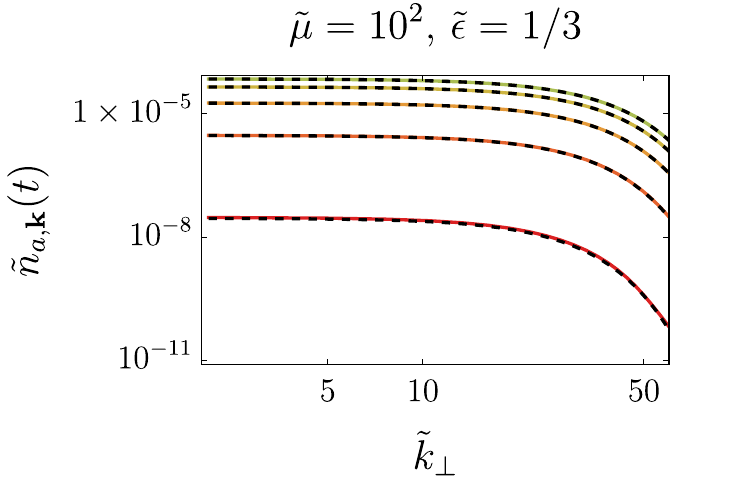}
\includegraphics[width=.4\textwidth]{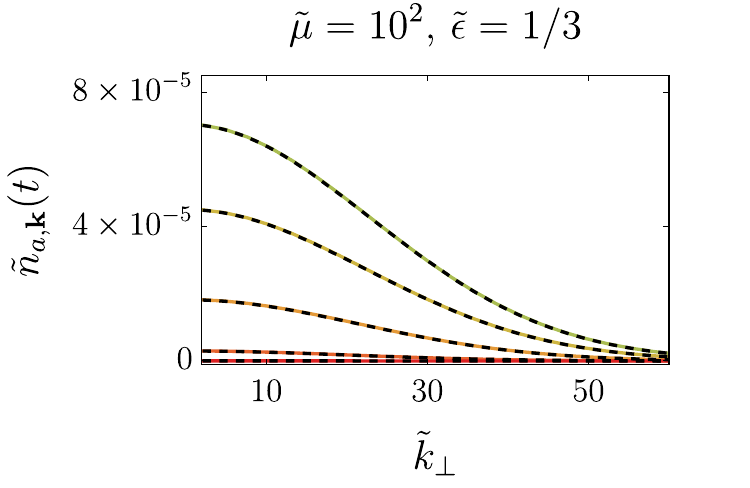}
\caption{Same as fig. \ref{fig:SchwingerFormula2}, but for $\Omega t=\pi$. Now for all modes $\tilde{k}_3\ll-\tilde{\mu}^2\tilde{\epsilon}\cos(\Omega t)$, excitation and transitioning are over and all modes are settled exactly on the expected black dashed curves for the standard Schwinger effect, proving the validity of our four-mode Bogoliubov formalism. We note that the black dashed curves are the same as the bottom five dashed curves in fig. \ref{fig:SchwingerFormula3}.}
\label{fig:SchwingerFormula4}
\end{figure}

For the electric-field background from fig. \ref{fig:Eback}, the particle production for a given $\bf k$ occurs around $\Omega t\approx\Omega t_{\bf k}$, where
\begin{equation}
\label{eq:tk}
\begin{aligned}
\Omega t_{\bf k}=\arccos\left(-\frac{\tilde{k}_3}{\tilde{\mu}^2\tilde{\epsilon}}\right)\,.
\end{aligned}
\end{equation}
Later on, $\pi>\Omega t>\Omega t_{\bf k}>0$, we find numerically, that for the non-resonant cases (i.e., for absence of tuning, $\delta=\mathcal{O}(1)$)
\begin{equation}
\begin{aligned}
\label{eq:nonreson}
\tilde{n}^l_{a,{\bf k}}(t)=\exp\left(-\frac{\pi\left(1+\dfrac{\tilde{k}_1^2+\tilde{k}_2^2}{\tilde{\mu}^2}\right)}{\tilde{\epsilon}\left|\sin\left(\Omega t_{{\bf k}}\right)\right|}\right)={\rm const}\,,\,\,\text{for}\,\, -\tilde{\mu}^2\tilde{\epsilon}<\tilde{k}_3<-\tilde{\mu}^2\tilde{\epsilon}\cos(\Omega t)\,.
\end{aligned}
\end{equation}
On the other hand, $\tilde{n}^l_{a,{\bf k}}(t)\approx0$ for $\tilde{k}_3<-\tilde{\mu}^2\tilde{\epsilon}$ or $-\tilde{\mu}^2\tilde{\epsilon}\cos(\Omega t)<\tilde{k}_3$, and $\tilde{n}^l_{a,{\bf k}}(t)$ is transitioning in a complicated manner for $\tilde{k}_3\sim-\tilde{\mu}^2\tilde{\epsilon}\cos(\Omega t)$, see figs. \ref{fig:SchwingerFormula1}, \ref{fig:SchwingerFormula2}, \ref{fig:SchwingerFormula3}, \ref{fig:SchwingerFormula4}.

We note that in the standard Schwinger effect for a constant electric-field background $E_3(t)={\rm const}$, $A_3(t)=E_3t$, the occupation number is \cite{Nikishov:1969tt}
\begin{equation}
\begin{aligned}
\label{eq:Nikishov}
\tilde{n}^l_{a,{\bf k}}(t)=\exp\left(-\frac{\pi\left(m^2+k_1^2+k_2^2\right)}{e|E_3|}\right)\,,\qquad\text{for}\qquad eA_3(t_i)<{k}_3<eA_3(t)\,,
\end{aligned}
\end{equation}
and $\tilde{n}^l_{a,{\bf k}}(t)=0$ for ${k}_3< eA_3(t_i)$ or $eA_3(t)<{k}_3$.

Our numerical result for the occupation number in the non-resonant case, eq. \eqref{eq:nonreson}, reproduces the standard result for the Schwinger effect, \eqref{eq:Nikishov}, after making the replacement $E_3\rightarrow E_3(t_{\bf k})$ from eq. \eqref{eq:Eper} and using $A_3(t)$ from eq. \eqref{eq:Aper}. This reproduction confirms the validity of our four-mode Bogoliubov formalism.

We note that at later times, $\Omega t>\pi$, due to the oscillatory nature of the electric field, the modes get repeatedly additional excitations, they do not respect eq. \eqref{eq:nonreson} anymore and stop reproducing the formula for the standard Schwinger effect in eq. \eqref{eq:Nikishov}. However, as shown in figs. \ref{fig:SchwingerFormula1}, \ref{fig:SchwingerFormula2}, \ref{fig:SchwingerFormula3}, \ref{fig:SchwingerFormula4}, in the initial interval $\pi>\Omega t>0$, the prediction for the standard Schwinger effect are reproduced exactly. 

\section{Resonant Schwinger production of aligned electron-positron pairs}
\label{sec:Respp}

Finally, we give an explicit example of the Resonant Schwinger effect that can be studied in controlled laboratory experiments with currently available technologies.

Due to the linear (i.e., weak) suppression in electric-field amplitude in the production rate in the tuned aligned case, we show that even for the relatively small field strengths that are currently available in controlled laboratory experiments, we can produce sizable amounts of electron-positron pairs. The available field strengths are many orders of magnitude below what is necessary for the standard Schwinger effect to be experimentally verified, due to the exponential suppression in the production rate. However, they are large enough for the Resonant Schwinger effect to be experimentally observed.

The experimental scenario we consider is as follows. We have a superposition of two coherent laser beams forming a standing light wave. The frequency of the laser beam is $\Omega$. The electric field from eq. \eqref{eq:Eper} is in the antinode of the standing light wave. We consider the aligned non-relativistic perturbative case ($|\cos\tilde\theta|=1$, $|\tilde{k}_3|\ll\tilde{\mu}^2\tilde{\epsilon}\ll\tilde{\mu}$) with the parameters
\begin{equation}
\label{eq:resmuepsilon}
\begin{aligned}
\tilde{\mu}\sim10^{9}\,, \qquad \tilde{\epsilon}\sim10^{-11}\,,
\end{aligned}
\end{equation}
corresponding to the following characteristics of the electric field
\begin{equation}
\label{eq:OmegaEmax}
\begin{aligned}
\Omega\sim10^{11}{\rm Hz}\,,\qquad E_{\rm max}\sim 10^6\frac{\rm V}{\rm m}\,.
\end{aligned}
\end{equation}
We choose
\begin{equation}
\label{eq:resk3}
\begin{aligned}
|\tilde{k}_1|=|\tilde{k}_2|=0\,,\,\,|\tilde{k}_3|\sim10^6\,,
\end{aligned}
\end{equation}
corresponding to
\begin{equation}
\begin{aligned}
|{k}_1|=|{k}_2|=0\,,\,\,|{k}_3|\sim10^{8}{\rm m}^{-1}\,.
\end{aligned}
\end{equation}
The laser beam diameter is assumed to be
\begin{equation}
\begin{aligned}
D\sim10^{-1}{\rm m}\,.
\end{aligned}
\end{equation}
The particle (electron or positron) velocity is
\begin{equation}
\begin{aligned}
v_3\sim\frac{|\tilde{k}_3|}{\tilde{\mu}}\sim10^{-3}\sim10^5\frac{{\rm m}}{{\rm s}}\,.
\end{aligned}
\end{equation}
The time a particle (electron or positron) spends within the beam at the antinode is\footnote{We assume that the coherence time of the laser beam is $t_{\rm coh}>\Delta t$.}
\begin{equation}
\label{eq:Deltat}
\begin{aligned}
\Delta t\sim \frac{D}{v_3}\sim10^{-6}{\rm s}.
\end{aligned}    
\end{equation}
Since $\tilde{\mu}\gg1$, in eq. \eqref{eq:tmaxal} $n'\gg1$ and the long-term time scale from eq. \eqref{eq:tmaxal} is
\begin{equation}
\label{eq:tmaxres}
t_{{\rm max},{\bf k}}\approx\frac{\pi^2}{\Omega\tilde{\epsilon}}\sim10{\rm s}\,.
\end{equation}
Assuming resonant fine tuning, $\delta=0$, the occupation number becomes, eq. \eqref{eq:Rabimisaloccnumbal},
\begin{equation}
\begin{aligned}
\tilde{n}_{a,{\bf k}}(\Delta t)\sim\sin^2\left(\frac{\Delta t}{t_{{\rm max},{\bf k}}}\right)\sim\left(\frac{\Delta t}{t_{{\rm max},{\bf k}}}\right)^2\sim10^{-14}\,.
\end{aligned}
\end{equation}
In this effectively one dimensional set-up, in which the electrons and positrons propagate along the axis of $E_3$, transversely to the axis of the standing wave with diameter $D$, at an antinode the total number of electron-positron production events is
\begin{equation}
\begin{aligned}
N\sim |\tilde{k}_3|\Omega D\,\tilde{n}_{a,{\bf k}}(\Delta t)\sim 10^{-6}\text{ events per $\Delta t\sim10^{-6}$s}\,,
\end{aligned}
\end{equation}
yielding for the electron-positron production rate
\begin{equation}
\label{eq:productionrate}
\Gamma\sim\frac{N}{\Delta t}\sim 1 \,{\rm s}^{-1}\,.
\end{equation}

We also assess the backreaction of the produced electron-positron pairs on the laser background. To this end we consider the ratio of the rate of produced electron-positron energy and the energy flow for one component of the laser-beam standing wave. The rate of produced electron-positron energy is
\begin{equation}
\label{eq:dotEelec}
\begin{aligned}
\dot{\mathcal{E}}_{\rm elec}\sim \Gamma m=\Gamma\tilde{\mu}\Omega\,,
\end{aligned}
\end{equation}
whereas the energy flow for one component of the laser-beam standing wave is given by the magnitude of the Poynting vector times the cross-section of the laser beam
\begin{equation}
\label{eq:dotEgamma}
\begin{aligned}
\dot{\mathcal{E}}_{\gamma}\sim E^2_{\rm max}D^2\sim \tilde{\mu}^4\tilde{\epsilon}^2\Omega^4D^2\,.
\end{aligned}
\end{equation}
Hence, from eqs. \eqref{eq:dotEelec} and \eqref{eq:dotEgamma} it follows
\begin{equation}
\begin{aligned}
\frac{\dot{\mathcal{E}}_{\rm elec}}{\dot{\mathcal{E}}_{\gamma}}\sim\frac{|\tilde{k}_3|\tilde{n}_{a,{\bf k}}(\Delta t)}{\tilde{\mu}^3\tilde{\epsilon}^2\Omega^2D^2}\sim10^{-16}\,,
\end{aligned}
\end{equation}
implying that there is virtually no backreaction from the produced electron-positron pairs on the laser beam.

\subsection{Resonant fine tuning}

We now assess the amount of tuning of $\Omega$ and $E_{\rm max}$ needed for resonance. In particular we look for the ranges $\Omega\pm\Delta\Omega$ and $E_{\rm max}\pm\Delta E_{\rm max}$ for which eq. \eqref{eq:productionrate} can still be realized. We note that
\begin{equation}
\label{eq:Deltas}
\begin{aligned}
\Delta\Omega=\Omega\frac{\Delta\tilde{\mu}}{\tilde{\mu}}\,,\qquad \Delta E_{\rm max}=E_{\rm max}\frac{\Delta\tilde{\epsilon}}{\tilde{\epsilon}}\,.
\end{aligned}
\end{equation}
Since according to eq. \eqref{eq:RWAaligned}, resonance in the aligned case occurs for
\begin{equation}
\label{eq:finetuning}
\begin{aligned}
\int_0^{2\pi}d\tilde{t}\sqrt{\tilde{\mu}^2+(\tilde{k}_3+\tilde{\mu}^2\tilde{\epsilon}\cos\tilde{t})^2+\left(\dfrac{\tilde{\mu}^3\tilde{\epsilon}\sin\tilde{t}}{2(\tilde{\mu}^2+(\tilde{k}_3+\tilde{\mu}^2\tilde{\epsilon}\cos\tilde{t})^2)}\right)^2}=\pi n'\,,
\end{aligned}
\end{equation}
we define $\Delta\tilde{\mu}$ from
\begin{equation}
\begin{aligned}
\label{eq:Deltamu}
&\int_0^{2\pi}d\tilde{t}\sqrt{(\tilde{\mu}+\Delta\tilde{\mu})^2+(\tilde{k}_3+(\tilde{\mu}+\Delta\tilde{\mu})^2\tilde{\epsilon}\cos\tilde{t})^2+\left(\dfrac{(\tilde{\mu}+\Delta\tilde{\mu})^{3}\tilde{\epsilon}\sin\tilde{t}}{2((\tilde{\mu}+\Delta\tilde{\mu})^2+(\tilde{k}_3+(\tilde{\mu}+\Delta\tilde{\mu})^2\tilde{\epsilon}\cos\tilde{t})^2)}\right)^2}\\
&=\pi (n'+2\delta)\,,
\end{aligned}
\end{equation}
and we define $\Delta \tilde{\epsilon}$ from
\begin{equation}
\begin{aligned}
\label{eq:Deltaepsilon}
&\int_0^{2\pi}d\tilde{t}\sqrt{\tilde{\mu}^2+(\tilde{k}_3+\tilde{\mu}^2(\tilde{\epsilon}+\Delta\tilde{\epsilon})\cos\tilde{t})^2+\left(\dfrac{\tilde{\mu}^3(\tilde{\epsilon}+\Delta\tilde{\epsilon})\sin\tilde{t}}{2(\tilde{\mu}^2+(\tilde{k}_3+\tilde{\mu}^2(\tilde{\epsilon}+\Delta\tilde{\epsilon})\cos\tilde{t})^2)}\right)^2}\\
&=\pi (n'+2\delta)\,.
\end{aligned}
\end{equation}
The detuning parameter, $\delta$, is determined from
\begin{equation}
\begin{aligned}
\Delta t\sim t^{(\delta)}_{{\rm max},{\bf k}}=\dfrac{t_{\rm max,{\bf k}}}{\sqrt{1+\left(\dfrac{2}{\pi}\Omega t_{\rm max,{\bf k}}\delta\right)^2}}\,,
\end{aligned}
\end{equation}
where $\Delta t$ is given in eq. \eqref{eq:Deltat} and $t_{\rm max,{\bf k}}$ in eq. \eqref{eq:tmaxres}. For eq. \eqref{eq:resmuepsilon}, it follows that
\begin{equation}
\begin{aligned}
\delta\sim10^{-5}\,.
\end{aligned}
\end{equation}
For $n'=2\times10^{9}$ and eq. \eqref{eq:resk3} and $\tilde{\epsilon}=10^{-11}$ eq. \eqref{eq:finetuning} is satisfied by (after Taylor expanding in $\tilde{\epsilon}$ and keeping the highest power of $\tilde{\mu}$) 
\begin{equation}
\tilde{\mu}\approx \frac{n'}{2}\left(1-\left(\frac{n'\tilde{\epsilon}}{4}\right)^2\right)\approx0.999975\times10^9\,,
\end{equation}
eq. \eqref{eq:Deltamu} is satisfied by
\begin{equation}
\label{eq:Deltamuuncert}
\Delta\tilde{\mu}\approx\delta\sim10^{-5}\,,
\end{equation}
and eq. \eqref{eq:Deltaepsilon} is satisfied by
\begin{equation}
\label{eq:Deltaepsilonuncert}
\Delta\tilde{\epsilon}\approx2\frac{\delta}{\tilde{\mu}^3\tilde{\epsilon}}\sim10^{-21}\,.
\end{equation}
Hence, from eqs. \eqref{eq:OmegaEmax}, \eqref{eq:Deltas}, \eqref{eq:Deltamuuncert} and \eqref{eq:Deltaepsilonuncert} it follows
\begin{equation}
\label{eq:uncertainties}
\begin{aligned}
\Delta\Omega\sim10^{-3}{\rm Hz}\,,\quad \Delta E_{\rm max}\sim10^{-4}{\rm V}{\rm m}^{-1}\,.
\end{aligned}
\end{equation}

The meaning of the uncertainties in eq. \eqref{eq:uncertainties} is that they determine the range within which $\Omega$ and $E_{\rm max}$ have to be from the resonant values. In principle, these resonant values, given the resonant values of $\tilde{\mu}$ and $\tilde{\epsilon}$ ($0.999975\times10^{9}$ and $10^{-11}$, respectively), can be determined from
\begin{equation}
\Omega=\frac{m}{\tilde{\mu}}\,, \quad E_{\rm max}=\frac{m^2\tilde{\epsilon}}{e}\,.
\end{equation}
However, the uncertainty in the electron mass, $\Delta m/m\approx3\times10^{-10}$ \cite{Mohr:2024kco}, is much greater than $\Delta\tilde{\mu}/\tilde{\mu}\sim10^{-14}$ and comparable to $\Delta\tilde{\epsilon}/\tilde{\epsilon}\sim10^{-10}$. It implies that we cannot predict the resonant $\Omega$ and $E_{\rm max}$ given the resonant values of $\tilde{\mu}$ and $\tilde{\epsilon}$. Nevertheless, if we find the resonant $\Omega$ and $E_{\rm max}$ experimentally, by carrying out a parameter scan, subsequently $\Omega$ and $E_{\rm max}$ have to vary within the range of $\Omega\pm\Delta\Omega$ and $E_{\rm max}\pm \Delta E_{\rm max}$ given in eq. \eqref{eq:uncertainties}.

\section{Conclusions}
\label{sec:Concl}

We study in detail the production of electron-positron pairs in the classical background of an oscillating electric field. We discover that particles and anti-particles with momenta aligned with the electric-field axis (but in opposite directions) can be produced out of the vacuum at rates which are not exponentially suppressed, even when the electric field has a vanishingly-small amplitude. The electric-field amplitude and frequency have to satisfy a resonant condition, eq. \eqref{eq:conditionresaligned}. We also show that particles and anti-particles with momenta misaligned with the electric-field axis are produced out of the vacuum at rates which are exponentially suppressed, when the electric field has a vanishingly-small amplitude. The electric-field amplitude and frequency again have to satisfy a resonant condition, eq. \eqref{eq:conditionres}.

We show that the electron-field mode, with a wavenumber $\bf k$ for which the resonant condition is fulfilled, has an evolving with time occupation number approximately equal to $\sin^2(\pi t/(2t_{{\rm max},\bf k}))$. We note that on resonance, the occupation number evolves after time $t_{{\rm max},\bf k}$ to the maximally allowed value by the Pauli exclusion principle, i.e., to $1$. There is no exponential suppression of the occupation number. We also show that deviations from the resonant condition give rise to a Rabi-like evolution of the occupation number, approximately equal to $(t_{{\rm max},\bf k}^{(\delta)}/t_{{\rm max},\bf k})^2\sin^2(\pi t/(2t_{{\rm max},\bf k}^{(\delta)}))$, where the deviations are parametrized by a detuning parameter, $\delta$, defining the square of the generalized Rabi frequency
\begin{equation}
\begin{aligned}
\left(\frac{\pi/2}{t_{{\rm max},\bf k}^{(\delta)}}\right)^2\equiv\left(\frac{\pi/2}{t_{{\rm max},\bf k}}\right)^2+\left(\Omega\delta\right)^2\,.
\end{aligned}
\end{equation}
$\delta$ itself is found from the deviation from the resonant condition,\footnote{On resonance $\delta=0$, and $t^{(0)}_{{\rm max},\bf k}=t_{{\rm max},{\bf k}}$.} see eqs. \eqref{eq:conditionres}, \eqref{eq:conditionresaligned}, and \eqref{eq:RWA}, \eqref{eq:RWAaligned}. We find that for particles and anti-particles with momenta aligned with the electric-field axis, in the non-relativistic small-electric-field-amplitude case, $|{\bf k}|=|k_3|\ll eE_{\rm max}/\Omega\ll m$,
\begin{equation}
\label{eq:tmaxalignedfinal}
\begin{aligned}
t_{\rm max,{\bf k}}\approx\frac{\pi^2m^2}{\Omega eE_{\rm max}}\,.
\end{aligned}
\end{equation}
The absence of an exponentially-large factor in eq. \eqref{eq:tmaxalignedfinal} for vanishingly small $E_{\rm max}$ is one of the main results of the current work. It implies that the production of particles and anti-particles with momenta aligned with the electric-field axis is of experimental interest. We also find that for particles and anti-particles with momenta misaligned with the electric-field axis, in the non-relativistic large-electric-field-amplitude case, $|k_3|<|{\bf k}|\ll m\ll eE_{\rm max}/\Omega$,
\begin{equation}
\label{eq:tmaxmisalignedfinal}
\begin{aligned}
t_{\rm max,{\bf k}}\approx\frac{\pi^2}{2\Omega \left|\sin\left(n'\dfrac{\pi}{2}-\dfrac{k_3}{\Omega}\pi\right)\right|}\exp\left(\dfrac{\pi m^2}{2eE_{\rm max}}\right)\,.
\end{aligned}
\end{equation}
The presence of an exponentially-large factor in eq. \eqref{eq:tmaxmisalignedfinal} for vanishingly small $E_{\rm max}$ is one of the main results of the current work. It implies that the production of particles and anti-particles with momenta misaligned with the electric-field axis is not of experimental interest. We note that the exponent in eq. \eqref{eq:tmaxmisalignedfinal} is reminiscent of the one in the standard (constant electric-field) Schwinger effect, up to a factor of $1/2$. The integer, $n'$, in eq. \eqref{eq:tmaxmisalignedfinal} is the resonant number, see caption of fig. \ref{fig:Tuned}.

The calculations are carried out in our novel four-mode Bogoliubov-coefficients formalism. In the time-dependent electric field background, we expand the electron field in terms of time-dependent Bogoliubov coefficients, eq. \eqref{eq:psiFTBogo}. From the Dirac equation we derive the equations of motion of the time-dependent Bogoliubov coefficients, eq. \eqref{eq:alphabetaEoM}, and we solve them numerically. We express the occupation number in terms of squares of the Bogoliubov coefficients, eqs. \eqref{eq:particlenumber} and \eqref{eq:antiparticlenumber}. The numerical solutions for the occupation number reveal that the oscillatory nature of the electric field background gives rise to patterns in parameter space reminiscent of parametric resonance. We investigate this using Floquet analysis, where we show that the Floquet exponents are related to $t^{(\delta)}_{{\rm max},{\bf k}}$. After finding numerically the Floquet exponents, we observe that a resonant pattern emerges for $t^{(\delta)}_{{\rm max},{\bf k}}$. In particular, $t^{(\delta)}_{{\rm max},{\bf k}}$ is minimal when $E_{\rm max}$ and $\Omega$ satisfy a specific condition -- the resonant condition, see figs. \ref{fig:Floquet}, \ref{fig:FloquetAligned}, \ref{fig:FlouetbarOmega}, \ref{fig:FloquetOmegaAligned}. The resonant condition states, eqs. \eqref{eq:conditionres} and \eqref{eq:conditionresaligned}, that the time average of the quadrature of the time-dependent electron-field angular frequency and time-dependent Rabi coefficient has to be $n'\Omega/2$, where $n'$ is a positive integer (in addition $n'$ can be even or odd for $\bf k$ misaligned with the electric-field axis, whereas $n'$ has to be even for $\bf k$ aligned with the electric-field axis). We prove analytically the resonant condition by showing that early-time secular solutions for the occupation numbers exist only when the resonant condition is fulfilled (in addition we show that the factors in the secular terms do not vanish for $n'$ even or odd for $\bf k$ misaligned with the electric-field axis, see eq. \eqref{eq:Cminusfinal}, whereas the factors do not vanish only if $n'$ is even for $\bf k$ aligned with the electric-field axis, see eq. \eqref{eq:Pminusfinal}). The factors in the secular solutions are related to $1/t_{{\rm max},\bf k}$, see eqs. \eqref{eq:resonancesecular} and \eqref{eq:tmaxRabi}, and eqs. \eqref{eq:resonancesecularaligned} and \eqref{eq:tmaxRabial}. We also carry out analytic analysis of the late-time solutions. By working in the Rotating Wave Approximation (i.e., by averaging over the rapid oscillations determined by the electron-field angular frequency) we prove that when the resonant condition is fulfilled the occupation numbers exhibit Rabi oscillations, whereas away from resonance, the occupation numbers undergo generalized Rabi oscillations, see eqs. \eqref{eq:Rabimisaloccnumb} and \eqref{eq:Rabimisaloccnumbal}. The Rabi frequency is related to the factors in the early-time secular solutions -- to $1/t_{{\rm max},\bf k}$, whereas the generalized Rabi frequency is related to $1/t_{{\rm max},\bf k}^{(\delta)}$. We compute analytically the Rabi frequency in certain limits of $E_{\rm max}$ and $\Omega$, see eqs. \eqref{eq:Cminusfinal} and \eqref{eq:Pminusfinal}, giving rise to eqs. \eqref{eq:tmaxalignedfinal} and \eqref{eq:tmaxmisalignedfinal}. We also discuss the behavior of $t_{{\rm max},\bf k}$ for all other $E_{\rm max}$ and $\Omega$ in Section \ref{sec:parameters}. 

To verify the validity of our four-mode Bogoliubov-coefficients formalism, we study in detail the evolution of the Bogoliubov coefficients during the first half-oscillation of the electric-field background. We show that within the first half-oscillation of the electric-field background, the spectrum of the Bogoliubov coefficients exactly reproduces established predictions for it \cite{Nikishov:1969tt} (the predictions assume an electric field which grows monotonically from zero and then decays monotonically to zero, similarly to the electric field during the first half oscillation). In particular, our formalism reproduces within the first half oscillation, see figs. \ref{fig:SchwingerFormula3} and \ref{fig:SchwingerFormula4}, the established result for the occupation number, i.e., that the occupation number is equal to $\exp\left({-\pi (m^2+k^2_\perp)/(e|E_3(t_{\bf k})|)}\right)$, where $t_{\bf k}$ is the moment when $k_3=eA_3(t_{\bf k})$, proving the validity of our four-mode Bogoliubov-coefficients formalism. After the first half-oscillation of the electric field background, the occupation number evolves non-trivially, which we study in the previous sections.

Finally, we show that due to the lack of exponentially large factors in the time scale $t_{{\rm max},\bf k}$ for a vanishingly small electric field amplitude $E_{\rm max}$, see eq. \eqref{eq:tmaxalignedfinal}, it is possible to produce electron-positron pairs in the laboratory with relatively weak oscillating electric fields. This is one of the important predictions of the Resonant Schwinger effect, and main difference with the standard (constant-electric-field) Schwinger effect. We show that the Resonant Schwinger effect predicts that a laser-beam standing wave, with beam diameter $D\sim 10^{-1}$m, and $\Omega\sim10^{11}$Hz and $E_{\rm max}\sim10^6$Vm$^{-1}$ leads to electron-positron production rate of about $1$s$^{-1}$ at the antinodes of the standing wave. We show that $\Omega$ and $E_{\rm max}$ have to be finely-tuned to $\Delta\Omega\sim10^{-3}$Hz and $\Delta E_{\rm max}\sim10^{-4}$Vm$^{-1}$ to satisfy the resonant condition, eqs. \eqref{eq:conditionresaligned} and \eqref{eq:RWAaligned}, to realize a pair-particle production rate of $1$s$^{-1}$.

In principle, electron-positron production occurs for other time-dependent electric field backgrounds. Our Bogoliubov formalism allows us to incorporate electric-field backgrounds with an arbitrary time-dependence. It is possible that non-sinusoidal periodic electric-fields such as rectified sine waves, sawtooth waves, triangular waves, square waves may also give rise to efficient versions of the Resonant Schwinger effect. We leave such studies for the future.

\section*{Acknowledgments}

The author is grateful to Aleksander Sklyarov for a very useful discussion regarding two-mode-Bogoliubov coefficients evolution equations. The author is also thankful to Todor Mishonov for useful discussions of two-mode-Bogoliubov transformations, to Peter Adshead for useful conversations regarding production of Dirac fermions in isotropic classical backgrounds, to Mustafa Amin for discussions regarding resonant production of bosons, to Eiichiro Komatsu for an introduction to the Schwinger effect and to Misao Sasaki for discussions about the ground states of oscillators with time-dependent frequencies.


\bibliography{biblio.bib}






\end{document}